\documentclass[twocolumn,aps,prx,superscriptaddress,nofootinbib,10pt,floatfix]{revtex4-2}

\usepackage{amsmath,amssymb}
\usepackage{amsthm}
\usepackage{graphicx}
\usepackage{booktabs}
\usepackage{tikz}
\usepackage{pgfplots}
\pgfplotsset{compat=1.18}
\usetikzlibrary{decorations.markings}
\tikzset{dir/.style={postaction={decorate},
  decoration={markings,mark=at position 0.5 with {\arrow[scale=0.85]{stealth}}}},
  dirnear/.style={postaction={decorate},
  decoration={markings,mark=at position 0.28 with {\arrow[scale=0.85]{stealth}}}}}
\newcommand{\diag}{\operatorname{diag}}
\newcommand{\Tr}{\operatorname{Tr}}
\theoremstyle{plain}
\newtheorem{theorem}{Theorem}[section]
\newtheorem{lemma}[theorem]{Lemma}
\newtheorem{proposition}[theorem]{Proposition}
\newtheorem{corollary}[theorem]{Corollary}
\theoremstyle{definition}
\newtheorem{definition}[theorem]{Definition}

\theoremstyle{remark}
\newtheorem{remark}[theorem]{Remark}

\begin{document}
\raggedbottom

\title{Gauge-invariant codes and memory-aware decoding for a seven-dimensional SU(3) vertex-constraint model}

\author{Daming Li}
\email{lidaming@sjtu.edu.cn}
\affiliation{School of Mathematical Sciences, Shanghai Jiao Tong University,
Shanghai 200240, China}

\date{\today}

\begin{abstract}
We study a seven-dimensional SU(3) endpoint-representation model
(\(1\oplus3\oplus\bar3\)) and ask whether it can support a protected quantum
code.  For the natural direct Pauli routes the answer is negative.  The two
commuting Cartan components of the Gauss law define a classical diagonal
constraint code whose Hamming distance equals the graph girth; we compute its
parameters by tensor-network contraction.  No affine scalar GF($p$) encoding
exists for \(p\ge7\), the natural three-bit parity code has classical distance
at most two, the theta-graph projected single-link algebra is commutative at
finite precision, and the weight-only adjoint encoding requires an extra label.
Imposing all eight Gauss generators gives no protected maximal gauge-invariant
space on the graphs studied: analytic loop singlets and numerical block-scalar
diagnostics give weight-one logical observables, including a numerically
obtained 81-dimensional space on a four-valent \(2\times2\) torus.  Using the
Cartan code as a controlled testbed, we compare a maximum-likelihood (ML)
baseline with a history-aware decoder.  At \(p=q=0.01\) with two rounds and
independent syndrome noise, history reduces the exact-recovery logical error
rate by about a factor of five on Heawood and an order of magnitude on prism-3.
The gain saturates for persistent errors and decreases with correlated
syndrome-noise persistence, vanishing at full persistence for the sticky and
Ornstein--Uhlenbeck models; we quantify this limit with the mutual information
of consecutive syndrome-noise weights.  Finally, topological subgroup
benchmarks give the \(Z_3\) toric code \([[2L^2,2,L]]_3\) and an
eight-dimensional \(S_3\) quantum-double torus ground space, with a restricted
matrix-unit search consistent with distance two.
\end{abstract}

\maketitle

\section{Introduction}

Quantum simulation of lattice gauge theories requires scalable control of
gauge-invariant states~\cite{Banuls2020,Zohar2016,Dalmonte2016}.  Error
correction is a natural tool: the Gauss law can serve as a stabilizer
constraint, detecting local constraint violations without additional syndrome
measurements~\cite{Rajput2023,Yao2026}.  For non-Abelian groups the
non-commuting Gauss generators make a direct Pauli-stabilizer description
subtle.  The SU(2) case with \(j=0,1/2\) links is well
developed~\cite{Yao2026,Spagnoli2026}, while SU(3) remains largely open.

We study a seven-dimensional endpoint-representation model containing the
trivial, fundamental, and antifundamental representations,
\(1\oplus3\oplus\bar3\).  This is a vertex-constraint model, not the full
Kogut--Susskind link space \(L^2[SU(3)]\) with independent left and right
magnetic indices.  The two Cartan generators \(T^3\) and \(T^8\) give two
commuting diagonal checks per vertex; the resulting object is a classical,
generally nonlinear diagonal-constraint code, not a quantum memory.  We prove
that its classical Hamming distance equals the graph girth, compute exact
parameters for a family of closed graphs, and establish no-go results for the
natural direct Pauli quantization routes.  For the full eight-generator
constraint, analytic loop singlets and numerical block-scalar diagnostics show
that the maximal gauge-invariant spaces tested are unprotected; a four-valent
\(2\times2\) square torus gives an 81-dimensional space whose single-link
block-scalar algebra is diagonal.  The Cartan code is therefore a controlled
benchmark for this SU(3)-inspired vertex-constraint model.

The same code is a clean testbed for memory-aware decoding.  We compare an ML
baseline using only the latest syndrome with a history-aware decoder that
performs a forward pass over all measured syndromes.  Under independent
link-induced syndrome noise the history-aware decoder gives a large gain at
the benchmark point; for persistent errors the gain saturates in the tested
implementation, and in the sampled correlated-noise scans it decreases with
noise persistence, vanishing at full persistence for the sticky and
Ornstein--Uhlenbeck models.  We quantify this decoder-level history-redundancy
limit with the mutual information of consecutive noise weights and compare
sticky, Ornstein--Uhlenbeck, Drude, and influence-functional-derived
covariance models.

Finally, we construct topological codes associated with subgroups of SU(3).
The center \(Z_3\) gives the qutrit toric code with two logical qutrits and
distance scaling with the lattice size.  The non-Abelian subgroup \(S_3\)
gives the quantum double \(D(S_3)\) with eight anyon types and an
eight-dimensional torus ground space, whose information capacity is equivalent
to three qubits.  These codes use different link Hilbert spaces and are not
full continuous SU(3) gauge theories or explicit subcodes of the
seven-dimensional model, but they provide concrete benchmarks and a controlled
target for future non-Abelian decoders.  Together with the no-go and
finite-size results above, they delimit the direct Pauli route in this
seven-dimensional model.

\section{Background and related work}\label{sec:background}

Lattice gauge theory formulates gauge fields on a lattice~\cite{Wilson1974,
KogutSusskind1975,Kogut1979}, and its quantum simulation is a central goal of
quantum information science~\cite{Zohar2016,Banuls2020,Dalmonte2016}.  A
finite link Hilbert space is obtained by truncating the representation content
or by using quantum link models~\cite{ChandrasekharanWiese1997}.  In the
standard Kogut--Susskind formulation, a link retained in representation \(R\)
carries the Peter--Weyl space \(R\otimes R^*\).  Here we instead use the
single-endpoint representation \(1\oplus3\oplus\bar3\) (dimension seven) to
define an abstract vertex-constraint model; the adjacent-vertex actions on a
shared link need not commute, and the construction should not be identified
with the full Kogut--Susskind link Hilbert space.

Gauss-law stabilizer constraints~\cite{Rajput2023} yield phase-flip or
repetition codes for \(Z_2\) and U(1).  For SU(2) with \(j=0,1/2\) links, Yao
constructed classical and quantum repetition codes and electric/magnetic
logical gates~\cite{Yao2026}; gauge-covariant codes support fault-tolerant
simulation~\cite{Spagnoli2026}, approximate SU(2) error correction and gauge
cooling have been studied~\cite{Bradshaw2026}, and the \(Z_2\)
threshold/statistical-map interface is understood~\cite{Kim2025}.  The SU(3)
case remains open.

For a general quantum code \(\mathcal C\subseteq\mathcal H\), let \(P\) be the
orthogonal projector onto \(\mathcal C\).  A set of errors \(\{E_a\}\) is
correctable if it satisfies the Knill--Laflamme condition
\(PE_a^\dagger E_bP=c_{ab}P\)~\cite{KnillLaflamme1997,NielsenChuang2000}.  The
support of an operator is the smallest set of physical links on which it acts
nontrivially, with the identity on the complement; its weight is the size of
this support.  The detectability distance (also called the
Knill--Laflamme~distance) is
\[
d=\min\{\operatorname{wt}(E):PEP\text{ is not a scalar multiple of }P\}.
\]
Thus \(d\ge2\) means that every weight-one error is detectable, whereas
correcting an arbitrary weight-one error requires \(d\ge3\).  A subsystem code
requires in addition a specified gauge algebra; its logical operators and
distance are defined modulo that gauge algebra.

For qudits of prime local dimension \(q\), the single-qudit Pauli operators are
\[
\begin{aligned}
X|a\rangle&=|a+1\bmod q\rangle,\qquad
Z|a\rangle=\omega^a|a\rangle,\\
ZX&=\omega XZ,
\end{aligned}
\]
with \(\omega=e^{2\pi i/q}\).  The \(n\)-qudit Pauli group \(P_n^{(q)}\) is
generated by the \(X_i,Z_i\) and their phases.  A qudit-stabilizer code is
specified by an abelian subgroup \(\mathcal S\subset P_n^{(q)}\), with phases
chosen so that \(\mathcal S\) contains no nontrivial scalar phase operator;
its code space is
\[
\mathcal C
=\{|\psi\rangle:S|\psi\rangle=|\psi\rangle\ \ \forall S\in\mathcal S\}.
\]
Let \(\mathcal Z=\{\lambda I\in P_n^{(q)}\}\) be the scalar phase subgroup.
The logical Pauli algebra is \(N(\mathcal S)/(\mathcal Z\mathcal S)\), where
\[
\begin{aligned}
N(\mathcal S)
&=\{P\in P_n^{(q)}:PSP^\dagger=S\ \ \forall S\in\mathcal S\}\\
&=\{P\in P_n^{(q)}:[P,S]=0\ \ \forall S\in\mathcal S\}.
\end{aligned}
\]
is the normalizer (equivalently, the centralizer up to phases) of
\(\mathcal S\) in \(P_n^{(q)}\); if \(|\mathcal C|=q^k\), the code encodes
\(k\) logical qudits.

A CSS code is a qudit-stabilizer code whose stabilizer group is generated by
two commuting subgroups:
\[
\begin{aligned}
\mathcal S_X
&=\langle X(a^{(1)}),\dots,X(a^{(m_X)})\rangle,\\
\mathcal S_Z
&=\langle Z(b^{(1)}),\dots,Z(b^{(m_Z)})\rangle,
\end{aligned}
\]
where
\[
X(a)=\prod_{i=1}^n X_i^{a_i},\qquad
Z(b)=\prod_{i=1}^n Z_i^{b_i},
\]
and the cross-commutation condition is
\[
[X(a^{(j)}),Z(b^{(k)})]=0
\quad\Longleftrightarrow\quad
a^{(j)}\cdot b^{(k)}=0\pmod q.
\]
Its code space is the common \(+1\) eigenspace of all X-type and Z-type
checks; equivalently, it is described by two parity-check matrices
\(H_X=(a^{(j)}_i)\) and \(H_Z=(b^{(k)}_i)\).  For a parity-check matrix \(H\in\mathbb Z_q^{m\times n}\), write
\(\ker H=\{x\in\mathbb Z_q^n:Hx=0\}\) and
\(\operatorname{row}H=\{c^{\mathsf T}H:c\in\mathbb Z_q^m\}\subseteq
\mathbb Z_q^n\) for its kernel and row space.

A logical operator is a Pauli operator \(P\) that commutes with every
\(S\in\mathcal S\) and is not in \(\mathcal Z\mathcal S\) (equivalently, is
not in \(\mathcal S\) up to a phase).  Its weight
\(\operatorname{wt}(P)\) is the number of physical qudits on which \(P\) acts
nontrivially.  The full quantum distance is
\[
d_{\rm q}
=\min_{P\in N(\mathcal S)\setminus\mathcal Z\mathcal S}
\operatorname{wt}(P).
\]
For a CSS code, the X-type logical operators are the X-type Pauli operators
that commute with all Z-type checks, modulo the X-type stabilizer group;
equivalently, they are labeled by
\(\ker H_Z/\operatorname{row}H_X\).  The Z-type logical operators are
analogously labeled by \(\ker H_X/\operatorname{row}H_Z\).  Their minimal
weights are \(d_X\) and \(d_Z\), respectively, and
\[
d_{\rm q}=\min(d_X,d_Z).
\]
For a Pauli stabilizer code, the full quantum distance \(d_{\rm q}\) coincides
with the detectability distance introduced above; see
Theorem~\ref{thm:stabilizer-kl} in Appendix~\ref{app:kldistance}.  This
equality concerns the full quantum distance \(d_{\rm q}\), not the individual
classical distances \(d_X\) or \(d_Z\); in particular, for a CSS code it is
\(d_{\rm q}=\min(d_X,d_Z)\).
We call a code whose checks are products of qudit Pauli operators a
Pauli/qudit-stabilizer code; for \(q=2\) this is a qubit Pauli stabilizer code.
For a subsystem-code interpretation one chooses a gauge group
\(\mathcal G\subset P_n^{(q)}\); the stabilizer group is the center
\(Z(\mathcal G)\), the code space is the \(+1\) eigenspace of
\(Z(\mathcal G)\), and the logical Pauli algebra is the centralizer of
\(\mathcal G\) modulo \(\mathcal G\) (up to phases and stabilizers).

A \(Z\)-stabilizer code is the special case of a CSS code with
\(\mathcal S_X=\{I\}\), i.e. a stabilizer code with only \(Z\)-type checks.
Setting \(H_X=0\) in the CSS definitions gives
\(\operatorname{row}H_X=\{0\}\) and \(\ker H_X=\mathbb F_q^n\); hence the
CSS X-type logical space reduces to \(\ker H_Z\), while the Z-type logical
space reduces to \(\mathbb F_q^n/\operatorname{row}H_Z\).  Thus the
\(d_X,d_Z,d_q\) definitions below are exactly the CSS definitions specialized
to \(H_X=0\).  In the computational basis the code is a classical linear code;
write \(H=H_Z\).  For \(h=(h_1,\dots,h_n)\in\mathbb Z_q^n\), let
\[
Z(h)=\prod_{i=1}^n Z_i^{h_i}.
\]
For generators \(h^{(1)},\dots,h^{(m)}\in\mathbb Z_q^n\), the stabilizer group
is
\[
\mathcal S=\bigl\langle Z(h^{(1)}),\dots,Z(h^{(m)})\bigr\rangle,
\]
and the code space is
\[
\mathcal C=\bigl\{|\psi\rangle:
Z(h^{(j)})|\psi\rangle=|\psi\rangle,\ j=1,\dots,m\bigr\}.
\]
In the computational basis,
\[
Z(h)|x\rangle=\omega^{h\cdot x}|x\rangle,
\qquad
h\cdot x=\sum_{i=1}^n h_i x_i \pmod q,
\]
so
\[
\mathcal C=\operatorname{span}\{|x\rangle:Hx=0\},
\qquad
H=(h^{(j)}_i)\in\mathbb Z_q^{m\times n},
\]
with \(Hx=0\) understood modulo \(q\).  The corresponding classical code is
\[
\mathcal C_{\rm cl}=\{x\in\mathbb Z_q^n:Hx=0\}.
\]
An X-type Pauli operator \(X(e)\) commutes with all Z-type checks exactly when
\(e\in\ker H\); hence its nontrivial logical classes are labeled by nonzero
elements of \(\ker H\), and
\[
d_X=\min_{0\ne e\in\ker H}\operatorname{wt}(e),
\qquad
\operatorname{wt}(e)=|\{i:e_i\ne0\}|.
\]
A Z-type Pauli operator \(Z(v)\) is a logical operator precisely when
\(v\notin\operatorname{row}H\), so
\[
d_Z=\min_{v\notin\operatorname{row}H}\operatorname{wt}(v).
\]
For a nontrivial Z-stabilizer code, \(\operatorname{row}H\) is a proper
subspace, so some unit vector \(e_i\notin\operatorname{row}H\); hence
\(Z_i=Z(e_i)\) is a weight-one logical \(Z\) operator and \(d_Z=1\).
Consequently
\[
d_{\rm q}=\min(d_X,d_Z)=1.
\]
For \(q=2\), \(Z_i=\sigma^z_i\).  The Cartan code introduced below is instead a
generally nonlinear classical diagonal-constraint code on the seven labels
\(\mathcal L\): its integer weight-balance equations are not assumed to be a
linear \(H x=0\pmod7\) system.  The CSS formulas above therefore do not
directly apply to it.  In Secs.~III--V and VIII--IX, \(d\) denotes its
classical Hamming (or \(X\)-type) distance.

Classical low-density
parity-check and expander codes relate distance to graph structure
\cite{Gallager1963,MacKay2003,RichardsonUrbanke2008,SipserSpielman1996}, and
cages are the extremal graphs for a given girth~\cite{Biggs1993,Wong1982}.
We count codewords with tensor-network contraction~\cite{Schollwock2011,
Orus2014} and prove a girth theorem for the Cartan code.

Qudit stabilizer codes~\cite{Gottesman1997,Gottesman1999,AshikhminKnill2001},
subsystem codes~\cite{Poulin2005,Bacon2006}, and topological/surface
codes~\cite{Kitaev2003,Fowler2012,Bravyi2024} provide the broader QEC
landscape.  The no-go established below concerns direct Pauli/qudit encodings
of the Cartan weights, not nonlinear or subsystem constructions.

Beyond the code construction, the decoding analysis draws on non-Markovian
process-tensor methods and correlated-noise decoders.  Reduced dynamics need
not be completely positive~\cite{Pechukas}.  The process tensor provides a complete
multi-time description of non-Markovian open
systems~\cite{PollockPRA,OperationalMarkov,MilzPRXQ}; TEMPO/PT-MPO methods
\cite{TEMPO,Garbellini} and process-tensor experiments
\cite{White2020,WhiteShadows} make the memory accessible in practice.  Memory
witnesses include the Markovian deficiency, history-state discord, and
mixed-unitary tests~\cite{ClassicalPRX2020,BaeckerMUR,StrunzMUR,Zambon2026}.

Surface and topological codes~\cite{Kitaev2003,Fowler2012,Bravyi2024} are the
standard QEC platform.  Correlated-noise decoders have been developed for
surface codes~\cite{Fowler2013,Chubb2021,XZZX2021}, and fast decoders are
available for topological codes~\cite{DelfosseNickerson2021}.  Gauge-invariant
codes~\cite{Rajput2023,Yao2026,Spagnoli2026} provide a complementary syndrome
structure; the role of syndrome history in this setting is the subject of the
present paper.

The spin-boson model~\cite{Leggett1987,WeissBath,BreuerPetruccione2002} and
influence-functional methods~\cite{FV1963,Makri1995} provide the microscopic
bath.  We use the real symmetric part of the Gaussian bath correlation
provided by the influence-functional engine~\cite{PTMPO} and compare it with
sticky and OU models; Gaussian colored noise is
standard~\cite{Gardiner2004,VanKampen2007}.  The code is the classical
diagonal Cartan-constraint code~(Sec.~\ref{sec:cartan}), used as a controlled
gauge-invariant testbed; the decoder is a classical likelihood decoder, and a
decoder using the full non-Gaussian quantum process tensor remains future work.

\section{Seven-dimensional link and Cartan code}\label{sec:cartan}

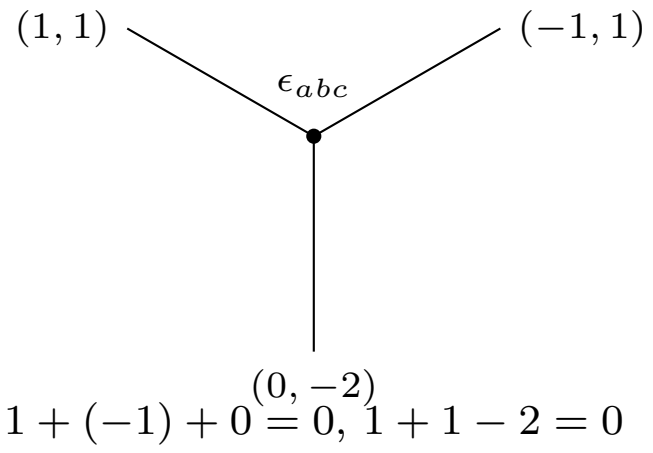
\begin{figure}[!t]
\centering
\begin{tikzpicture}[scale=0.95,font=\scriptsize]
\coordinate (v) at (0,0);
\draw (v) -- (150:1.5) node[left] {$(1,1)$};
\draw (v) -- (30:1.5) node[right] {$(-1,1)$};
\draw (v) -- (270:1.5) node[below] {$(0,-2)$};
\fill (v) circle (1.5pt);
\node at (0,0.35) {$\epsilon_{abc}$};
\node at (0,-2.0) {\footnotesize $1+(-1)+0=0$, $1+1-2=0$};
\end{tikzpicture}
\caption{A three-valent Cartan vertex with all three links taken incoming.
The displayed labels form one weight-balanced component, with weights summing
to zero in both Cartan components.  The corresponding full \(\epsilon\)
singlet is the antisymmetric superposition over these components, and is one
of the three-link singlets.}
\label{fig:vertex}
\end{figure}

Each link carries the seven-dimensional representation
\begin{equation}
\begin{aligned}
\mathcal R_{\rm link}&=1\oplus3\oplus\bar3\\
&=\mathbb C|0\rangle
\oplus\operatorname{span}\{|1\rangle,|2\rangle,|3\rangle\}\\
&\quad\oplus\operatorname{span}\{|\bar1\rangle,|\bar2\rangle,|\bar3\rangle\},
\end{aligned}
\label{eq:Rlink}
\end{equation}
We refer to this vertex-constraint model with single-link space
\(\mathcal R_{\rm link}\) as the endpoint-representation model.
It has orthonormal basis states labelled by
$\mathcal L=\{0,1,2,3,\bar1,\bar2,\bar3\}$.  A link configuration is a map
$c:E\to\mathcal L$.  The single-link Hilbert space is
\[
\mathcal H_\ell=\operatorname{span}\{|u\rangle:u\in\mathcal L\}\cong\mathbb C^7,
\]
with orthonormal basis $\{|u\rangle\}_{u\in\mathcal L}$.  The full lattice
Hilbert space is
\[
\mathcal H=\bigotimes_{\ell\in E}\mathcal H_\ell,
\qquad \dim\mathcal H=7^{|E|},
\]
with orthonormal product basis
\[
|c\rangle=\bigotimes_{\ell\in E}|c_\ell\rangle,
\qquad c:E\to\mathcal L.
\]
A general state is
\[
|\psi\rangle=\sum_{c\in\mathcal L^E}\psi_c|c\rangle\in\mathcal H,
\]
with support $\operatorname{supp}\psi=\{c:\psi_c\ne0\}$.  A single-link
operator $O_\ell$ acts as $O$ on the $\ell$-th factor and as the identity
elsewhere.  Thus $|u\rangle$ is a single-link basis state, $|c\rangle$ is a
many-link product basis state, and $|\psi\rangle$ is a general state.  The
fundamental $3$ basis states are denoted $|i\rangle_3$, $i=1,2,3$, when
they must be distinguished from their embedding in the seven-dimensional link
basis $|u\rangle$.  In the
link basis \(\{|u\rangle\}\), the two Cartan generators assign the integer weight pairs
\begin{equation}
\begin{aligned}
0 &: (0,0),\\
3 &: (1,1),\ (-1,1),\ (0,-2),\\
\bar 3 &: (-1,-1),\ (1,-1),\ (0,2),
\end{aligned}
\label{eq:weights}
\end{equation}
so the Cartan weight is a map \(W:\mathcal L\to\mathbb Z^2\).  The seven link
weights form a symmetric subset of \(\mathbb Z^2\) but are not closed under
addition; differences of fundamental weights generate the root directions.  For a vertex $v$
define the Cartan charge
\begin{equation}
\sigma_v(c)=\sum_{\ell\in v}s_{v\ell}W[c_\ell]\in\mathbb Z^2,
\label{eq:sigma}
\end{equation}
where $s_{v\ell}=+1$ if $\ell$ is oriented into $v$ and $s_{v\ell}=-1$ if it is
oriented out of $v$.  The Cartan Gauss law is $\sigma_v(c)=0$ at every
vertex, and the Cartan code is the set of configurations
\begin{equation}
\mathcal C=\{c:E\to\mathcal L:\ \sigma_v(c)=0\ \ \forall v\}.
\label{eq:cartancode}
\end{equation}
The weight balance and epsilon singlet at a three-valent vertex are
illustrated in Fig.~\ref{fig:vertex}.
Its parameters are the number of codewords \(M=|\mathcal C|\) and the
Hamming distance
\begin{equation}
d_{\mathrm H}(c,c')=|\{\ell\in E:\ c_\ell\ne c'_\ell\}|,
\qquad
d=\min_{c\ne c'\in\mathcal C}d_{\mathrm H}(c,c'),
\label{eq:distance}
\end{equation}
The distance in Eq.~\eqref{eq:distance} is the classical Hamming distance
(the \(X\)-type distance).  The full quantum distance is \(1\): if two
codewords differ on link \(\ell\), choose a single-link diagonal operator with
distinct eigenvalues on those two labels.  It preserves the diagonal code
space, commutes with every Cartan check, and acts non-trivially on the code.
The 7-ary code rate is $R_7=\log_7 M/|E|$, and when each seven-level link is
encoded into three qubits the information rate per physical qubit is
$R_2=\log_2 M/(3|E|)$.  Equation~\eqref{eq:sigma} gives two commuting diagonal
checks per vertex, but not necessarily a Pauli-stabilizer presentation.

\subsection{Cartan subalgebra and the six non-Cartan generators}

Throughout, $t^a=\lambda_a/2$ are the $3\times3$ fundamental generators,
while $T^a$ are the $7\times7$ generators on $\mathcal R_{\rm link}=1\oplus3\oplus\bar3$.  In the
fundamental representation the Cartan generators are
\begin{equation}
\begin{aligned}
t^3&=\frac12\lambda_3=\frac12\diag(1,-1,0),\\
t^8&=\frac12\lambda_8=\frac1{2\sqrt3}\diag(1,1,-2),
\end{aligned}
\label{eq:cartan}
\end{equation}
where $\lambda_3,\lambda_8$ are the diagonal Gell-Mann matrices.  They
commute, $[t^3,t^8]=0$, and are diagonal in the link basis
\(\{|u\rangle\}\).
The remaining six generators are the off-diagonal Gell-Mann matrices.  With
$E_{ij}=|i\rangle\langle j|$ on the fundamental basis,
\begin{equation}
\begin{aligned}
t^1\pm it^2&=E_{\pm\alpha_1}, & t^6\pm it^7&=E_{\pm\alpha_2},\\
t^4\pm it^5&=E_{\pm(\alpha_1+\alpha_2)},
\end{aligned}
\label{eq:ladder}
\end{equation}
where
\begin{equation}
\alpha_1=(2,0),\qquad \alpha_2=(-1,3),\qquad
\alpha_1+\alpha_2=(1,3).
\label{eq:roots}
\end{equation}
The same sign is used within each relation: $E_{+\alpha}$ raises the weight by
$+\alpha$ and $E_{-\alpha}$ lowers it by $\alpha$.  The corresponding
$7\times7$ generators $T^a$ do not commute with \(T^3,T^8\) and mix the seven
link labels.  The Cartan and root actions are summarized in
Table~\ref{tab:generators}.  In the $1\oplus3\oplus\bar3$ basis the Cartan generators are
diagonal in all three blocks,
\begin{equation}
\begin{aligned}
T^3&=\diag\!\left(0;\tfrac12,-\tfrac12,0;-\tfrac12,\tfrac12,0\right),\\
T^8&=\diag\!\left(0;\tfrac1{2\sqrt3},\tfrac1{2\sqrt3},-\tfrac1{\sqrt3};
-\tfrac1{2\sqrt3},-\tfrac1{2\sqrt3},\tfrac1{\sqrt3}\right),
\end{aligned}
\label{eq:cartanblocks}
\end{equation}
while the six non-Cartan generators have the block structure
\begin{equation}
T^a=\begin{pmatrix}0&0&0\\0&t^a&0\\0&0&-t^{a*}\end{pmatrix},
\qquad a=1,2,4,5,6,7,
\label{eq:blockstructure}
\end{equation}
where $t^a=\lambda_a/2$ are the off-diagonal fundamental generators and
$t^{a*}$ denotes their complex conjugate.  Taking the complex conjugate of
$[t^a,t^b]=if^{abc}t^c$ gives
\[
[t^{a*},t^{b*}]=-if^{abc}t^{c*},\qquad
[-t^{a*},-t^{b*}]=if^{abc}(-t^{c*}).
\]
Therefore
\[
[T^a,T^b]
=\operatorname{diag}\bigl(0,\,[t^a,t^b],\,[-t^{a*},-t^{b*}]\bigr)
=if^{abc}T^c,
\]
so $T^a=\operatorname{diag}(0,t^a,-t^{a*})$ is a representation of SU(3).
Extending the same formula to $a=3,8$ reproduces the Cartan blocks of
Eq.~\eqref{eq:cartanblocks}.  The full matrices and the derivation
of Eq.~\eqref{eq:roots} are collected in Appendix~\ref{app:su3}.

\begin{proposition}[Cartan versus non-Cartan generators]\label{prop:cartan}
For every label $u\in\{0,1,2,3,\bar1,\bar2,\bar3\}$ (with $|u\rangle$ a
single-link basis state), the two Cartan generators of the $7\times7$
representation act as
\[
T^3|u\rangle=t_3(u)|u\rangle,\qquad
T^8|u\rangle=t_8(u)|u\rangle,
\]
where $t_3(u),t_8(u)$ are the diagonal entries of Eq.~\eqref{eq:cartanblocks};
so they do not change the label.  For each non-Cartan generator
$T^a$ ($a=1,2,4,5,6,7$) there exist labels $u\ne u'$ with
\[
\langle u'|T^a|u\rangle\ne0,
\]
so they change the label.
\end{proposition}
\begin{proof}
\emph{Cartan action.}  From Eq.~\eqref{eq:cartanblocks}, the Cartan
generators act diagonally on the single-link basis.  Writing
\(W(u)=(W_3(u),W_8(u))\) for the integer weight in
Eq.~\eqref{eq:weights}, we have
\[
T^3|u\rangle=\frac12 W_3(u)|u\rangle,
\qquad
T^8|u\rangle=\frac{1}{2\sqrt3}W_8(u)|u\rangle,
\]
with \(W(0)=(0,0)\).  Equivalently,
\[
(T^3,T^8)|u\rangle
=\frac12\left(W_3(u),\,\frac{W_8(u)}{\sqrt3}\right)|u\rangle.
\]
Thus \(T^3,T^8\) preserve the label.

\emph{Non-Cartan action.}  Write \(a\in\{1,4,6\}\) and
\(b=a+1\in\{2,5,7\}\).  By Eq.~\eqref{eq:blockstructure},
\[
T^a+iT^b=\operatorname{diag}\bigl(0,\ t^a+i t^b,\ -t^{a*}-i t^{b*}\bigr).
\]
The matrices \(t^a\) are real symmetric and the \(t^b\) are imaginary
antisymmetric, so \(t^{a*}=t^a\) and \(t^{b*}=-t^b\); hence
\[
-t^{a*}-i t^{b*}=-(t^a-i t^b).
\]
Using Eq.~\eqref{eq:ladder}, \(t^1+i t^2=E_{12}\), \(t^4+i t^5=E_{13}\),
and \(t^6+i t^7=E_{23}\), this gives
\begin{align*}
T^1+iT^2&=\operatorname{diag}(0,E_{12},-E_{21}),\\
T^4+iT^5&=\operatorname{diag}(0,E_{13},-E_{31}),\\
T^6+iT^7&=\operatorname{diag}(0,E_{23},-E_{32}).
\end{align*}
Hence, for example,
\[
(T^1+iT^2)|2\rangle=|1\rangle,\qquad
(T^1+iT^2)|\bar1\rangle=-|\bar2\rangle,
\]
\[
(T^4+iT^5)|3\rangle=|1\rangle,\qquad
(T^4+iT^5)|\bar1\rangle=-|\bar3\rangle,
\]
\[
(T^6+iT^7)|3\rangle=|2\rangle,\qquad
(T^6+iT^7)|\bar2\rangle=-|\bar3\rangle.
\]
\emph{Conclusion.}  The conjugate combinations \(T^1-iT^2\),
\(T^4-iT^5\), and \(T^6-iT^7\) give the reverse actions.  Each Hermitian
non-Cartan generator \(T^a\) is a linear combination of the corresponding
raising and lowering operators.  Because raising and lowering shift the
Cartan weight in opposite directions, for a fixed ordered pair of labels only
one of them has a nonzero matrix element; hence no cancellation occurs in
\(T^a\).  Therefore every non-Cartan generator has a nonzero matrix element
between different labels and changes the label, whereas \(T^3,T^8\) preserve
it.
\end{proof}

The Cartan code keeps only the two commuting checks generated by $T^3$ and
$T^8$.  The six non-Cartan generators are not imposed; this is the precise
sense in which the code is a relaxation of the full Gauss law.  The full
Gauss law imposes all eight generators and is studied in
Sec.~\ref{sec:fullgauss}.

\begin{definition}[Cartan code]\label{def:cartancode}
The Cartan code is the set of label configurations $c:E\to\mathcal L$ that
satisfy Eq.~\eqref{eq:cartancode} at every vertex.
\end{definition}

For a vertex $v$ define the Gauss generator
\begin{equation}
G^a_v=\sum_{\ell\in v}\tilde T^a_\ell,
\label{eq:Gv}
\end{equation}
where $\tilde T^a_\ell=T^a_\ell$ for $s_{v\ell}=+1$ and
$\tilde T^a_\ell=-T^{a*}_\ell$ for $s_{v\ell}=-1$.

\begin{theorem}[Cartan relaxation of the full Gauss law]\label{thm:relax}
Let
\[
\mathcal H_{\rm Cartan}=\operatorname{span}\{|c\rangle:\ c\in\mathcal C\},
\]
\[
\mathcal H_{\rm inv}=\{|\psi\rangle\in\mathcal H:\ G^a_v|\psi\rangle=0\ \ \forall a,v\}.
\]
Then
\[
\mathcal H_{\rm inv}\subseteq\mathcal H_{\rm Cartan},
\]
and the inclusion is strict in general.
\end{theorem}
\begin{proof}
\emph{Cartan action.}  For $|\psi\rangle\in\mathcal H_{\rm inv}$ we have
$G^3_v|\psi\rangle=G^8_v|\psi\rangle=0$ for every vertex $v$.  Write
$|\psi\rangle=\sum_{c\in\mathcal L^E}\psi_c|c\rangle$ and let
$\operatorname{supp}\psi=\{c:\psi_c\ne0\}$.  In the label basis the Cartan
vertex generators are diagonal.  For $a=3,8$ the generators $T^a$ are real
diagonal, so $T^{a*}=T^a$ and $\tilde T^a_\ell=s_{v\ell}T^a_\ell$.  With
$t_3(a),t_8(a)$ the diagonal entries of Eq.~\eqref{eq:cartanblocks},
\[
\tilde T^3_\ell|c\rangle=s_{v\ell}t_3(c_\ell)|c\rangle,\qquad
\tilde T^8_\ell|c\rangle=s_{v\ell}t_8(c_\ell)|c\rangle.
\]
Summing over \(\ell\in v\) and using \(W_3=2t_3\), \(W_8=2\sqrt3\,t_8\) gives
\[
G^3_v|c\rangle=\frac{\sigma_{v,3}(c)}{2}|c\rangle,\qquad
G^8_v|c\rangle=\frac{\sigma_{v,8}(c)}{2\sqrt3}|c\rangle.
\]
Here $\sigma_v(c)=(\sigma_{v,3}(c),\sigma_{v,8}(c))$ is the Cartan charge of
Eq.~\eqref{eq:sigma}.  Because the states \(|c\rangle\) are orthonormal and
\(G^3_v,G^8_v\) act diagonally on them, the equations
\(G^3_v|\psi\rangle=G^8_v|\psi\rangle=0\) imply
\[
\psi_c\,\sigma_{v,3}(c)=0,
\qquad
\psi_c\,\sigma_{v,8}(c)=0
\]
for every \(c\) and \(v\).  Hence every configuration \(c\) with
\(\psi_c\ne0\) satisfies \(\sigma_v(c)=0\), so \(c\in\mathcal C\) and
\(|\psi\rangle\in\mathcal H_{\rm Cartan}\).

\emph{Strict containment.}  Take the constant-label cycle codeword $c^\ast$ of
Sec.~\ref{sec:girth} with a nonzero label $a$ on the cycle links and label
$0$ elsewhere (for example, on prism-3).  It satisfies the Cartan checks, so
$|c^\ast\rangle\in\mathcal H_{\rm Cartan}$.  At a cycle vertex $v$ the two
cycle links carry the same label $a\ne0$ and all other incident links are
trivial.

The vertex singlet space is
\begin{align*}
\mathcal H_{\rm singlet}(v)
&=\{|\psi\rangle:G^a_v|\psi\rangle=0\ \forall a\}\\
&=\{|\psi\rangle:U_v|\psi\rangle=|\psi\rangle\ \forall U\in SU(3)\}.
\end{align*}
where
\[
U_v=\bigotimes_{\ell\in v}U_\ell,\qquad
U_\ell=\begin{cases}U,&s_{v\ell}=+1,\\U^\ast,&s_{v\ell}=-1.\end{cases}
\]
The operators \(G^a_v\) are the Lie-algebra generators of \(U_v\): for
\(U=\exp(i\theta^a T^a)\),
\[
U_v=\exp\!\bigl(i\theta^a G^a_v\bigr).
\]
Hence \(U_v|\psi\rangle=|\psi\rangle\) for all \(U\) is equivalent to
\(G^a_v|\psi\rangle=0\) for all \(a\).

If \(|c^\ast\rangle\) were a vertex singlet at \(v\), then for all $U$,
\[
U_v|c^\ast\rangle
=\bigotimes_{\ell\in v}U_\ell|c^\ast_\ell\rangle
=\bigotimes_{\ell\in v}|c^\ast_\ell\rangle.
\]
Equality of nonzero simple tensors implies each factor is a common
eigenvector: $U_\ell|c^\ast_\ell\rangle=\lambda_\ell(U)|c^\ast_\ell\rangle$
for all $U$.  A common eigenvector spans a one-dimensional representation of
SU(3); since SU(3) has no nontrivial one-dimensional representation,
$\lambda_\ell(U)=1$, so $U_\ell|c^\ast_\ell\rangle=|c^\ast_\ell\rangle$.  The
only SU(3)-invariant vector in $\mathcal R_{\rm link}$ is \(|0\rangle\), hence
$c^\ast_\ell=0$ for all $\ell\in v$, contradicting the nonzero labels on the
cycle links.  Hence \(|c^\ast\rangle\) is not a vertex singlet at \(v\), and
\[
\exists a\in\{1,\dots,8\}:\quad G^a_v|c^\ast\rangle\ne0.
\]
The Cartan checks give
\[
\sigma_v(c^\ast)=\sum_{\ell\in v}s_{v\ell}W(c^\ast_\ell)
=(+1)W(a)+(-1)W(a)=0,
\]
so
\begin{align*}
G^3_v|c^\ast\rangle&=\frac{\sigma_{v,3}(c^\ast)}{2}|c^\ast\rangle=0,\\
G^8_v|c^\ast\rangle&=\frac{\sigma_{v,8}(c^\ast)}{2\sqrt3}|c^\ast\rangle=0.
\end{align*}
Therefore the nonzero generator is non-Cartan:
\[
\exists a\in\{1,2,4,5,6,7\}:\quad G^a_v|c^\ast\rangle\ne0.
\]
\emph{Conclusion.}  Since
\(\mathcal H_{\rm inv}\subseteq\mathcal H_{\rm singlet}(v)\), this gives
$|c^\ast\rangle\notin\mathcal H_{\rm inv}$, and the inclusion is strict.
\end{proof}

\begin{table}[!t]
\centering
\small
\caption{The fundamental generators $t^a$ and their action on the weights.
The two Cartan generators are diagonal and preserve the label; the six
non-Cartan generators are Hermitian combinations of the root operators
$E_{\pm\alpha}$ and change the label, while $E_{+\alpha}$ and $E_{-\alpha}$
shift the weight by $+\alpha$ and $-\alpha$, respectively.  The $7\times7$
generators $T^a$ are given by Eq.~\eqref{eq:blockstructure}; the same shifts
apply in both blocks through the lifted root operators $\widehat E_{\pm\alpha}$.}
\label{tab:generators}
\begin{tabular}{lll}
\toprule
generator & type & action on weights \\
\midrule
$t^3,t^8$ & Cartan & diagonal, label-preserving \\
$t^1\pm it^2$ & $E_{\pm\alpha_1}$ & shift by $\pm\alpha_1$ \\
$t^6\pm it^7$ & $E_{\pm\alpha_2}$ & shift by $\pm\alpha_2$ \\
$t^4\pm it^5$ & $E_{\pm(\alpha_1+\alpha_2)}$ & shift by $\pm(\alpha_1+\alpha_2)$ \\
\bottomrule
\end{tabular}
\end{table}

\section{Girth theorem and exact counting}\label{sec:girth}

\subsection{Codewords, distance, and the cycle space}
A codeword is a configuration $c\in\mathcal C$.  Let $G=(V,E)$ be connected
with $|E|$ links, girth $g$, and let $M=|\mathcal C|$.  We use two rates: the
7-ary code rate per link and the logical rate per physical qubit,
\begin{equation}
R_7=\frac{\log_7 M}{|E|},\qquad
R_2=\frac{\log_2 M}{3|E|},
\label{eq:rate}
\end{equation}
where the second assumes a three-qubit encoding of each seven-level link.
The distance is the minimum Hamming distance between two codewords, with
\(d_{\mathrm H}\) from Eq.~\eqref{eq:distance},
\begin{equation}
d=\min_{c\ne c'\in\mathcal C}d_{\mathrm H}(c,c').
\label{eq:dist}
\end{equation}
For $c,c'\in\mathcal C$ define the weight difference
\begin{equation}
\delta_\ell=W[c_\ell]-W[c'_\ell]\in\mathbb Z^2.
\label{eq:delta}
\end{equation}
Since $W$ is injective, $\delta_\ell=0\iff c_\ell=c'_\ell$; hence
$S=\{\ell:\delta_\ell\ne0\}=\{\ell:c_\ell\ne c'_\ell\}$ and
$|S|=d_{\mathrm H}(c,c')$.  Because Eq.~\eqref{eq:sigma} is linear in $W$,
the difference satisfies the homogeneous equations
\begin{equation}
\sum_{\ell\in v}s_{v\ell}\delta_\ell=0
\qquad\text{for every }v\in V.
\label{eq:homogeneous}
\end{equation}
The support $S=\{\ell:\delta_\ell\ne0\}$ is therefore a cycle-space object of
the graph: it is a union of cycles.

\begin{figure}[!t]
\centering
\begin{tikzpicture}[>=stealth,font=\scriptsize,scale=0.85,
  every node/.style={inner sep=1.5pt}]
% (a) theta graph
\begin{scope}
  \coordinate (A) at (0,1);
  \coordinate (B) at (2.2,1);
  \fill (A) circle (1.6pt) node[left] {$v_0$};
  \fill (B) circle (1.6pt) node[right] {$v_1$};
  \draw[dir] (A) to[bend left=35] node[above] {$\ell_1$} (B);
  \draw[dir] (A) -- node[above] {$\ell_2$} (B);
  \draw[dir] (B) to[bend left=35] node[below] {$\ell_3$} (A);
  \node[below] at (1.1,-0.55) {(a) girth $2$};
\end{scope}
% (b) prism-2
\begin{scope}[shift={(4.6,0)}]
  \coordinate (TL) at (0,2);
  \coordinate (TR) at (2.2,2);
  \coordinate (BL) at (0,0);
  \coordinate (BR) at (2.2,0);
  \fill (TL) circle (1.6pt) node[above left] {$v_0$};
  \fill (TR) circle (1.6pt) node[above right] {$v_1$};
  \fill (BL) circle (1.6pt) node[below left] {$v_2$};
  \fill (BR) circle (1.6pt) node[below right] {$v_3$};
  \draw[dir] (TL) to[bend left=18] node[above] {$\ell_0$} (TR);
  \draw[dir] (TR) to[bend left=18] node[below] {$\ell_1$} (TL);
  \draw[dir] (BL) to[bend left=18] node[above] {$\ell_2$} (BR);
  \draw[dir] (BR) to[bend left=18] node[below] {$\ell_3$} (BL);
  \draw[dir] (TL) -- node[left] {$\ell_4$} (BL);
  \draw[dir] (TR) -- node[right] {$\ell_5$} (BR);
  \node[below] at (1.1,-0.7) {(b) girth $2$};
\end{scope}
% (c) prism-3
\begin{scope}[shift={(0,-4.2)}]
  \coordinate (T1) at (0,1.6);
  \coordinate (T2) at (2.2,1.6);
  \coordinate (T3) at (1.1,2.7);
  \coordinate (B1) at (0,0);
  \coordinate (B2) at (2.2,0);
  \coordinate (B3) at (1.1,-1.1);
  \fill (T1) circle (1.6pt);
  \fill (T2) circle (1.6pt);
  \fill (T3) circle (1.6pt);
  \fill (B1) circle (1.6pt);
  \fill (B2) circle (1.6pt);
  \fill (B3) circle (1.6pt);
  \draw[dir] (T1) -- (T2);
  \draw[dir] (T2) -- (T3);
  \draw[dir] (T3) -- (T1);
  \draw[dir] (B1) -- (B2);
  \draw[dir] (B2) -- (B3);
  \draw[dir] (B3) -- (B1);
  \draw[dir] (T1) -- (B1);
  \draw[dir] (T2) -- (B2);
  \draw[dir] (T3) -- (B3);
  \node[below] at (1.1,-1.55) {(c) girth $3$};
\end{scope}
% (d) K_{3,3}
\begin{scope}[shift={(4.6,-4.2)}]
  \foreach \i/\x in {1/0,2/1.1,3/2.2} {
    \fill (\x,1.6) circle (1.6pt);
    \fill (\x,0) circle (1.6pt);
  }
  \node[above,inner sep=0.5pt] at (0,1.6) {$t_1$};
  \node[above,inner sep=0.5pt] at (1.1,1.6) {$t_2$};
  \node[above,inner sep=0.5pt] at (2.2,1.6) {$t_3$};
  \node[below,inner sep=0.5pt] at (0,0) {$b_1$};
  \node[below,inner sep=0.5pt] at (1.1,0) {$b_2$};
  \node[below,inner sep=0.5pt] at (2.2,0) {$b_3$};
  % thin edges
  \draw[dirnear] (0,1.6) -- (2.2,0);
  \draw[dirnear] (1.1,1.6) -- (2.2,0);
  \draw[dirnear] (2.2,1.6) -- (0,0);
  \draw[dirnear] (2.2,1.6) -- (1.1,0);
  \draw[dirnear] (2.2,1.6) -- (2.2,0);
  % highlighted 4-cycle t1-b1-t2-b2-t1, consistently oriented
  \draw[dirnear,line width=1.3pt] (0,1.6) -- (0,0);
  \draw[dirnear,line width=1.3pt] (0,0) -- (1.1,1.6);
  \draw[dirnear,line width=1.3pt] (1.1,1.6) -- (1.1,0);
  \draw[dirnear,line width=1.3pt] (1.1,0) -- (0,1.6);
  \node[below] at (1.1,-0.7) {(d) girth $4$};
\end{scope}
\end{tikzpicture}
\caption{Examples of graphs used in the text.  (a) Theta graph, girth \(2\).
(b) Prism-2: four vertices and six links; the parallel pairs form two
2-cycles, girth \(2\).  (c) Prism-3, girth \(3\).  (d) \(K_{3,3}\), girth
\(4\); the 4-cycle \(t_1 b_1 t_2 b_2 t_1\) is highlighted.  Arrows show link
orientations; flipping one conjugates its label and leaves the distance
unchanged (Corollary~\ref{cor:orientation}).}
\label{fig:graphs}
\end{figure}
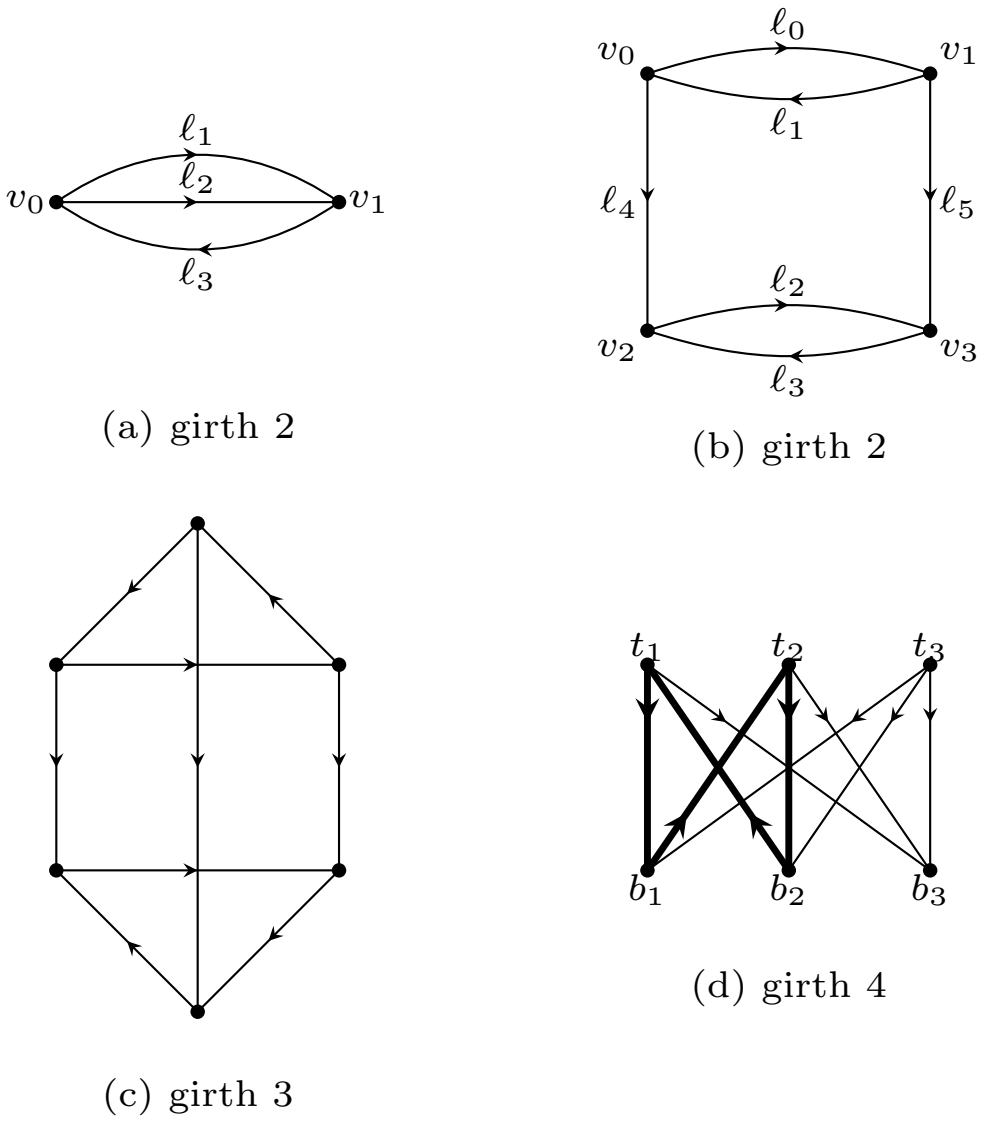

Recall that the girth \(g(G)\) is the minimum number of edges in a cycle of
\(G\), with \(g(G)=\infty\) if \(G\) is acyclic.  For a multigraph, a pair of
parallel edges is a 2-cycle.  Examples of the graphs used below, with one
choice of link orientations, are shown in Fig.~\ref{fig:graphs}.

\begin{theorem}[Girth theorem for the Cartan code]\label{thm:girth}
For a finite connected loopless graph, with parallel edges allowed and at least
one cycle, the Cartan-code classical Hamming distance equals the graph girth,
\begin{equation}
d=g.
\label{eq:d=g}
\end{equation}
\end{theorem}
\begin{proof}
\emph{Lower bound.}  Suppose the support $S$ of a nonzero $\delta$ were a
forest.  A leaf vertex of the forest has exactly one incident link
$\ell\in S$.  At that vertex Eq.~\eqref{eq:homogeneous} reduces to
$s_{v\ell}\delta_\ell=0$, hence $\delta_\ell=0$, a contradiction.  Therefore
$S$ contains a cycle and
\begin{equation}
d_{\mathrm H}(c,c')=|S|\ge g.
\label{eq:lower}
\end{equation}
Since $d=\min_{c\ne c'}d_{\mathrm H}(c,c')$, this gives $d\ge g$.

\emph{Upper bound.}  Let $C\subseteq E$ be a shortest cycle of length $g$.
Orient $C$ consistently and assign the same nonzero label $a\in\mathcal L$
to every link of $C$, and the trivial label $0$ to every link outside $C$.
At each vertex of $C$ one incident cycle link is incoming and one is outgoing,
so the two contributions cancel in Eq.~\eqref{eq:sigma}.  Vertices not on $C$
see only trivial labels.  Denote this configuration by \(c^\ast\); it is a
codeword of weight \(g\).  Since the all-zero configuration is also a codeword
and differs from \(c^\ast\) on exactly the \(g\) cycle links,
\[
d\le d_{\mathrm H}(c^\ast,0)=g.
\]
Together with Eq.~\eqref{eq:lower} this proves Eq.~\eqref{eq:d=g}.
\end{proof}

\begin{corollary}[Orientation independence of the Hamming distance]\label{cor:orientation}
The distance is independent of the choice of link orientations.
\end{corollary}
\begin{proof}
Define the charge-conjugation map \(\phi:\mathcal L\to\mathcal L\) by
\(W[\phi(u)]=-W[u]\).  Since the seven weights in Eq.~\eqref{eq:weights} are
distinct, this defines \(\phi\) uniquely.  The weight table gives
\[
\phi(0)=0,\qquad \phi(i)=\bar i,\qquad \phi(\bar i)=i,
\]
so \(\phi\) is a bijection.  For an arbitrary subset \(S\subseteq E\), define
the partial charge-conjugation map
\[
(\phi_S c)_\ell=
\begin{cases}
\phi(c_\ell), & \ell\in S,\\
c_\ell, & \ell\notin S.
\end{cases}
\]

Let \(\mathcal C_S\) denote the Cartan code for the orientation assignment
obtained by reversing the links in \(S\).  Its Cartan charge is
\[
\sigma_v^{(S)}(c)
=
\sum_{\ell\notin S}s_{v\ell}W[c_\ell]
+
\sum_{\ell\in S}(-s_{v\ell})W[c_\ell],
\]
and
\[
\mathcal C_S
=
\left\{
c:E\to\mathcal L:
\sigma_v^{(S)}(c)=0\ \ \forall v
\right\}.
\]

For every \(c\) and \(v\),
\(\sigma_v^{(S)}(\phi_S(c))=\sigma_v(c)\):
\[
\begin{aligned}
\sigma_v^{(S)}(\phi_S(c))
&=\sum_{\ell\notin S}s_{v\ell}W[c_\ell]
+\sum_{\ell\in S}(-s_{v\ell})W[\phi(c_\ell)]\\
&=\sum_{\ell\notin S}s_{v\ell}W[c_\ell]
+\sum_{\ell\in S}(-s_{v\ell})(-W[c_\ell])\\
&=\sum_{\ell\in E}s_{v\ell}W[c_\ell]
=\sigma_v(c).
\end{aligned}
\]
The equality \(\sigma_v^{(S)}(\phi_S(c))=\sigma_v(c)\) gives
\[
c\in\mathcal C
\quad\Longleftrightarrow\quad
\phi_S(c)\in\mathcal C_S.
\]
Since \(\phi_S^2=\mathrm{id}\), applying \(\phi_S\) gives the
reversed-orientation code
\[
\mathcal C_S=\{\phi_S(c):c\in\mathcal C\}.
\]
The map \(\phi_S\) is a bijection on each link, so it preserves Hamming
distance:
\[
d_{\mathrm H}\bigl(\phi_S(c),\phi_S(c')\bigr)
=d_{\mathrm H}(c,c').
\]
Hence \(\mathcal C_S\) has the same distance as \(\mathcal C\).  Since
\(S\subseteq E\) is arbitrary, the distance is independent of the orientation
choice.
\end{proof}

The code itself depends on the orientation convention.  Reversing a subset
\(S\subseteq E\) maps the code to its partial charge-conjugate image under
\(\phi_S\), which acts by \(\phi(u)=\bar u\) on links in \(S\) and by the
identity on links outside \(S\).  Hence the code space changes, while its
dimension, distance, weight enumerator, and symmetric label-flip decoder
benchmark are invariant.

\subsection{Exact tensor-network counting}

\paragraph*{Vertex tensor.}  Direct enumeration of the \(7^{|E|}\)
configurations is exponential.  For a vertex \(v\) of degree \(d_v\) with
incident links \(\ell_1,\dots,\ell_{d_v}\), define the rank-\(d_v\) indicator
tensor
\begin{equation}
A_v(c_1,\dots,c_{d_v})=
\begin{cases}
1, & \displaystyle\sum_{i=1}^{d_v}s_{v\ell_i}W[c_i]=0,\\[2pt]
0, & \text{otherwise}.
\end{cases}
\label{eq:vertextensor}
\end{equation}
For the cubic graphs \(d_v=3\), so \(A_v\) is a \(7\times7\times7\) array;
in general each index runs over the seven labels \(\mathcal L\).

\paragraph*{Full contraction.}  The number of codewords is the full contraction
\begin{equation}
M=\sum_{\{c_\ell\}}\prod_{v\in V}
A_v(c_{\ell_1(v)},\dots,c_{\ell_{d_v}(v)})
=\operatorname{contr}\!\left(\bigotimes_{v\in V}A_v\right).
\label{eq:count}
\end{equation}
Since \(A_v\) is the indicator of the Cartan check at \(v\),
\[
\begin{aligned}
M&=\sum_{\{c_\ell\}}\prod_{v}\mathbf 1[\sigma_v(c)=0]\\
&=\#\{c:E\to\mathcal L:\ \sigma_v(c)=0\ \forall v\}
=|\mathcal C|.
\end{aligned}
\]
Thus the contraction is exact: summing over the seven labels of each link
simultaneously enforces all vertex constraints.

\paragraph*{Elimination order.}  We evaluate Eq.~\eqref{eq:count} by eliminating
one link at a time.  An intermediate tensor \(T\) is stored together with its
set of open link indices \(I(T)\).  Eliminating a link \(\ell\) contracts all
tensors that contain \(\ell\),
\begin{equation}
T_{\rm new}(\text{boundary})
=\sum_{c=0}^{6}\prod_{T:\,\ell\in I(T)}T(\dots,c),
\label{eq:eliminate}
\end{equation}
and removes \(\ell\) from the network.  We repeat until no open indices remain;
the final scalar is \(M\).

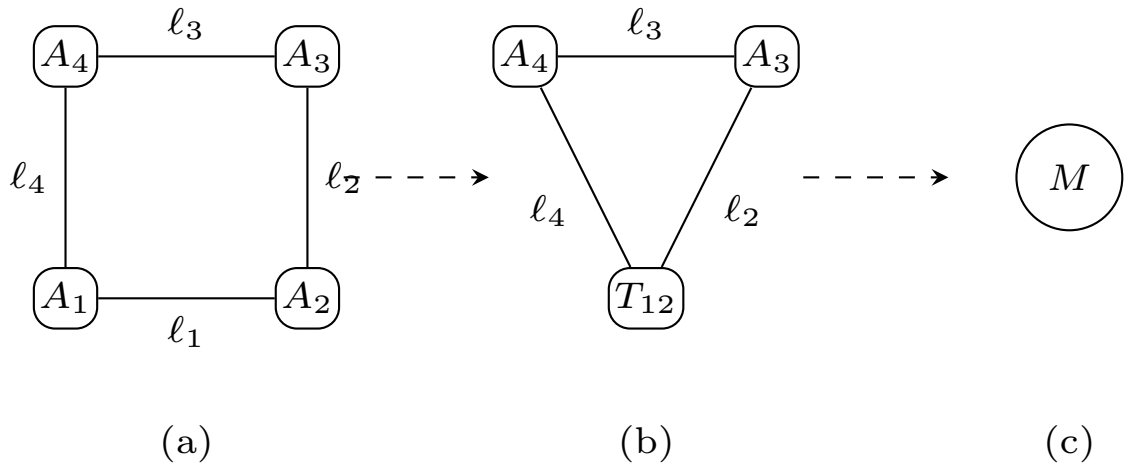
\begin{figure}[!t]
\centering
\begin{tikzpicture}[>=stealth,font=\scriptsize,scale=0.8,
  box/.style={draw,rounded corners,inner sep=1pt,minimum size=4mm}]
% (a)
\begin{scope}
  \node[box] (A1) at (0,0) {$A_1$};
  \node[box] (A2) at (2,0) {$A_2$};
  \node[box] (A3) at (2,2) {$A_3$};
  \node[box] (A4) at (0,2) {$A_4$};
  \draw (A1)--(A2) node[midway,below] {$\ell_1$};
  \draw (A2)--(A3) node[midway,right] {$\ell_2$};
  \draw (A3)--(A4) node[midway,above] {$\ell_3$};
  \draw (A4)--(A1) node[midway,left] {$\ell_4$};
  \node[below] at (1,-0.9) {(a)};
\end{scope}
\draw[->,dashed] (2.3,1) -- (3.5,1);
% (b)
\begin{scope}[shift={(3.8,0)}]
  \node[box] (T) at (1,0) {$T_{12}$};
  \node[box] (B3) at (2,2) {$A_3$};
  \node[box] (B4) at (0,2) {$A_4$};
  \draw (T)--(B3) node[midway,below right] {$\ell_2$};
  \draw (B4)--(T) node[midway,below left] {$\ell_4$};
  \draw (B3)--(B4) node[midway,above] {$\ell_3$};
  \node[below] at (1,-0.9) {(b)};
\end{scope}
\draw[->,dashed] (6.1,1) -- (7.3,1);
% (c)
\begin{scope}[shift={(7.6,0)}]
  \node[circle,draw,minimum size=7mm] (M) at (0.7,1) {$M$};
  \node[below] at (0.7,-0.9) {(c)};
\end{scope}
\end{tikzpicture}
\caption{Tensor-network contraction (schematic four-link cycle).  (a)
Tensors \(A_v\) at vertices and bonds \(\ell_i\) of dimension \(7\).  (b)
Eliminating \(\ell_1\) contracts \(A_1,A_2\) into
\(T_{12}=\sum_{c=0}^6 A_1(\dots,c)A_2(c,\dots)\).  (c) A randomized greedy
minimum-rank order reduces the network to the scalar \(M=|\mathcal C|\).}
\label{fig:contraction}
\end{figure}

The cost of one step is determined by the number \(k\) of open indices of the
new tensor: the sum in Eq.~\eqref{eq:eliminate} has \(7^{k+1}\) terms, so the
step costs \(\mathcal O(7^{k+1})\).  If \(R_{\max}\) is the maximum \(k\)
over a chosen elimination order, the total cost is
\(\mathcal O(|E|\,7^{R_{\max}+1})\), up to implementation-dependent constant
factors.  The quantity \(R_{\max}\) is the induced width of that order and is
not assumed to be the optimal graph treewidth or pathwidth.  The contraction step and the
reduction to a scalar are illustrated in Fig.~\ref{fig:contraction}.

\paragraph*{Randomized greedy minimum-rank order.}
We construct an elimination order before performing the numerical contraction.
The construction is a purely structural simulation: it tracks only the
open-index sets \(I(T)\) of the intermediate tensors and does not contract
tensor values.

For a candidate link \(\ell\), let
\[
U(\ell)
=
\bigcup_{T:\,\ell\in I(T)} I(T)
\]
be the union of the open indices of all current tensors containing \(\ell\).
Eliminating \(\ell\) would create a new tensor with
\[
r(\ell)=|U(\ell)|-1
\]
open indices, which is the primary score (smaller is better).  As a secondary
score we use the number
\[
n(\ell)=|\{T:\ell\in I(T)\}|
\]
of current tensors containing \(\ell\).

Fix an integer \(\kappa\ge1\).  At each step of one trial, we choose uniformly
at random among the \(\kappa\) candidate links with the smallest lexicographic
score \((r(\ell),n(\ell))\), update the tensor connectivity, and record the
resulting rank.  If link \(\ell_t\) is eliminated at step \(t\), let
\[
r_t=r(\ell_t)=|U(\ell_t)|-1;
\]
thus \(r_t\) is the number of open indices of the intermediate tensor created at
step \(t\).  A complete trial produces an order
\((\ell_1,\dots,\ell_{|E|})\) and the score
\[
R_{\max}=\max_t r_t,
\qquad
R_{\rm sum}=\sum_t r_t.
\]
Each trial starts from the original tensor network and uses independent random
choices.  We use \(\kappa=3\) and 200 independent trials, and keep the order
minimizing \((R_{\max},R_{\rm sum})\) lexicographically: first minimize
\(R_{\max}\), and break ties by minimizing \(R_{\rm sum}\).

Only after the best order has been selected do we perform the actual tensor
contraction.  Following this fixed order, at step \(t\) we multiply all current
tensors containing \(\ell_t\), sum over \(c_{\ell_t}=0,\dots,6\), and replace
them by the resulting intermediate tensor.  The final scalar is \(M\).  The
exact contraction is independent of the elimination order; the randomized order
search affects only computational cost, not the contracted value.

\paragraph*{Complexity and verification.}  For the graphs of
Table~\ref{tab:su3} the selected orders have induced widths
\(R_{\max}=3\) (prism-2), \(5\) (prism-8), \(7\) (prism-12 and Heawood), and
\(11\) (Nauru and GP(13,5)), all far below \(|E|\).  These are widths of the
reported heuristic orders, not certified optimal graph widths.  This makes
the 36-link Nauru graph and the 39-link generalized Petersen graph feasible,
whereas direct enumeration of Nauru timed out after two hours at thirteen
million codewords.  For prism-2 to prism-7, the Petersen graph and the Heawood
graph, the tensor-network counts agree with direct enumeration.

\begin{table}[!t]
\centering
\small
\setlength{\tabcolsep}{3pt}
\caption{SU(3) Cartan-code parameters.  The classical Hamming (\(X\)-type)
distance equals the girth, and the rate is $R_7=\log_7 M/|E|$.}
\label{tab:su3}
\begin{tabular}{lccccc}
\toprule
graph & links & vertices & girth & codewords & rate $R_7$ \\
\midrule
prism-2 & 6 & 4 & 2 & 145 & 0.426 \\
prism-3 & 9 & 6 & 3 & 445 & 0.348 \\
prism-4 & 12 & 8 & 4 & 1,573 & 0.315 \\
prism-6 & 18 & 12 & 4 & 22,825 & 0.287 \\
prism-8 & 24 & 16 & 4 & 374,389 & 0.275 \\
prism-12 & 36 & 24 & 4 & 126,107,557 & 0.266 \\
Petersen & 15 & 10 & 5 & 5,119 & 0.293 \\
Heawood & 21 & 14 & 6 & 61,015 & 0.270 \\
Nauru & 36 & 24 & 6 & 29,075,341 & 0.245 \\
GP(13,5) & 39 & 26 & 7 & 93,787,873 & 0.242 \\
GP(14,5) & 42 & 28 & 6 & 349,085,035 & 0.241 \\
\bottomrule
\end{tabular}
\end{table}

Table~\ref{tab:su3} lists the parameters.  For larger prisms, the same
tensor-network contraction gives \(R_7=0.2634\) at prism-20 (60 links) and
\(0.2632\) at prism-24 (72 links).  The computed rates therefore appear to
approach about \(0.263\), although these finite-size values do not by
themselves prove an asymptotic rate.  The distance stays four, so the family is
not asymptotically good.  The
Heawood and Nauru graphs both have girth six, but Heawood has the higher
$R_7$ ($0.270$ versus $0.245$): adding links does not automatically improve
the rate.  The generalized Petersen graph GP(13,5) has girth seven and
$R_7=0.242$, giving a $d=7$ member of the family.

\section{Comparison with a GF(2) cycle code and resources}

\subsection{The GF(2) ladder cycle-code baseline}
Consider the two-leg ladder with \(N\) square plaquettes.  Label the top and
bottom vertices by \(t_0,\dots,t_N\) and \(b_0,\dots,b_N\), respectively.
There are \(2N\) rail links, \(t_{i-1}t_i\) and \(b_{i-1}b_i\)
(\(i=1,\dots,N\)), and \(N+1\) rung links \(t_i b_i\)
(\(i=0,\dots,N\)).  Hence
\[
V=2(N+1),\qquad |E|=3N+1.
\]
The bulk vertices are three-valent and the four end vertices are two-valent.

For an SU(2)-inspired resource baseline we use the associated classical GF(2)
incidence cycle code.  This is a binary \(Z\)-stabilizer code; the
representation-level mapping to an SU(2) \(j_{\max}=1/2\) Gauss law is not
needed for the counting below and is not derived here.  One qubit is assigned to each link, with
computational basis \(|x_\ell\rangle\), \(x_\ell\in\{0,1\}\), and every vertex
\(v\) imposes the parity check
\[
\sum_{\ell\in v}x_\ell=0\pmod2.
\]
Equivalently, the check operator at \(v\) is
\[
Z_v=\prod_{\ell\in v}Z_\ell,
\]
and the code is the kernel of the vertex-link incidence matrix
\[
H_{v\ell}=
\begin{cases}
1,&\ell\in v,\\
0,&\ell\notin v.
\end{cases}
\]
At a bulk vertex this is a three-link even-parity check; at a boundary vertex
it is a two-link even-parity check.

Here \(N\) is the number of square plaquettes of the ladder, while \(n\) is the
number of physical qubits,
\[
n=|E|=3N+1.
\]
The parameter \(k\) is the number of logical qubits, so the code space has
dimension \(2^k\).  The distance \(d_X\) is the classical \(X\)-distance,
i.e.\ the minimum Hamming weight of a nontrivial logical \(X\) operator.

\begin{lemma}[Parameters of the GF(2) ladder cycle code]\label{lem:laddercode}
For the two-leg ladder with \(N\) plaquettes, the code uses \(n=3N+1\)
physical qubits and encodes \(k=N\) logical qubits, with classical
\(X\)-distance \(d_X=4\):
\begin{equation}
[n,k,d_X]=[3N+1,\,N,\,4].
\label{eq:su2ladder}
\end{equation}
\end{lemma}
\begin{proof}
The incidence matrix of a connected graph over \(\mathbb F_2\) has rank \(V-1\);
here \(V-1=2N+1\).  Therefore
\[
k=|E|-\operatorname{rank}H
=3N+1-(2N+1)=N.
\]
A vector \(x\in\ker H\) corresponds to an even subgraph of the ladder, i.e. a
disjoint union of cycles.  The shortest cycle is a square plaquette, of length
four, so the minimum nonzero codeword weight is \(d_X=4\).  Because only
\(Z\)-type checks are present, the full quantum distance is one.
\end{proof}

\subsection{Resource accounting}
\begin{figure}[!t]
\centering
\begin{tikzpicture}
\begin{axis}[
  width=\columnwidth,
  height=0.62\columnwidth,
  xlabel={\(N\) (plaquettes)},
  ylabel={logical bits per physical qubit},
  xmin=0, xmax=13,
  ymin=0.20, ymax=0.35,
  legend pos=north west,
  legend style={font=\scriptsize,draw=none},
  tick label style={font=\scriptsize},
  label style={font=\scriptsize},
]
\addplot[mark=*,color=blue] coordinates {
  (1,0.2339) (2,0.2359) (3,0.2393) (4,0.2409)
  (5,0.2419) (6,0.2426) (7,0.2431) (8,0.2434)
  (9,0.2437) (10,0.2440) (11,0.2442) (12,0.2443)
};
\addlegendentry{SU(3) \(R_2\)}
\addplot[mark=square*,color=red] coordinates {
  (1,0.2500) (2,0.2857) (3,0.3000) (4,0.3077)
  (5,0.3125) (6,0.3158) (7,0.3182) (8,0.3200)
  (9,0.3214) (10,0.3226) (11,0.3235) (12,0.3243)
};
\addlegendentry{GF(2) \(N/(3N+1)\)}
\end{axis}
\end{tikzpicture}
\caption{Information bits per physical qubit versus the number of plaquettes
\(N\) for the SU(3) Cartan code and the GF(2) ladder cycle code.}
\label{fig:resources}
\end{figure}
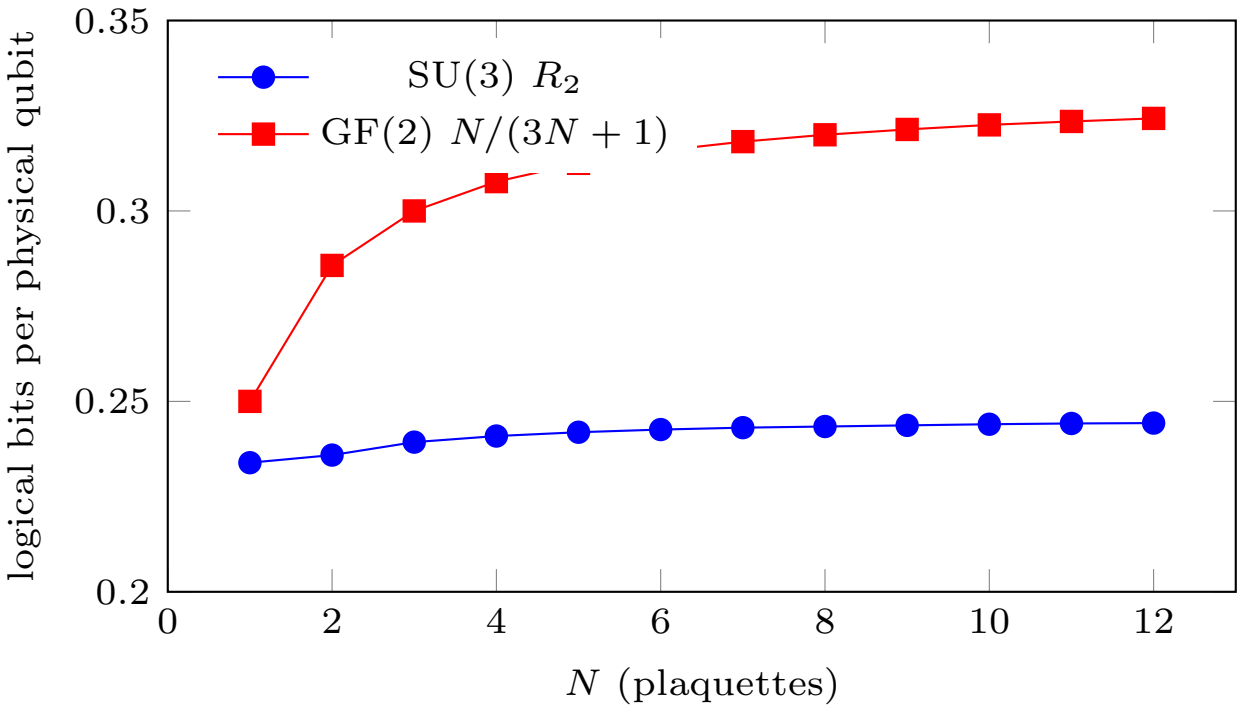

For the SU(3) diagonal code each seven-level link is encoded into three
qubits (eight states, one leakage state).  The quantity \(\log_2 M\) is an
effective information content, generally not an integer \(k\) or the logical
space of an explicitly constructed qubit-stabilizer code.  The corresponding
information rate is
\begin{equation}
R_2=R_{\rm SU(3)}=\frac{\log_2 M}{3|E|},
\label{eq:Rsu3}
\end{equation}
while the GF(2) ladder cycle code uses one qubit per link and \(k=N\) logical
qubits,
\begin{equation}
R_{\rm GF(2)}=\frac{k}{|E|}=\frac{N}{3N+1}.
\label{eq:Rsu2}
\end{equation}
Table~\ref{tab:resources} compares the two codes on the same ladders, and
Fig.~\ref{fig:resources} plots the rates against \(N\).  The GF(2) rate
increases toward \(1/3\), while the SU(3) rate increases slowly with \(N\).
The GF(2) code has the higher rate per physical qubit, as expected from its
smaller local dimension; the SU(3) code is useful as a gauge-invariant
benchmark, not as a more efficient memory.

\begin{table}[!t]
\centering
\small
\setlength{\tabcolsep}{2.5pt}
\caption{Resource comparison on two-leg ladders.  The SU(3) rate
$R_2=\log_2 M/(3|E|)$ is effective information bits per physical qubit with
three qubits per link; the GF(2) rate is logical qubits per physical qubit.}
\label{tab:resources}
\footnotesize
\setlength{\tabcolsep}{1.8pt}
\begin{tabular}{lccccc}
\toprule
$N$ & links & SU(3) bits & SU(3) $R_2$ & GF(2) $[n,k,d_X]$ & GF(2) rate \\
\midrule
2 & 7 & 4.95 & 0.236 & [7,2,4] & 0.286 \\
4 & 13 & 9.39 & 0.241 & [13,4,4] & 0.308 \\
6 & 19 & 13.83 & 0.243 & [19,6,4] & 0.316 \\
8 & 25 & 18.26 & 0.243 & [25,8,4] & 0.320 \\
10 & 31 & 22.69 & 0.244 & [31,10,4] & 0.323 \\
12 & 37 & 27.12 & 0.244 & [37,12,4] & 0.324 \\
\bottomrule
\end{tabular}
\end{table}

\section{No-go for direct Pauli quantization}\label{sec:nogo}

\begin{definition}[Genuine SU(3) code]\label{def:genuine}
A genuine SU(3) code is a subspace
\(\mathcal C\subseteq\mathcal H=\bigotimes_{\ell}\mathcal H_\ell\) such that:
\begin{enumerate}
\item[(i)] \(G^a_v|\psi\rangle=0\) for all \(a=1,\dots,8\), all \(v\), and all
\(|\psi\rangle\in\mathcal C\);
\item[(ii)] the algebra of gauge-invariant logical operators on \(\mathcal C\),
\[
\mathcal L(\mathcal C)
=\{O|_{\mathcal C}:O\in\operatorname{End}(\mathcal H),\
O\mathcal C\subseteq\mathcal C,\ [O,G_v^a]=0\ \forall v,a\},
\]
is noncommutative.  An element of \(\mathcal L(\mathcal C)\) is called trivial
if it is a scalar multiple of \(I_{\mathcal C}\).  Equivalently, there exist
\(O_1,O_2\) such that
\([O_1|_{\mathcal C},O_2|_{\mathcal C}]\ne0\);
\item[(iii)] the Knill--Laflamme~detectability~distance defined in
Sec.~\ref{sec:background} satisfies \(d\ge2\).
\end{enumerate}
Thus ``protected'' here means that every single-link error is detectable;
correcting an arbitrary single-link error requires \(d\ge3\).  Condition (ii)
implies \(\dim\mathcal C\ge2\).
\end{definition}
The definition applies directly to stabilizer and general subspace codes.
A subsystem version requires an additional gauge algebra and a corresponding
modulo-gauge definition of its logical operators and distance.  Ancillas may
be included by enlarging the local Hilbert factors, with the error-weight
convention stated explicitly.  A genuine code is not the Cartan code, which
imposes only \(T^3,T^8\), and not merely a finite-subgroup code such as \(Z_3\)
or \(S_3\).

A genuine SU(3) code imposes all eight Gauss generators, including the six
off-diagonal root generators.  By contrast, a nontrivial pure \(Z\)-check code
is classical in the computational basis and has full quantum distance one, but
its complete normalizer logical algebra need not be commutative.  The Cartan
code is therefore excluded by its lack of protection and by imposing only the
Cartan constraints, not by a general assertion that every pure \(Z\)-check
code has a commutative logical algebra.

In this section we attempt to construct explicit Pauli or qudit-stabilizer
codes from the seven Cartan labels.  Each natural route is written as an
explicit encoding map, and its checks are tested against the
Pauli/qudit-stabilizer (or subsystem-code) definitions of Sec.~\ref{sec:background}
and the genuine-code conditions of Definition~\ref{def:genuine}.  The four
minimal candidates are: (i) one \(p\)-level qudit with an affine scalar
encoding \(W:\mathbb F_p\to\mathbb F_p^2\), which would turn the Cartan check
into a linear \(Z_p\) constraint; (ii) three qubits with an affine parity
encoding; (iii) a single-link subsystem gauge; and (iv) the adjoint
representation with two qutrits and an ancilla.

The logical-algebra and distance requirements parallel those of
qudit-stabilizer codes; the difference is that an abelian Pauli stabilizer
group is replaced by the non-Abelian eight-generator Gauss law and logical
operators need not be Pauli.

The four subsections below show that every explicit direct Pauli ansatz above
is obstructed.  These are constructive no-go statements for the routes
considered, not a no-go for SU(3) quantum codes in general: they identify where
a genuine construction must depart from a direct Pauli encoding of the Cartan
labels, for example by using nonlinear or multi-qudit encodings, subsystem or
ancilla-assisted constructions, non-Pauli stabilizers, a different truncation,
or a topological subgroup code.

\subsection{No affine GF($p$) encoding for $p\ge 7$}

A finite field is a field with finitely many elements.  Its order is a prime
power \(q=p^n\), and for each prime power there is a unique field up to
isomorphism, denoted \(\mathbb F_q\).  In this paper only the prime field
\[
\begin{aligned}
\mathbb F_p&=\mathrm{GF}(p)=\{0,1,\dots,p-1\},\\
a+b&=(a+b)\bmod p,\qquad
ab=(ab)\bmod p.
\end{aligned}
\]
is used, with \(p\) prime; every nonzero element has a multiplicative inverse
modulo \(p\).

\begin{theorem}[No affine scalar GF(\(p\)) encoding for \(p\ge7\)]\label{thm:affine}
Let \(p\ge7\) be prime.  There is no affine injective map
\begin{equation}
W:\mathbb F_p\to\mathbb F_p^2,\qquad
W(x)=a x+b,\qquad a,b\in\mathbb F_p^2,
\label{eq:affine}
\end{equation}
whose image contains \(w_1=(1,1)\), \(w_2=(-1,1)\), and
\(w_3=(0,-2)\), interpreted as vectors in \(\mathbb F_p^2\) by reduction
modulo \(p\).
\end{theorem}
\begin{proof}
Assume such a map exists and let \(x_1,x_2,x_3\in\mathbb F_p\) satisfy
\(W(x_i)=w_i\) in \(\mathbb F_p^2\).  Injectivity implies \(a\ne0\), so
\(w_1,w_2,w_3\) lie on the affine line \(b+\mathbb F_p a\).  Equivalently,
\[
w_2-w_1=a(x_2-x_1),\qquad
w_3-w_1=a(x_3-x_1)
\]
in \(\mathbb F_p^2\), so the two difference vectors are linearly dependent
and
\[
\det(w_2-w_1,w_3-w_1)=0\quad\text{in }\mathbb F_p.
\]
On the other hand,
\begin{equation}
\det(w_2-w_1,w_3-w_1)
=\det\begin{pmatrix}-2&-1\\0&-3\end{pmatrix}=6.
\label{eq:det6}
\end{equation}
Thus \(6\equiv0\pmod p\), i.e. \(p\mid6\), contradicting \(p\ge7\).
\end{proof}

\paragraph*{Small primes.}
The determinant \(6\) vanishes in \(\mathbb F_p\) only for \(p=2,3\).
For \(p=2\), \(w_1\equiv w_2\equiv(1,1)\) and \(w_3\equiv(0,0)\pmod2\), so
the three fundamental weights reduce to only two distinct points of
\(\mathbb F_2^2\).  An injective affine map such as \(W(x)=x(1,1)\) can
contain this two-point set, but it cannot separate \(w_1\) from \(w_2\) as
distinct preimages; the mod-2 encoding is therefore degenerate.  For
\(p=3\), the map
\[
W:\mathbb F_3\to\mathbb F_3^2,\qquad W(x)=(x,1)
\]
is injective and sends \(0,1,2\) to \(w_3,w_1,w_2\).  For every prime
\(p\ge5\) the three weights are distinct and the determinant obstruction
applies.  The bound \(p\ge7\) in Theorem~\ref{thm:affine} is the range
used in the main construction; the determinant obstruction itself already
holds for every prime \(p\ge5\).

This closes the affine single-variable GF($p$) route: together with the
small-prime cases, no affine single-qudit encoding
\(W:\mathbb F_p\to\mathbb F_p^2\) can encode all seven Cartan labels for any
prime \(p\) (for \(p<7\) there are fewer than seven states, while \(p\ge7\) is
excluded by Theorem~\ref{thm:affine}).  Nonlinear or multi-qudit encodings
are not excluded.  Moreover, even a successful affine map would address only the two Cartan
weight components.  To see what kind of code it produces, write a basis state
as \(|x_1,\dots,x_{|E|}\rangle\) and let
\(W_\mu(x)=a_\mu x+b_\mu\), \(\mu=3,8\).  The \(\mu\)-th Cartan check at a
vertex \(v\) is
\[
\chi_v^{(\mu)}(x)
=\sum_{\ell\in v}s_{v\ell}W_\mu(x_\ell)
=\sum_{\ell\in v}s_{v\ell}(a_\mu x_\ell+b_\mu).
\]
Using \(Z_\ell|x_\ell\rangle=\omega^{x_\ell}|x_\ell\rangle\), the
corresponding check operator is
\[
Z_v^{(\mu)}
=\omega^{\sum_{\ell\in v}s_{v\ell}b_\mu}
\prod_{\ell\in v}Z_\ell^{s_{v\ell}a_\mu},
\]
whose eigenvalue on \(|x_1,\dots,x_{|E|}\rangle\) is
\(\omega^{\chi_v^{(\mu)}(x)}\).  Thus the check condition \(\chi_v^{(\mu)}=0\)
selects the \(+1\) eigenspace of a product of qudit \(Z\) operators: it is a
\(Z\)-type Pauli check.  The two values \(\mu=3,8\) give two commuting
\(Z\)-type checks per vertex.  These are mod-\(p\) Cartan relaxations: a
nonzero integer charge equal to a multiple of \(p\) also passes the modular
check.  Equivalence to the original integer constraint requires additional
bounds on the vertex degree and allowed charges, and is not assumed here.

This conclusion uses the affine form of \(W\).  A nonlinear map would still
give a diagonal constraint in the label basis, but not a product of Pauli
\(Z\) operations with constant exponents; it would lie outside the
qudit-stabilizer class.  The six non-Cartan Gauss generators act
off-diagonally on the weight basis:
\(E_\alpha|w\rangle\propto|w+\alpha\rangle\).  They are not determined by the
two weight functions \(W_3,W_8\) and are not generated by the diagonal
\(Z\)-type checks.

Hence the affine ansatz would produce only a Z-type stabilizer code, not the
full eight-generator SU(3) Gauss law.  If its code space is nontrivial, its
full quantum distance is one: a single-qudit \(Z_i\) commutes with all Z-type
checks, and at least one such operator lies outside the stabilizer group
(otherwise all unit vectors would lie in the row space and the code space
would be trivial).  Consequently the ansatz would fail both condition (i),
because it does not impose the six non-Cartan generators, and condition (iii),
because its full quantum distance is one, of Definition~\ref{def:genuine}.

\subsection{The three-bit parity code has distance at most two}

\begin{theorem}[Distance bound for the three-bit parity code]\label{thm:parity}
Let \(\phi:\mathcal L\to\{0,1\}^3\) be an injective encoding of the seven
labels, and suppose both Cartan weight components modulo two are affine
functions of the three bits.  Then:
\begin{enumerate}
\item[(a)] the resulting classical parity code has \(X\)-distance at most two;
\item[(b)] the associated Z-stabilizer code, when its code space is not
trivial, has full quantum distance \(d_q=1\).
\end{enumerate}
In particular, the construction is not a protected quantum code, and the best
classical parity encoding cannot correct an arbitrary single-bit error.
\end{theorem}
\begin{proof}
\medskip\noindent\textbf{Affine weight collapse.}
Write the encoded label of a link as \(x=(x_1,x_2,x_3)\in\mathbb F_2^3\).
For \(\mu=1,2\), the \(\mu\)-th Cartan weight component modulo two is
\[
f_\mu(x)=a^{(\mu)}\cdot x+b^{(\mu)}
=\sum_{i=1}^3 a^{(\mu)}_i x_i+b^{(\mu)},
\]
with \(a^{(\mu)}\in\mathbb F_2^3\) and \(b^{(\mu)}\in\mathbb F_2\).

The Cartan weight pairs modulo two are only \((0,0)\) and \((1,1)\), so
\(f_1=f_2\) on the seven encoded labels.  Since the encoding is injective,
this is an equality on seven distinct points of \(\mathbb F_2^3\).  The
difference \(g=f_1-f_2\) is affine.  On \(\mathbb F_2^3\), a nonconstant
affine function vanishes on exactly four points (an affine hyperplane),
whereas a nonzero constant affine function vanishes nowhere.  Since \(g\)
vanishes on seven distinct encoded points, it must be identically zero.
Hence \(a^{(1)}=a^{(2)}=a\) and \(b^{(1)}=b^{(2)}=b\).  The seven labels
contain both weight parities, so \(f\) is nonconstant and \(a\ne0\).  The
constant \(b\) only translates the syndrome; the distance depends on \(a\).

\medskip\noindent\textbf{Parity-check matrix.}
After removing the constant syndrome shift, the check at a vertex \(v\) is
\[
\sum_{\ell\in v}a\cdot x_\ell=0\pmod2.
\]
Since \(s_{v\ell}=\pm1\equiv1\pmod2\), the orientation signs disappear in the
modulo-two check.  Writing
\(x_\ell=(x_{\ell,1},x_{\ell,2},x_{\ell,3})\), this becomes
\[
\sum_{\ell\in v}\sum_{i=1}^{3}a_i x_{\ell,i}=0\pmod2.
\]
Order the \(3|E|\) bit variables by columns \(3\ell+i\), with
\(\ell\in E\) and \(i=1,2,3\).  The linear system for all vertices is then
\(Hx=0\), where \(H\in\mathbb F_2^{V\times3|E|}\) has rows indexed by the
vertices and
\[
H_{v,3\ell+i}=
\begin{cases}
a_i, & \ell\in v,\\
0, & \ell\notin v.
\end{cases}
\]
Thus, up to the constant translation from \(b\), the parity code is
\(\ker H\).  We use
\[
\operatorname{row}H
=\{c^{\mathsf T}H:c\in\mathbb F_2^V\}
=(\ker H)^\perp.
\]

\medskip\noindent\textbf{Zero coefficient.}
If \(a\) has a zero coefficient, say \(a_i=0\), flip bit \(i\) on a single
link \(\ell\).  Since \(a_i=0\), this single-bit error leaves \(a\cdot x\)
unchanged and therefore belongs to \(\ker H\).  The column \(3\ell+i\) of
\(H\) is zero, so every vector in \(\operatorname{row}H\) has zero in that
coordinate, while the unit vector for this bit has one.  Hence the weight-one
error is not in \(\operatorname{row}H\).  Thus it is a nontrivial weight-one
logical error, and \(d_X=1\).  This proves part (a) in the zero-coefficient
case.

\medskip\noindent\textbf{Case \(a=(1,1,1)\).}
If \(a\) has no zero coefficient, then \(a=(1,1,1)\).  In each link block the
three columns of \(H\) are identical, so every vector in \(\operatorname{row}H\)
has equal entries on the three bits of every link.  By the argument above (or
by taking two equal entries of \(a\)), there is a weight-two vector \(v\in
\mathbb F_2^3\) with \(a\cdot v=0\); explicitly one may take \(v=(1,1,0)\).
Flipping those two bits on a single link leaves the syndrome unchanged, so the
corresponding weight-two error lies in \(\ker H\).  Its three-bit block has
unequal entries, so it is not in \(\operatorname{row}H\); hence \(d_X\le2\).
On the other hand, every single-bit flip changes
\(a\cdot x=x_1+x_2+x_3\), so all weight-one errors are detected.  Therefore
\(d_X=2\).  Together with the zero-coefficient case, this proves part (a).

\medskip\noindent\textbf{Counting the encodings.}
The parity-zero labels are \(\{0,3,6\}\) and the parity-one labels are
\(\{1,2,4,5\}\).  For fixed \(a\ne0\) and \(b\), the affine function
\(f(x)=a\cdot x+b\) takes the values \(0\) and \(1\) on four points each.
Assigning the three parity-zero labels injectively to the four \(f=0\) points
gives \(4\cdot3\cdot2=24\) choices, and assigning the four parity-one labels
to the four \(f=1\) points gives \(4!=24\) choices.  Hence each \((a,b)\) gives
\(24\cdot24=576\) encodings.  There are two choices of \(b\) and seven nonzero
\(a\), so the total is
\[
7\cdot2\cdot576=8064.
\]
Exactly one nonzero \(a\), namely \(a=(1,1,1)\), has no zero coefficient; the
other six are covered by the zero-coefficient case.

\medskip\noindent\textbf{Proof of (b).}
It remains to prove part (b).  The resulting checks are purely Z-type, so the
stabilizer group generated by them has the form
\[
\mathcal S=\{Z(h)=\textstyle\prod_i Z_i^{h_i}:h\in\operatorname{row}H\}.
\]
Let \(r=\operatorname{rank}H\).  If the code space is nontrivial, then
\[
\dim\mathcal C=2^{n-r}>1,
\]
and hence \(r<n\).  Thus \(\operatorname{row}H\) is a proper subspace of
\(\mathbb F_2^n\), and it cannot contain all unit vectors \(e_i\): otherwise
\(\operatorname{row}H=\mathbb F_2^n\) and \(r=n\), which would give a
one-dimensional (trivial) code space.  Therefore there is some \(i\) with
\(e_i\notin\operatorname{row}H\).

The single-qubit operator \(Z_i=Z(e_i)\) commutes with every Z-type check, so
\(Z_i\in N(\mathcal S)\).  But \(e_i\notin\operatorname{row}H\) implies
\(Z_i\notin\mathcal S\).  Hence \(Z_i\) is a weight-one logical \(Z\) operator.
Thus \(d_Z\le1\); since every nontrivial logical operator has weight at least
one, \(d_Z=1\), and for this CSS code \(d_q=\min(d_X,d_Z)=1\).  This proves
part (b).  Combining (a) and (b), the construction is not a protected quantum
code, and the best classical parity encoding cannot correct an arbitrary
single-bit error.
\end{proof}

For the following display only, relabel
\(\bar1,\bar2,\bar3\) as \(4,5,6\), respectively.  A concrete best encoding
with \(a=(1,1,1)\) is
\[
\begin{aligned}
&0\mapsto000,\quad 1\mapsto001,\quad 2\mapsto010,\quad 3\mapsto011,\\
&4\mapsto100,\quad 5\mapsto111,\quad 6\mapsto101,
\end{aligned}
\]
leaving \(110\) unused.  For this map both Cartan weight components modulo two
are \(x_1+x_2+x_3\); all single-bit flips are detected, and the distance is
two.

\subsection{Weight-one subsystem obstruction}
\begin{remark}[Numerical commutative single-link algebra on the theta graph]\label{rem:weightone}
Let \(\mathcal H_{\rm inv}\) be the full gauge-invariant subspace of the
theta graph (Fig.~\ref{fig:graphs}), with projector \(P_{\rm code}\), and let
\[
\mathcal A=\bigl\langle P_{\rm code}O_\ell P_{\rm code}:\
\ell\in E,\ O_\ell\ \text{acts on link }\ell\bigr\rangle
\]
be the algebra generated by all projected single-link operators.  Here
``weight-one'' refers to single-link support of the generating operators; it
is not the QEC notion of weight-one errors considered elsewhere.  The
finite-precision calculation in Appendix~\ref{app:weightone} gives a
nine-dimensional code space and reports
\(\dim\mathcal A=9\), commutativity, and \(\mathcal A'=\mathcal A\), where
\(\mathcal A'\) is the commutant in \(M_9(\mathbb C)\); thus, within the
reported numerical rank and commutator tolerances, \(\mathcal A\) is a maximal
commutative subalgebra.  For the subsystem interpretation in which this
particular single-link algebra \(\mathcal A\) is chosen as the gauge algebra,
the quotient \(\mathcal A'/\mathcal A\) is trivial and contains no logical
qubit.  This statement concerns only the restriction to the single-link
algebra.  It does not assert that \(\mathcal H_{\rm inv}\) has no logical
degrees of freedom: the commutant of the full Gauss constraints on
\(\mathcal H_{\rm inv}\) is \(\operatorname{End}(\mathcal H_{\rm inv})\),
which is noncommutative whenever \(\dim\mathcal H_{\rm inv}>1\)
(Appendix~\ref{app:fullgaussdiag}).  These finite-precision statements are not
used as an analytic theorem about other graphs or gauge choices.
\end{remark}

\subsection{Adjoint weight encoding and an ancilla embedding}

The integer roots in Eq.~\eqref{eq:roots} are expressed in fundamental-weight
coordinates.  For the mod-3 qutrit encoding below we instead use a simple-root
coordinate basis.  Choosing the simple roots as \(\beta_1=(1,0)\) and
\(\beta_2=(0,2)\) in \(\mathbb F_3^2\), the positive roots are \(\beta_1\),
\(\beta_2\), and \(\beta_1+\beta_2=(1,2)\); their signs give the six roots
listed below.  These coordinates are not the mod-3 reduction of the
fundamental-weight coordinates in Eq.~\eqref{eq:roots}.

\begin{theorem}[Obstruction for the weight-only adjoint encoding]\label{thm:adjoint}
Let \(w=(w_3,w_8)\in\mathbb F_3^2\) denote the adjoint Cartan weight in the
mod-3 simple-root coordinate convention used for the qutrit encoding.  The
eight adjoint states consist of six root states with nonzero weights and two
zero-weight states with \(w=(0,0)\).  No encoding depending only on \(w\), and
in particular no affine map
\begin{equation}
\phi:\mathbb F_3^2\to\mathbb F_3^2,\qquad \phi(w)=M w+b,
\label{eq:twoqutrit}
\end{equation}
can distinguish the two zero-weight states.  An additional binary label is
sufficient in the proposed weight-prefix scheme; below we implement that label
with one ancilla qutrit.  This does not exclude nonlinear encodings of eight
labeled adjoint states into the nine basis states of two qutrits.
\end{theorem}
\begin{proof}
In the mod-3 root coordinates used here, the eight weights are
\begin{equation}
\begin{aligned}
\Phi_{\rm adj}^{(3)}
={}&\{(1,0),(2,0),(0,1),(0,2),\\
&\qquad (1,2),(2,1),(0,0),(0,0)\}.
\end{aligned}
\label{eq:adjweights}
\end{equation}
The first six points are the six adjoint root weights modulo \(3\); the last
two entries are the two zero-weight states.

\medskip\noindent\textbf{No weight-only map.}
Both zero-weight states have \(w=(0,0)\).  Any map depending only on the
weight therefore sends both states to
\[
\phi(0,0)=b,
\]
independently of \(M\).  Hence \(\phi\) cannot be injective on all eight
adjoint states.  As a consistency check, if \(M\) is singular its image has at
most three points and cannot separate the six roots; if \(M\) is invertible
its image has nine points, but the two zero-weight states still collide at
\(b\).

\medskip\noindent\textbf{Ancilla embedding.}
An extra qutrit is one convenient way to resolve the degeneracy.  If \(u\)
labels one of the eight adjoint states and \(w(u)\) is its weight, an explicit
embedding has the form
\begin{equation}
u\longmapsto\bigl(w(u)\bmod3,\ a(u)\bigr)\in\mathbb F_3^3,
\label{eq:ancillaembedding}
\end{equation}
where \(a(u)\) distinguishes states sharing the same weight modulo \(3\).
One explicit embedding maps the eight labeled adjoint states to
\[
\begin{aligned}
&(1,0,0),\ (2,0,0),\ (0,1,0),\ (0,2,0),\\
&(1,2,0),\ (2,1,0),\ (0,0,0),\ (0,0,1),
\end{aligned}
\]
where the last two entries are the two zero-weight states.  The Cartan check is
then a qutrit Pauli-\(Z\) stabilizer on the first two qutrits, while the full
non-Abelian Gauss law remains non-Pauli.
\end{proof}

The ancilla embedding realizes a mod-3 Cartan relaxation as a qutrit
Pauli-\(Z\) check, but it does not make the full non-Abelian Gauss law Pauli;
hence it is not a genuine SU(3) code in the sense of
Definition~\ref{def:genuine}.  Non-affine, non-weight-only, and larger
encodings are not excluded.

\paragraph*{Consistency check.}  The adjoint vertex singlet spaces have
dimension two for three links and eight for four links, consistent with the
use of an additional label in this construction.

\begin{table}[!t]
\centering
\small
\caption{Explicit direct Pauli-code attempts and their obstructions.  These are
the natural constructive routes, not an exhaustive classification of all
nonlinear encodings.}
\label{tab:nogo}
\scriptsize
\setlength{\tabcolsep}{1pt}
\begin{tabular}{lll}
\toprule
route & explicit ansatz & result \\
\midrule
affine GF($p$) & \(W(x)=ax+b\) & impossible for \(p\ge7\) \\
three-bit parity & \(\phi:\mathcal L\to\{0,1\}^3\), affine & \(d_X\le2\), \(d_q=1\) \\
weight-one & theta graph, single-link \(\mathcal A\) & numerical \(\mathcal A'=\mathcal A\) \\
adjoint 8 & weight-only, two qutrits & extra label \\
\bottomrule
\end{tabular}
\end{table}

\subsection*{Scope and significance}
The four case studies concern direct Pauli encodings of the Cartan labels and
do not rule out nonlinear or multi-qudit encodings, subsystem codes,
ancilla-assisted embeddings, non-Pauli stabilizers, or different link
truncations; the no-go concerns the natural direct routes, not SU(3) quantum
codes in general.  In Definition~\ref{def:genuine}, the first, second, and
fourth routes impose only the Cartan checks and fail condition (i), and their
pure-\(Z\) realizations also have quantum distance one.  The third route
imposes the full Gauss law on the theta graph only numerically and for a fixed
single-link gauge, so its commutative gauge algebra does not exclude multi-link
logical operators or other gauge choices.  For the full non-Abelian Gauss law,
Sec.~\ref{sec:fullgauss} finds the maximal invariant spaces tested unprotected,
with analytic loop singlets giving weight-one logical observables on cyclic
graphs; constructive alternatives on different link Hilbert spaces are the
Abelian \(Z_3\) toric code and the non-Abelian \(D(S_3)\) quantum double.

\section{Full non-Abelian Gauss law for the seven-dimensional model}\label{sec:fullgauss}

The no-go results of Sec.~\ref{sec:nogo} concern direct Pauli encodings of the
Cartan labels.  We now impose the full non-Abelian Gauss law on
\(1\oplus3\oplus\bar3\), using the orientation rule of Sec.~\ref{sec:cartan},
and ask whether the maximal gauge-invariant subspace supports a genuine SU(3)
code in the sense of Sec.~\ref{sec:nogo}.

\subsection{Orientation reversal and the conjugate generators}
A reversed link carries the conjugate representation.  If $T^a$ are the
generators in $\mathcal R_{\rm link}=1\oplus3\oplus\bar3$, the conjugate generators are
\begin{equation}
\bar T^a=-T^{a*}.
\label{eq:conjugate}
\end{equation}
By the same complex-conjugation argument as for
Eq.~\eqref{eq:blockstructure}, $\bar T^a=-T^{a*}$ satisfies
$[\bar T^a,\bar T^b]=if^{abc}\bar T^c$.

The full Gauss generator at a vertex is therefore
\begin{equation}
G^a_v=\sum_{\ell\in v}\tilde T^a_\ell,
\qquad
\tilde T^a_\ell=
\begin{cases}
T^a_\ell, & s_{v\ell}=+1,\\
-T^{a*}_\ell, & s_{v\ell}=-1,
\end{cases}
\label{eq:fullgauss}
\end{equation}
and the Gauss law is $G^a_v=0$ at every vertex for $a=1,\dots,8$.  Using
$s_{v\ell}T^a_\ell$ instead would change the algebra rather than conjugate the
representation.

\subsection{Local vertex projectors and the full code space}
For a vertex \(v\) of degree \(d_v\), let
\[
\mathcal H_v=\bigotimes_{\ell\in E_v}\mathcal H_\ell,\qquad
\mathcal H_{\mathrm{rest}(v)}=\bigotimes_{\ell\notin E_v}\mathcal H_\ell,
\]
so that \(\mathcal H=\mathcal H_v\otimes\mathcal H_{\mathrm{rest}(v)}\).
The local Gauss generators \(G^a_v\) act only on \(\mathcal H_v\).  Their
quadratic Casimir
\begin{equation}
C_{2,v}=\sum_{a=1}^8\bigl(G^a_v\bigr)^2
\label{eq:casimir}
\end{equation}
is positive semidefinite, so
\(\ker C_{2,v}=\bigcap_{a=1}^8\ker G^a_v\).  Let
\(P_v^{\mathrm{loc}}\) be the orthogonal projector onto this common kernel
in \(\mathcal H_v\), and define the full-space projector
\[
P_v=P_v^{\mathrm{loc}}\otimes I_{\mathrm{rest}(v)}.
\]
\begin{proposition}[Projector characterization of the gauge-invariant code space]\label{prop:fullcode}
The full gauge-invariant code space \(\mathcal H_{\rm inv}\) is
\begin{equation}
\mathcal H_{\rm inv}
=\bigcap_{v}\ker(I-P_v)
=\ker\!\left(\sum_{v}(I-P_v)\right).
\label{eq:fullcode}
\end{equation}
\end{proposition}
\begin{proof}
Each \(I-P_v\) is positive semidefinite, so the intersection of the kernels
equals the kernel of their sum; the left-hand side is the full
gauge-invariant subspace of Sec.~\ref{sec:cartan}.
\end{proof}
For each vertex, write
\[
K_v=\operatorname{Im}P_v^{\mathrm{loc}},\qquad
r_v=\dim K_v=\operatorname{rank}P_v^{\mathrm{loc}}.
\]
\begin{proposition}[Local vertex singlet dimensions]\label{prop:localsinglet}
For \(R=1\oplus3\oplus\bar3\), the local singlet space \(K_v\) has
\[
r_v=\dim K_v=
\begin{cases}
9, & d_v=3,\\
33, & d_v=4,
\end{cases}
\]
for every sign pattern.
\end{proposition}
\begin{proof}
The irreps in \(R\) have triality \(t(1)=0\), \(t(3)=1\), and
\(t(\bar3)=-1\equiv2\pmod3\).  A singlet requires total triality zero.  For
\(d_v=3\), the allowed compositions are \((1,1,1)\), the six permutations of
\((1,3,\bar3)\), \((3,3,3)\), and \((\bar3,\bar3,\bar3)\); their singlet
multiplicities are \(1,6,1,1\), giving \(9\).  For \(d_v=4\), the allowed
compositions are \((1,1,1,1)\), the twelve permutations of
\((1,1,3,\bar3)\), the six permutations of \((3,3,\bar3,\bar3)\) with
multiplicity two each, and the four permutations each of \((1,3,3,3)\) and
\((1,\bar3,\bar3,\bar3)\), giving \(1+12+12+4+4=33\).  Reversing a link
exchanges \(3\) and \(\bar3\) on that link, which leaves both counts unchanged.
\end{proof}

\begin{theorem}[Loop singlets imply distance one]\label{thm:loopsinglet}
Let the graph contain a cycle \(\gamma\), and let
\(|\Omega\rangle=\bigotimes_{\ell\in E}|0\rangle_\ell\).  There is a normalized
state \(|L_\gamma\rangle\in\mathcal H_{\rm inv}\), orthogonal to
\(|\Omega\rangle\), supported on the fundamental and antifundamental labels of
\(\gamma\).  In particular, \(\dim\mathcal H_{\rm inv}\ge2\).  Moreover, for
the maximal choice \(\mathcal C=\mathcal H_{\rm inv}\), a single-link block
projector on \(\gamma\) is a non-scalar gauge-invariant logical observable, so
the code has distance one.
\end{theorem}
\begin{proof}
Reverse links if necessary so that \(\gamma\) is consistently oriented; in the
original orientation this merely conjugates the labels used below.  Define
\[
|L_\gamma\rangle=\frac1{\sqrt3}\sum_{i=1}^3
\bigotimes_{\ell\in\gamma}|i\rangle_\ell
\bigotimes_{\ell\notin\gamma}|0\rangle_\ell .
\]
At each cycle vertex, one cycle link enters and one leaves.  Their gauge action
is therefore \(U\otimes U^*\), while every additional incident link is in the
trivial representation.  Since
\((U\otimes U^*)\sum_i|i,i\rangle=\sum_i|i,i\rangle\), the state is invariant
at every cycle vertex; it is trivially invariant at every other vertex.  It is
normalized and orthogonal to \(|\Omega\rangle\).

For any \(\ell\in\gamma\), let \(P_\ell^{(3)}\) be the projector onto the
fundamental block on that link.  It commutes with every \(G_v^a\) and preserves
\(\mathcal H_{\rm inv}\), but has eigenvalue zero on \(|\Omega\rangle\) and one
on \(|L_\gamma\rangle\).  Thus its restriction is a non-scalar weight-one
logical observable.  Equivalently, its compression to the code is non-scalar,
so the Knill--Laflamme~distance is also one.
\end{proof}

Theorem~\ref{thm:loopsinglet} provides an analytic acceptance test for
the numerical solvers: on a graph with a cycle, a vacuum-only null space cannot
be the full gauge-invariant space.

\subsection{Reduced-space solver}
\begin{proposition}[Reduced-space representation]\label{prop:reduced}
Let \(v_0\) be a base vertex of degree \(d_0=\deg(v_0)\), and recall
\(\mathcal H_{\rm inv}=\bigcap_v\ker(I-P_v)\).  Then
\(\mathcal H_{\rm inv}\subseteq\operatorname{Im}P_{v_0}\).  Let
\(r_0=\dim K_{v_0}=\operatorname{rank}P_{v_0}^{\mathrm{loc}}\).  The code
space can be represented in a space of dimension
\[
D=r_0\,7^{|E|-d_0}.
\]
For a three-valent base vertex \(d_0=3\); for the four-valent square-2x2 torus
\(d_0=4\).
\end{proposition}
\begin{proof}
Every code state satisfies \(P_{v_0}|\psi\rangle=|\psi\rangle\), hence lies in
\(\operatorname{Im}P_{v_0}\).  Write
\(K=K_{v_0}=\operatorname{Im}P_{v_0}^{\mathrm{loc}}\), so \(\dim K=r_0\).
Since \(P_{v_0}=P_{v_0}^{\mathrm{loc}}\otimes I_{\mathrm{rest}(v_0)}\), its
image is \(K\otimes\mathcal H_{\mathrm{rest}(v_0)}\), of dimension
\(r_0\cdot7^{|E|-d_0}\).
\end{proof}
Define the reduced space by \(\mathcal H_{\rm red}=\operatorname{Im}P_{v_0}\).
The decomposition in the proof gives
\(\mathcal H_{\rm red}\cong K_{v_0}\otimes
\mathcal H_{\mathrm{rest}(v_0)}\), so \(\dim\mathcal H_{\rm red}=D\).  Let \(Q:\mathbb C^D\to\mathcal H\) be an
isometry with \(\operatorname{Im}Q=\mathcal H_{\rm red}\); equivalently, after
identifying \(\mathcal H_{\rm red}\cong\mathbb C^D\), \(Q\) is the inclusion
\(\mathcal H_{\rm red}\hookrightarrow\mathcal H\).  Define
\begin{equation}
P_v^{\rm red}=Q^\dagger P_v Q,\qquad
M^{\rm red}=\sum_{v\ne v_0}\bigl(I-P_v^{\rm red}\bigr).
\label{eq:cred}
\end{equation}
\begin{proposition}[Equivalence of reduced and full constraints]\label{prop:redconstraints}
Let \(|\psi\rangle=Q|x\rangle\).  For every \(v\ne v_0\),
\[
P_v|\psi\rangle=|\psi\rangle
\quad\Longleftrightarrow\quad
P_v^{\rm red}x=x.
\]
Moreover,
\[
0\preceq P_v^{\rm red}\preceq I,
\]
so each \(I-P_v^{\rm red}\) is positive semidefinite.
\end{proposition}
\begin{proof}
The full-space condition \(P_v|\psi\rangle=|\psi\rangle\) is
\(P_vQx=Qx\).  Since \(Q\) is an isometry, \(Q^\dagger Q=I_D\); applying
\(Q^\dagger\) gives \(P_v^{\rm red}x=x\).  Conversely, if
\(P_v^{\rm red}x=x\), then
\[
\|P_vQx\|^2
=\langle x|Q^\dagger P_vQ|x\rangle
=\|x\|^2
=\|Qx\|^2.
\]
Because \(P_v\) is a projector, this forces \(P_vQx=Qx\), proving the
equivalence.  Finally, \(P_v^{\rm red}=Q^\dagger P_vQ\) is the compression of
a projector, so
\[
\langle x|P_v^{\rm red}|x\rangle
=\langle Qx|P_v|Qx\rangle
\in[0,\|Qx\|^2]=[0,\|x\|^2],
\]
which gives \(0\preceq P_v^{\rm red}\preceq I\); hence
\(I-P_v^{\rm red}\succeq0\).
\end{proof}

\begin{proposition}[Reduced code-space characterization]\label{prop:redcode}
Define \(\mathcal C_{\rm red}:=Q^\dagger\mathcal H_{\rm inv}\).  Then
\[
\mathcal C_{\rm red}=\ker M^{\rm red},
\qquad
\mathcal H_{\rm inv}=Q\mathcal C_{\rm red}.
\]
\end{proposition}
\begin{proof}
First, \(\mathcal H_{\rm inv}\subseteq\mathcal H_{\rm red}=\operatorname{Im}Q\):
every code state satisfies \(P_{v_0}|\psi\rangle=|\psi\rangle\), so it lies in
\(\operatorname{Im}P_{v_0}=\mathcal H_{\rm red}\).  Since \(Q\) is an
isometry onto \(\mathcal H_{\rm red}\), \(Q^\dagger Q=I_D\) and
\(QQ^\dagger=P_{v_0}\), which acts as the identity on
\(\mathcal H_{\rm red}\).

We claim that \(x\in\mathcal C_{\rm red}=Q^\dagger\mathcal H_{\rm inv}\)
if and only if \(Qx\in\mathcal H_{\rm inv}\).  Indeed, if
\(x=Q^\dagger|\psi\rangle\) with \(|\psi\rangle\in\mathcal H_{\rm inv}\),
then
\[
Qx=QQ^\dagger|\psi\rangle=|\psi\rangle\in\mathcal H_{\rm inv}.
\]
Conversely, if \(Qx\in\mathcal H_{\rm inv}\), then
\[
x=Q^\dagger Qx\in Q^\dagger\mathcal H_{\rm inv}=\mathcal C_{\rm red}.
\]

Now \(Qx\in\mathcal H_{\rm inv}\) means \(P_wQx=Qx\) for every vertex
\(w\).  The base-vertex constraint \(w=v_0\) is automatic because
\(Qx\in\operatorname{Im}Q=\operatorname{Im}P_{v_0}\).  For \(v\ne v_0\),
Proposition~\ref{prop:redconstraints} gives
\[
P_vQx=Qx
\iff P_v^{\rm red}x=x
\iff (I-P_v^{\rm red})x=0.
\]
Set \(A_v=I-P_v^{\rm red}\).  By Proposition~\ref{prop:redconstraints},
\(A_v\succeq0\), and therefore
\[
M^{\rm red}=\sum_{v\ne v_0}A_v\succeq0.
\]
For a sum of positive semidefinite operators,
\[
\begin{aligned}
M^{\rm red}x=0
&\Longleftrightarrow
\langle x|M^{\rm red}|x\rangle=0\\
&\Longleftrightarrow
\sum_{v\ne v_0}\langle x|A_v|x\rangle=0\\
&\Longleftrightarrow
\langle x|A_v|x\rangle=0
\quad\text{for every }v\ne v_0\\
&\Longleftrightarrow
A_vx=0\quad\text{for every }v\ne v_0,
\end{aligned}
\]
where the last step uses
\(\langle x|A_v|x\rangle=\|A_v^{1/2}x\|^2=0\Rightarrow A_vx=0\).
Consequently,
\[
\begin{aligned}
x\in\mathcal C_{\rm red}
&\iff Qx\in\mathcal H_{\rm inv}\\
&\iff (I-P_v^{\rm red})x=0\quad\forall v\ne v_0\\
&\iff M^{\rm red}x=0.
\end{aligned}
\]
so \(\mathcal C_{\rm red}=\ker M^{\rm red}\).

Finally, if \(x\in\mathcal C_{\rm red}\), then the equivalence
\(x\in\mathcal C_{\rm red}\iff Qx\in\mathcal H_{\rm inv}\) gives
\(Qx\in\mathcal H_{\rm inv}\), hence
\(Q\mathcal C_{\rm red}\subseteq\mathcal H_{\rm inv}\).  Conversely, if
\(|\psi\rangle\in\mathcal H_{\rm inv}\), then
\(|\psi\rangle\in\operatorname{Im}Q\), so
\(|\psi\rangle=Qx\) with
\(x=Q^\dagger|\psi\rangle\in\mathcal C_{\rm red}\); hence
\(\mathcal H_{\rm inv}\subseteq Q\mathcal C_{\rm red}\).  Thus
\(\mathcal H_{\rm inv}=Q\mathcal C_{\rm red}\).
\end{proof}

\begin{corollary}[Isometry of the reduced and full code spaces]\label{cor:codeisometry}
The restriction
\[
Q|_{\mathcal C_{\rm red}}:\mathcal C_{\rm red}\to\mathcal H_{\rm inv}
\]
is a bijective isometry, with inverse
\(Q^\dagger|_{\mathcal H_{\rm inv}}\).  In particular,
\[
\dim\mathcal H_{\rm inv}=\dim\mathcal C_{\rm red}.
\]
\end{corollary}
\begin{proof}
By Proposition~\ref{prop:redcode}, \(Q\mathcal C_{\rm red}=\mathcal H_{\rm inv}\).
Since \(Q\) is an isometry, its restriction to \(\mathcal C_{\rm red}\) is
injective and preserves inner products.  Since
\(\mathcal H_{\rm inv}\subseteq\mathcal H_{\rm red}=\operatorname{Im}Q\),
the inverse on \(\mathcal H_{\rm inv}\) is
\(Q^\dagger|_{\mathcal H_{\rm inv}}\).  Hence \(Q|_{\mathcal C_{\rm red}}\)
is a bijective isometry, and the two spaces have the same dimension.
\end{proof}

Throughout, subspaces of \(\mathcal H\) are denoted by
\(\mathcal H\)-notation, while subspaces of \(\mathbb C^D\) are denoted by
\(\mathcal C\)-notation: \(\mathcal H_{\rm inv}\subset\mathcal H\) is the
full code space, \(\mathcal H_{\rm red}\subset\mathcal H\) is the reduced
ambient space, and \(\mathcal C_{\rm red}\subset\mathbb C^D\) is the reduced
code space.

Thus \(\mathcal H_{\rm inv}\subseteq\mathcal H_{\rm red}\subset\mathcal H\),
so \(\mathcal H_{\rm red}^{\perp}\) contains no state of
\(\mathcal H_{\rm inv}\).  For the graphs studied here,
\(\mathcal H_{\rm inv}\) is a proper subspace of \(\mathcal H_{\rm red}\);
equivalently, \(\mathcal C_{\rm red}=Q^\dagger\mathcal H_{\rm inv}\) is a
proper subspace of \(\mathbb C^D\).  By Corollary~\ref{cor:codeisometry},
the two code spaces have the same dimension.  The number \(D\) is the dimension of the reduced
ambient space, not the code dimension:
\[
\dim\mathcal H_{\rm inv}
=\dim\mathcal C_{\rm red}
=\dim\ker M^{\rm red}\le D.
\]

\paragraph*{Notation.}
The operators used in the reduction are summarized below.
\begin{center}
\small
\begin{tabular}{lll}
\toprule
symbol & space & meaning \\
\midrule
\(C_{2,v}\) & \(\mathcal H_v\to\mathcal H_v\) & local quadratic Casimir \\
\(P_v^{\mathrm{loc}}\) & \(\mathcal H_v\to\mathcal H_v\) & local vertex projector \\
\(P_v\) & \(\mathcal H\to\mathcal H\) & full-space vertex projector \\
\(K_v\) & \(\mathcal H_v\) & local singlet space \(\operatorname{Im}P_v^{\mathrm{loc}}\) \\
\(Q\) & \(\mathbb C^D\to\mathcal H\) & isometry onto \(\mathcal H_{\rm red}\) \\
\(Q^\dagger\) & \(\mathcal H\to\mathbb C^D\) & adjoint / projection \\
\(P_v^{\rm red}\) & \(\mathbb C^D\to\mathbb C^D\) & compressed constraint \\
\(M^{\rm red}\) & \(\mathbb C^D\to\mathbb C^D\) & sum of reduced constraints \\
\bottomrule
\end{tabular}
\end{center}

The compressed operators \(P_v^{\rm red}=Q^\dagger P_vQ\) are not projectors
in general.  They are compressions of projectors; if \(P_v\) preserved
\(\mathcal H_{\rm red}\) (for example, if it commuted with \(P_{v_0}\)), the
compression would again be a projector, but this does not hold in general.
By Proposition~\ref{prop:redconstraints}, \(M^{\rm red}\succeq0\), so its null
space is its lowest eigenspace.  We compute \(\ker M^{\rm red}\), not the top
eigenspace of
\(\sum_{v\ne v_0}P_v^{\rm red}\).  Small reduced dimensions are diagonalised
densely; large cases use a sparse null-space or block-power solver.  The
numerical algorithms are described in Appendix~\ref{app:alg}.  The results
are summarized in Table~\ref{tab:corrected}.  Exact integers reported there are
numerical results, not analytic completeness certificates; the loop-singlet
lower bounds are analytic and independent of the solver.

\subsection{Finite-size full Gauss-law results}
\label{sec:finitegauss}

\begin{figure}[!t]
\centering
\begin{tikzpicture}[>=stealth,font=\scriptsize,scale=0.85,
  every node/.style={inner sep=1.5pt}]
% (a) chain-2
\begin{scope}
  \coordinate (v1) at (0,0);
  \coordinate (v2) at (2.4,0);
  \coordinate (e1) at (-1.0,0.95);
  \coordinate (e2) at (-1.0,-0.95);
  \coordinate (e3) at (3.4,0.95);
  \coordinate (e4) at (3.4,-0.95);
  \fill (v1) circle (1.6pt) node[below=3pt] {$v_1$};
  \fill (v2) circle (1.6pt) node[below=3pt] {$v_2$};
  \draw[dir] (v1) -- node[midway,above=3pt] {$\ell_0$} (v2);
  \draw[dir] (v1) -- (e1);
  \draw[dir] (v1) -- (e2);
  \draw[dir] (v2) -- (e3);
  \draw[dir] (v2) -- (e4);
  \node[above left] at (e1) {$\ell_1$};
  \node[below left] at (e2) {$\ell_2$};
  \node[above right] at (e3) {$\ell_3$};
  \node[below right] at (e4) {$\ell_4$};
  \foreach \p in {e1,e2,e3,e4}
    \filldraw[fill=white,draw=black] (\p) circle (1.2pt);
  \node[below] at (1.2,-1.5) {(a) chain-2};
\end{scope}
% (b) square-2x2: 2x2 periodic square lattice, doubled links
\begin{scope}[shift={(5.4,0)}]
  \coordinate (BL) at (0,0);
  \coordinate (BR) at (2.0,0);
  \coordinate (TL) at (0,2.0);
  \coordinate (TR) at (2.0,2.0);
  \fill (BL) circle (1.6pt);
  \fill (BR) circle (1.6pt);
  \fill (TL) circle (1.6pt);
  \fill (TR) circle (1.6pt);
  \draw[dir] (BL) to[bend left=18] (BR);
  \draw[dir] (BL) to[bend right=18] (BR);
  \draw[dir] (TL) to[bend left=18] (TR);
  \draw[dir] (TL) to[bend right=18] (TR);
  \draw[dir] (BL) to[bend left=18] (TL);
  \draw[dir] (BL) to[bend right=18] (TL);
  \draw[dir] (BR) to[bend left=18] (TR);
  \draw[dir] (BR) to[bend right=18] (TR);
  \node[below] at (1.0,-1.35) {(b) square-2x2};
\end{scope}
\end{tikzpicture}
\caption{Graphs used in the finite-size full Gauss-law results of
Sec.~\ref{sec:fullgauss}.  (a) Chain-2: two three-valent vertices
\(v_1,v_2\) joined by one internal link \(\ell_0\) and four dangling external
links \(\ell_1,\dots,\ell_4\), giving five links in total; arrows indicate
link orientations and dangling endpoints carry no vertex constraint.  (b)
Square-2x2: the four-valent \(2\times2\) periodic square-lattice torus with
four vertices and eight links; the two bent curves along each side represent
the two distinct parallel links between that pair of vertices under the
periodic \(2\times2\) geometry.}
\label{fig:finitegraphs}
\end{figure}
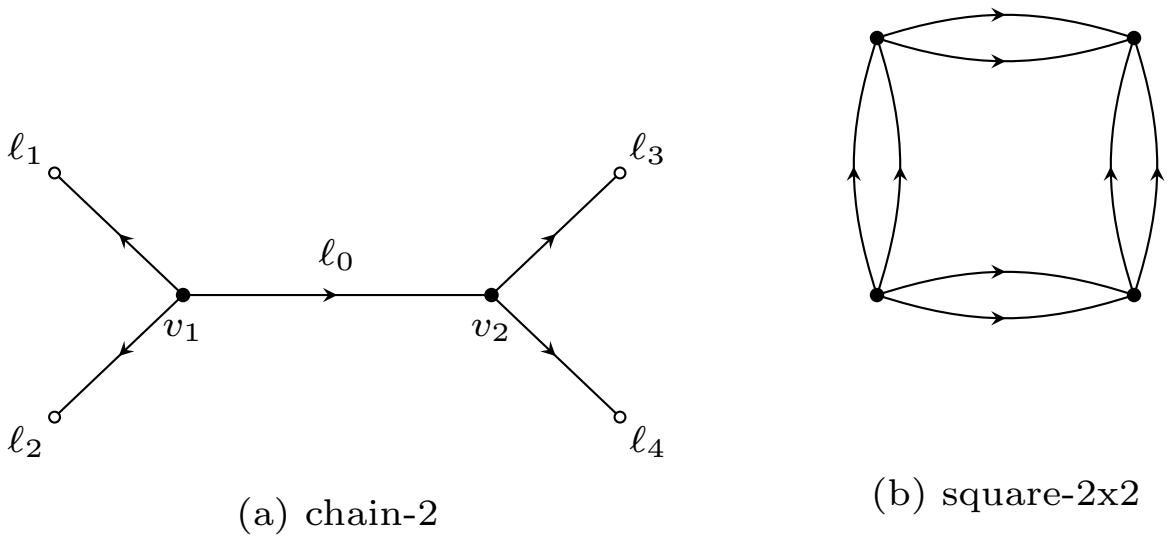

\paragraph*{Graphs and diagnostics.}
The graphs studied in this subsection are the five listed in
Table~\ref{tab:corrected}.  Prism-2, prism-3, and \(K_{3,3}\) are the graphs
of Fig.~\ref{fig:graphs}(b--d); chain-2 and square-2x2 are shown in
Fig.~\ref{fig:finitegraphs}(a,b) and defined as follows.  Chain-2 is the open
two-vertex graph with one internal link joining the two three-valent vertices
and four dangling external links (two at each vertex), for five links in
total.  Square-2x2 is the four-valent \(2\times2\) periodic square-lattice
torus with four vertices and eight links.  The theta graph of
Fig.~\ref{fig:graphs}(a) is not used in Table~\ref{tab:corrected}; it is
treated separately in Appendix~\ref{app:weightone}.

Let \(\mathcal H_{\rm inv}\) be the full Gauss-law code space,
\[
\mathcal H_{\rm inv}=\bigcap_{v\in V}\bigcap_{a=1}^{8}\ker G^a_v,
\]
and let \(|\Omega\rangle=|0\rangle^{\otimes |E|}\) be the all-zero vacuum.
The vacuum-deflated space is
\[
\mathcal H_{\rm inv}^{(\mathrm{nt})}
=\mathcal H_{\rm inv}\cap|\Omega\rangle^\perp,
\qquad
\dim\mathcal H_{\rm inv}^{(\mathrm{nt})}
=\dim\mathcal H_{\rm inv}-1.
\]
It is a bookkeeping diagnostic, not a separate code or a count of physical
sectors.

To probe weight-one logical observables, let \(P_\ell^{(a)}\) be the
single-link projector onto the irreducible block \(a\in\{1,3,\bar3\}\) of
\(\mathcal R_{\rm link}=1\oplus3\oplus\bar3\), acting as the identity on all
other links.  The \(P_\ell^{(a)}\) commute with every Gauss generator and are
called single-link block scalars.  If \(B\) is an orthonormal basis matrix of
\(\mathcal H_{\rm inv}\), their restrictions are
\begin{equation}
S_\ell^{(a)}=B^\dagger P_\ell^{(a)}B,\qquad
V_{\rm bs}=\operatorname{span}\{S_\ell^{(a)}\}.
\label{eq:blockscalarspan}
\end{equation}
The ``block span'' column of Table~\ref{tab:corrected} reports
\(\dim V_{\rm bs}\), a linear-span dimension (not the dimension of the
algebra generated by the \(S_\ell^{(a)}\)).  Since all \(S_\ell^{(a)}\)
commute, they are simultaneously diagonalizable:
\[
\mathcal H_{\rm inv}=\bigoplus_\alpha V_\alpha,\qquad
d_\alpha=\dim V_\alpha .
\]
Let \(k_{\rm bs}\) be the block-scalar degeneracy diagnostic: it counts the
logical degrees of freedom in degenerate sectors (\(d_\alpha>1\)) of this
restricted algebra, reported here in qutrit units for the seven-level link
model, and vanishes when every \(d_\alpha=1\).  Thus \(k_{\rm bs}=0\) means
only that the single-link block-scalar algebra has no degenerate sector; it is
not the full gauge-invariant commutant.  Appendix~\ref{app:fullgaussdiag}
defines these diagnostics in detail.

\begin{table}[!t]
\centering
\footnotesize
\setlength{\tabcolsep}{1.5pt}
\begin{tabular}{lccccc}
\toprule
graph & links & total & nontriv. & block span & \(k_{\rm bs}\) \\
\midrule
chain-2 & 5 & 9 & 8 & 5 & 0 \\
prism-2 (multigraph) & 6 & 9 & 8 & 5 & 0 \\
prism-3 & 9 & \(\ge2\) & \(\ge1\) & --- & --- \\
$K_{3,3}$ & 9 & \(\ge2\) & \(\ge1\) & --- & --- \\
square-2x2 (4-valent) & 8 & 81 & 80 & 9 & 0 \\
\bottomrule
\end{tabular}
\caption{Full Gauss-law results for the seven-dimensional model.  ``Total''
is \(\dim\mathcal H_{\rm inv}\), including the all-zero vacuum; ``nontriv.''
is the vacuum-deflated dimension \(\dim\mathcal H_{\rm inv}-1\).  The integer
nullities for chain-2, prism-2, and square-2x2 are finite-precision numerical
results, not analytic completeness certificates.  The inequalities for
prism-3 and \(K_{3,3}\) are analytic lower bounds from
Theorem~\ref{thm:loopsinglet}; dashes indicate that the block-scalar
diagnostic was not evaluated in those cases.  ``Block span'' is
\(\dim V_{\rm bs}\), the dimension of the linear span of the restricted
single-link block scalars \(S_\ell^{(a)}\) in Eq.~\eqref{eq:blockscalarspan},
and \(k_{\rm bs}\) is the block-scalar degeneracy diagnostic defined above.  In
every listed case the maximal invariant space has distance one: for prism-3
and \(K_{3,3}\) this follows analytically from the loop construction, and in
the other cases from non-scalar weight-one block scalars.}
\label{tab:corrected}
\end{table}

\paragraph*{Numerical and analytic nullities.}
For chain-2, prism-2, and square-2x2, finite-precision null-space solvers
(Appendix~\ref{app:alg}), implementing the reduced-space construction of
Sec.~\ref{sec:fullgauss}, give
\begin{equation}
\dim\mathcal H_{\rm inv}=
\begin{cases}
9, & \text{chain-2 and prism-2},\\
81, & \text{square-2x2}.
\end{cases}
\label{eq:codedims}
\end{equation}
For chain-2 and prism-2 the reduced dimensions are \(D=441\) and \(D=3087\),
respectively, and the kernel is obtained by dense diagonalization; for
square-2x2, \(D=33\cdot7^4=79\,233>5000\), so the matrix-free Lanczos or
block-power routine is used.  These are numerical nullities with the solver
tolerances reported in Appendix~\ref{app:alg}, not analytic completeness
certificates.  The vacuum-deflated entries are therefore \(8\), \(8\), and
\(80\), respectively.  Independently of these numerical values,
Theorem~\ref{thm:loopsinglet} gives the rigorous lower bounds
\(\dim\mathcal H_{\rm inv}\ge2\) for prism-3 and \(K_{3,3}\); their complete
nullities require an independent recomputation and are not used below.

\paragraph*{Block-scalar sectors.}
For chain-2 and prism-2, the block scalars span a five-dimensional space
(\(\dim V_{\rm bs}=5\)) and have nine one-dimensional simultaneous
eigenspaces, so \(d_\alpha=1\) for all \(\alpha\) and \(k_{\rm bs}=0\).
For square-2x2, \(\dim V_{\rm bs}=9\) and there are \(81\) one-dimensional
simultaneous eigenspaces, again giving \(k_{\rm bs}=0\).  Because in each case
there is more than one simultaneous eigenspace, at least one block scalar
\(S_\ell^{(a)}\) has different eigenvalues on different sectors and is
therefore not a scalar multiple of \(I_{\mathcal H_{\rm inv}}\).  It is a
gauge-invariant weight-one logical observable, which gives
Knill--Laflamme~distance \(d=1\).

\paragraph*{Condition (ii) and condition (iii).}
The vanishing \(k_{\rm bs}=0\) is only a statement about the restricted
single-link block-scalar algebra.  By Appendix~\ref{app:fullgaussdiag}, the
full gauge-invariant commutant restricted to \(\mathcal H_{\rm inv}\) is
\(\operatorname{End}(\mathcal H_{\rm inv})\), which is noncommutative whenever
\(\dim\mathcal H_{\rm inv}>1\).  Hence condition (ii) of
Definition~\ref{def:genuine} is automatically satisfied for the maximal choice
\(\mathcal C=\mathcal H_{\rm inv}\) whenever \(\dim\mathcal H_{\rm inv}>1\),
independently of \(k_{\rm bs}\).  Protection fails instead at condition (iii):
distance one as established above for chain-2, prism-2, and square-2x2 by
non-scalar weight-one block scalars, and analytically for prism-3 and
\(K_{3,3}\)—and indeed for the maximal invariant space of any graph containing
a cycle—by Theorem~\ref{thm:loopsinglet}.  Thus no protected maximal
gauge-invariant space occurs in the five cases listed.  The mathematical
criteria used to interpret these results are summarized in
Appendix~\ref{app:fullgaussdiag}.

These conclusions use the maximal choice
\(\mathcal C=\mathcal H_{\rm inv}\).  They do not rule out a protected proper
subspace \(\mathcal C\subsetneq\mathcal H_{\rm inv}\), other graphs, other
truncations, or subsystem and ancilla constructions.  We therefore use the
Cartan code as a classical testbed for memory-aware decoding
(Secs.~\ref{sec:decoders}--\ref{sec:results}) and study topological subgroup
codes on different link Hilbert spaces in Sec.~\ref{sec:topological}.

\section{Decoders for the Cartan code}\label{sec:decoders}

Section~\ref{sec:fullgauss} found no protected maximal invariant space in the
tested seven-dimensional model.  The Cartan code is nevertheless a useful
controlled testbed: it retains the vertex--link syndrome structure while its
classical nature allows large-scale decoding experiments.  We define the
syndrome map, candidate sets, minimum-weight lookup decoder, and ML baseline,
then construct the history-aware decoder and compare the two in
Sec.~\ref{sec:results}.

\subsection{Syndrome and minimum-weight lookup decoder}
\paragraph*{Syndrome and candidates.}
The syndrome map is Eq.~\eqref{eq:sigma},
\begin{equation}
\sigma:\mathcal L^E\to(\mathbb Z^2)^V,\qquad
\sigma(c)=\bigl(\sigma_v(c)\bigr)_{v\in V}.
\label{eq:syndromemap}
\end{equation}
For an integer $m\ge0$ define the error candidate set
\begin{equation}
\mathcal E_m=\{e\in\mathcal L^E:\operatorname{wt}(e)\le m\}.
\label{eq:candidateset}
\end{equation}
Here \(0\in\mathcal L\) denotes the trivial representation, so a link is
nontrivial when its label is not \(0\).  In the decoder benchmarks the
reference codeword is the all-zero configuration, and therefore
\(\operatorname{wt}(e)\) counts the links with \(e_\ell\ne0\).  For a general
pair of codewords, \(d_{\mathrm H}(c,c')\) counts the links with
\(c_\ell\ne c'_\ell\), as in Eq.~\eqref{eq:distance}.

\paragraph*{Error model.}
In the independent label-flip model each link is left unchanged with
probability $1-p$ and is otherwise assigned one of the six nonzero labels
uniformly, so an error pattern $e$ has probability
\begin{equation*}
P(e)=\Bigl(\frac{p}{6}\Bigr)^{\operatorname{wt}(e)}
(1-p)^{|E|-\operatorname{wt}(e)}.
\end{equation*}
Let \(\mathcal F_1=\{F\in\mathcal L^E:\operatorname{wt}(F)\le1\}\).  We
write \(\mathbf 0\in\mathcal L^E\) for the all-zero label configuration.  The
prior for a syndrome-noise pattern \(F\) is defined for every \(F\in\mathcal L^E\) by
the same independent label-flip model: each link is left unchanged with
probability \(1-q\) and is otherwise assigned one of the six nonzero labels
uniformly, so
\[
P(F)=\Bigl(\frac{q}{6}\Bigr)^{\operatorname{wt}(F)}
(1-q)^{|E|-\operatorname{wt}(F)}.
\]
The restriction to \(\mathcal F_1\) is the decoder's candidate truncation,
not a restriction on the physical syndrome-measurement noise.

\paragraph*{Lookup decoder.}
For the Cartan code of distance \(d\) (Eq.~\eqref{eq:dist}), put
\(t=\lfloor(d-1)/2\rfloor\).  Suppose two errors
\(e_1,e_2\in\mathcal E_t\) have the same syndrome and define
\[
\delta_\ell=W[(e_1)_\ell]-W[(e_2)_\ell]\in\mathbb Z^2.
\]
The equality \(\sigma(e_1)=\sigma(e_2)\) implies
\[
\sum_{\ell\in v}s_{v\ell}\delta_\ell=0
\qquad\text{for every }v\in V.
\]
If \(\delta\ne0\), the lower-bound argument of the girth theorem (which
applies to any nonzero solution of the homogeneous equations) shows that its
support contains a cycle, so \(\operatorname{wt}(\delta)\ge d\).  Indeed,
\(\delta_\ell\ne0\) implies that at least one of \((e_1)_\ell,(e_2)_\ell\) is
nonzero, so \(\operatorname{supp}\delta\subseteq\operatorname{supp}e_1\cup
\operatorname{supp}e_2\), and the union bound gives
\[
\operatorname{wt}(\delta)\le\operatorname{wt}(e_1)+\operatorname{wt}(e_2)
\le2t<d.
\]
Hence \(\delta=0\).  Since \(W\) is injective,
\((e_1)_\ell=(e_2)_\ell\) for every link, so \(e_1=e_2\).  Thus \(\sigma|_{\mathcal E_t}\) is injective: every error of weight at most
\(t\) has a distinct syndrome and is uniquely decodable.  Errors above \(t\)
may still have distinct syndromes, but the distance bound does not guarantee
this.  The
minimum-weight lookup decoder is
\begin{equation*}
\hat e_{\rm LW}(s)
=\arg\min_{e\in\mathcal E_m:\ \sigma(e)=s}\operatorname{wt}(e).
\end{equation*}
If no candidate has the observed syndrome, the lookup returns no correction,
and the sample is counted as a logical failure.  The lookup table is a distance-guarantee
baseline; all numerical comparisons below use the ML baseline.  In the
benchmarks we use the common cutoff \(m=2\).  For Heawood, \(d=6\) gives
\(t=\lfloor(d-1)/2\rfloor=2=m\); every error of weight \(0,1,2\) has a
distinct syndrome, so the table uniquely decodes all errors up to weight two.
For prism-3, \(d=3\) gives \(t=1<m\): only weight \(0\) and \(1\) are
guaranteed.  Weight-two candidates may have ambiguous syndromes and are not
guaranteed to be uniquely decoded; \(m=2\) is a truncation choice, not a
distance guarantee.

\subsection{ML baseline and history-aware decoder}
A single round cannot separate a data error from syndrome-measurement noise.
For rounds $t=1,\dots,R$ let \(e_t\) be the error and \(F_t\) the
syndrome-noise pattern.  The observed syndrome is
\begin{equation}
s_t=\sigma(e_t)+\sigma(F_t).
\label{eq:observedsyndrome}
\end{equation}

\paragraph*{Terminology.}
We distinguish syndrome-measurement noise from its realizations and from the
observed syndrome.  In the discrete model a realization is a link-label
configuration \(F_t\in\mathcal L^E\), contributing \(\sigma(F_t)\) to the
syndrome; this is link-induced additive noise rather than general independent
vertex-check noise.  In the Gaussian benchmarks the noise is an additive
syndrome vector \(\eta_t\), and \(s_t=\sigma(e_t)+\sigma(F_t)\) or
\(\sigma(e_t)+\eta_t\) is the observed syndrome, not itself noise.
``Independent syndrome-measurement noise'' means the \(F_t\) (or \(\eta_t\))
are independent across rounds.  Data errors and syndrome noise can have
different temporal correlations, so history can help when errors persist and
syndrome noise does not; persistent syndrome noise instead makes consecutive
syndromes redundant.  We first define the no-history ML baseline and then the
history-aware decoder.
\paragraph*{ML baseline.}
The ML baseline uses only the final syndrome and jointly infers the error and
syndrome-noise patterns,
\begin{equation}
(\hat e_{\rm ML}(s_R),\hat F_{\rm ML}(s_R))
=\arg\max_{\substack{e\in\mathcal E_m,\ F\in\mathcal F_1\\
\sigma(e)+\sigma(F)=s_R}} P(e)P(F),
\label{eq:ml}
\end{equation}
with the label-flip priors above; only \(\hat e_{\rm ML}(s_R)\) enters the
failure rate.  At \(q=0\), \(P(F)\) reduces to one and the objective reduces to
\(P(e)\); for the small error probabilities used here \(P(e)\) decreases
monotonically with \(\operatorname{wt}(e)\), so the ML baseline coincides with
the minimum-weight lookup decoder up to tie-breaking.  At \(q>0\), ML trades
error weight against syndrome-noise weight, whereas the lookup ignores \(F\).
All numerical comparisons below use this ML baseline.

For a candidate sequence \(e=(e_1,\dots,e_R)\), the syndrome-noise pattern
implied by \(e\) satisfies
\begin{equation}
\sigma\bigl(\hat F_t(e)\bigr)=s_t-\sigma(e_t).
\label{eq:fixednoise}
\end{equation}
Here \(s_t-\sigma(e_t)\) is a syndrome residual and \(\hat F_t(e)\in\mathcal F_1\)
is the pattern whose syndrome equals this residual; it is unique on the
benchmark graphs used here.  If no such pattern exists, the candidate is
discarded.  The history-aware decoder
evaluates the sequence likelihood
\begin{equation}
\begin{aligned}
\log\mathcal L(e)&=\log P(e)+\log P(\hat F_1)\\
&\quad+\sum_{t=2}^{R}\log P\bigl(\hat F_t(e)\mid \hat F_{t-1}(e)\bigr),
\end{aligned}
\label{eq:likelihood}
\end{equation}
where \(P(e)\) is the temporal prior over the candidate sequence,
\(P(\hat F_1)\) is the first-round syndrome-noise prior, and
\(P(\hat F_t\mid \hat F_{t-1})\) is the temporal syndrome-noise kernel.  The decoder
returns \(\hat e=\arg\max_{e}\log\mathcal L(e)\) over the candidate sequences.
If no candidate sequence survives every round, the implementation falls back
to the final-round ML estimate \(\hat e_{\rm ML}(s_R)\); if that estimate is
also unavailable, the sample is counted as a failure.  In the persistent-error
forward pass, an empty candidate list in any round triggers the same fallback.
For a surviving candidate sequence, sequential evaluation gives the exact
likelihood of the implied finite Markov chain; the remaining approximations
are the candidate truncations and this explicit fallback rule.  For \(R=1\), Eq.~\eqref{eq:likelihood} reduces to
Eq.~\eqref{eq:ml} with \(s_R=s_1\), so the history-aware decoder and the ML
baseline coincide up to tie-breaking.  For \(R>1\), the history-aware decoder
uses the full sequence \(s_1,\dots,s_R\).  Equation~\eqref{eq:likelihood} is
the static-error likelihood; the persistent-error benchmark instead uses the
marginal likelihood of Eq.~\eqref{eq:persistentmarginal} in
Sec.~\ref{sec:results}.  Model-specific priors, transition kernels, and
candidate sets are specified there.

\subsection{Candidate sets and computational cost}
The benchmarks truncate at weight-two errors and weight-one syndrome-noise patterns.
The error candidate sets contain
\begin{equation}
\begin{aligned}
|\mathcal E_2|&=
1351\ (\text{prism-3}),\quad
7687\ (\text{Heawood}),\\
&\quad 22\,897\ (\text{Nauru}),
\end{aligned}
\label{eq:candidatesizes}
\end{equation}
while the syndrome-noise pattern sets $\mathcal F_1$ contain $55$, $127$, and $217$ patterns.
For the static-error benchmark, the history-aware decoder evaluates the
implied Markov-chain likelihood sequentially for each candidate error
\(e\in\mathcal E_m\), so it costs \(O(|\mathcal E_m|R)\) terms per sample.  The persistent-error benchmark
marginalizes over prior-round candidates, giving \(O(R|\mathcal E_m|^2)\) for
the same candidate-set size.  The Gaussian likelihood in Sec.~\ref{sec:results}
is evaluated with a precomputed covariance inverse.  The
truncation at weight-two errors and weight-one syndrome-noise patterns is the main
approximation within the decoder.  The weight-three check in
Appendix~\ref{app:truncation} and Table~\ref{tab:truncation} finds no resolved
change in the history/ML ratio at the tested points.  The syndrome-noise cutoff
remains weight one, so this check does not establish convergence with respect
to that cutoff or at higher error rates.  Thus the benchmark compares
three objects: the lookup decoder as a distance-guarantee reference, the ML
baseline using only \(s_R\), and the history-aware decoder using
\(s_1,\dots,s_R\).  Section~\ref{sec:results} quantifies the gain of the latter
two over the same candidate sets.

\section{Memory-aware decoding results}\label{sec:results}

This section quantifies the benefit of syndrome history on the Cartan-code
testbed.  The figures of merit are the exact-recovery logical error rate
\(p_L\) and the ratio \(r=p_L^{\rm hist}/p_L^{\rm ML}\).  We examine
independent syndrome-measurement noise and its physical error-rate dependence,
persistent data errors, correlated sticky syndrome noise, Gaussian OU noise,
and microscopic spin--boson and influence-functional-derived covariance models.
Across these benchmarks history helps when the single-round syndrome is
ambiguous and syndrome noise is not persistent, while noise memory makes
consecutive measurements less informative; the endpoint \(r=1\) at full
persistence is exact for the sticky and OU models.

For each seed \(j\), let \(p_{L,j}^{\rm ML}\) and \(p_{L,j}^{\rm hist}\) be the
failure rates of the ML baseline and history-aware decoder.  On seeds with
\(p_{L,j}^{\rm ML}>0\), define
\begin{equation}
r_j=\frac{p_{L,j}^{\rm hist}}{p_{L,j}^{\rm ML}},\qquad
r=\frac1n\sum_{j=1}^n r_j,\qquad r\ge0.
\label{eq:ratio}
\end{equation}
Thus \(r\) is the mean of the per-seed ratios, not the ratio of two seed means;
seeds with a zero ML denominator are excluded.  Parentheses and error bars for
\(r\) are the sample standard deviations of the \(r_j\), with denominator
\(n-1\).  The separate \(p_L\) entries in tables are means of per-seed failure
rates.  Here \(r<1\) means a history gain, \(r=1\) no gain, and \(r>1\) means
that history is worse.  The physical error
probability is \(p\), and \(q\) is the per-link syndrome-noise probability.  We count a
decoder failure when the recovered error pattern differs from the true one,
\begin{equation}
p_L=\Pr\bigl[\hat e\ne e\bigr]
=\frac1{N_{\rm samp}}\sum_{i=1}^{N_{\rm samp}}
\mathbf 1\bigl[\hat e_i\ne e_i\bigr],
\label{eq:logicalerror}
\end{equation}
estimated over \(N_{\rm samp}\) samples.  This exact-recovery criterion also
counts stabilizer-equivalent corrections as failures.  Unless otherwise stated,
the results use \(R=2\); the multi-round persistent-error scan varies
\(R=1,\dots,8\) and evaluates the failure indicator on the final round,
\(\hat e_R\ne e_R\).  For each round \(s_t=\sigma(e_t)+\sigma(F_t)\); the
persistent-error benchmark has \(F_t=\mathbf 0\), and for Gaussian baths \(s\)
is the stacked vector of the \(R\) observed syndromes.

\subsection*{Decoder objectives}
For the static-error benchmark, \(e=(e,\dots,e)\) with \(e\in\mathcal E_m\),
\(P(e)=P(e_1)\), and the objective is Eq.~\eqref{eq:likelihood}.  Let
\(P_{\rm flip}(F)=P(F)\) be the i.i.d.\ label-flip prior with per-link flip
probability \(q\), defined for every \(F\in\mathcal L^E\).  For sticky
syndrome-measurement noise,
\begin{equation}
P(F_t\mid F_{t-1})=\lambda_N\,\delta_{F_t,F_{t-1}}
+(1-\lambda_N)\,P_{\rm flip}(F_t),
\label{eq:sticky}
\end{equation}
where \(\lambda_N\in[0,1]\): \(\lambda_N=0\) gives independent
syndrome-measurement noise, while \(\lambda_N=1\) freezes the syndrome-noise
pattern.

For persistent errors with memory parameter \(\lambda_{\rm pers}\), the
transition kernel is
\begin{equation}
P(e_t\mid e_{t-1})
=\prod_{\ell\in E}\bigl[
\lambda_{\rm pers}\,\delta_{e_{t,\ell},e_{t-1,\ell}}
+(1-\lambda_{\rm pers})P_{\rm flip}(e_{t,\ell})\bigr],
\label{eq:persistentkernel}
\end{equation}
with the single-link probabilities \(P_{\rm flip}(0)=1-p\) and
\(P_{\rm flip}(a)=p/6\) for \(a\ne0\).
For the two-round benchmark the decoder chooses \(e_2\in\mathcal E_m\) with
\(\sigma(e_2)=s_2\) to maximize the marginal likelihood
\begin{equation}
\log\mathcal L_{\rm pers}(e_2)
=\log\sum_{\substack{e_1\in\mathcal E_m\\ \sigma(e_1)=s_1}}
P(e_1)P(e_2\mid e_1).
\label{eq:persistentmarginal}
\end{equation}
The multi-round case is analogous, with the earlier error sequence
marginalized out.

For the discrete benchmarks, the ML baseline is Eq.~\eqref{eq:ml} and includes
the data-error prior \(P(e)\).  The Gaussian benchmarks (OU, spin--boson, and
bath-covariance models) instead use the conditional Gaussian likelihood given
below with covariance \(\Sigma\); both their final-round baseline and history
objective minimize the quadratic form without adding \(\log P(e)\).  This is
the likelihood-only convention used by the implementation, so quantitative
comparisons across the discrete and Gaussian families should not be read as
using an identical prior-weighted MAP objective.

\begin{table}[!t]
\centering
\small
\setlength{\tabcolsep}{3pt}
\caption{Exact-recovery logical error rates for independent syndrome-measurement noise on
prism-3 and the Heawood code ($d=6$).  The ML baseline is the
\emph{maximum-likelihood} decoder; the history-aware decoder uses both
rounds.  Values are means with standard deviations in parentheses over five
seeds (2000 samples for prism-3, 1000 for Heawood).}
\label{tab:heawood}
\begin{tabular}{lcccc}
\toprule
graph & $p$ & $q$ & ML baseline & history-aware \\
\midrule
prism-3 & 0.01 & 0.01 & 0.085(4) & 0.008(2) \\
prism-3 & 0.02 & 0.01 & 0.090(4) & 0.011(3) \\
prism-3 & 0.01 & 0.05 & 0.142(10) & 0.120(6) \\
prism-3 & 0.02 & 0.05 & 0.197(7) & 0.124(7) \\
Heawood & 0.01 & 0.01 & 0.187(17) & 0.038(4) \\
Heawood & 0.02 & 0.01 & 0.194(12) & 0.044(4) \\
Heawood & 0.01 & 0.05 & 0.384(11) & 0.369(4) \\
Heawood & 0.02 & 0.05 & 0.468(24) & 0.393(17) \\
\bottomrule
\end{tabular}
\end{table}

\begin{table}[!t]
\centering
\caption{History/ML baseline ratio for sticky syndrome-measurement noise at
$p=q=0.01$ and two rounds.  The advantage decreases with the syndrome-noise memory $\lambda_N$ and
vanishes at full persistence.  Values are means with standard deviations in
parentheses over five seeds.}
\label{tab:sticky}
\small
\setlength{\tabcolsep}{2.5pt}
\begin{tabular}{lccccc}
\toprule
graph & $\lambda_N=0$ & 0.25 & 0.50 & 0.75 & 1.0 \\
\midrule
prism-3 & 0.094(24) & 0.331(39) & 0.536(33) & 0.778(38) & 1.000 \\
Heawood & 0.204(33) & 0.399(28) & 0.627(26) & 0.788(50) & 1.000 \\
Nauru   & 0.332(14) & 0.545(40) & 0.636(30) & 0.833(28) & 1.000 \\
\bottomrule
\end{tabular}
\end{table}

\subsection{Syndrome-measurement noise}

For each sample we draw \(e\) from \(P(e)\), draw \(F_t\) independently
linkwise from \(P_{\rm flip}\) with per-link probability \(q\), and set
\(s_t=\sigma(e)+\sigma(F_t)\); the decoder truncation
\(\operatorname{wt}(F)\le1\) is not applied to the generated noise.

For \(\lambda_N=0\), Eq.~\eqref{eq:sticky} reduces to independent syndrome-measurement noise, so
the history-aware decoder maximizes
\begin{equation*}
\begin{aligned}
\log L(e)&=\log P(e)\\
&\quad+\sum_{t=1}^{R}\log P_{\rm flip}\bigl(\hat F_t(e)\bigr),
\qquad e=(e,\dots,e)\in\mathcal E_m,
\end{aligned}
\end{equation*}
where \(\hat F_t(e)=s_t-\sigma(e)\); the ML baseline is Eq.~\eqref{eq:ml} on
\(s_R\).

\begin{figure}[!t]
\centering
\includegraphics[width=\columnwidth]{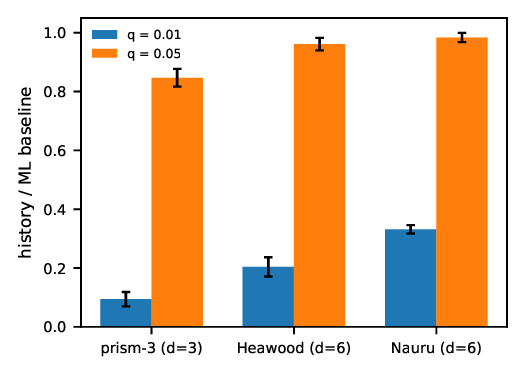}
\caption{History/ML baseline ratio
\(r=p_L^{\rm hist}/p_L^{\rm ML}\) under independent two-round syndrome-measurement noise
at \(p=0.01\) for \(q=0.01\) and \(q=0.05\).  Values below one indicate a
history gain; lower is better.}
\label{fig:syndrome}
\end{figure}

Figure~\ref{fig:syndrome} shows the ratio
\(r=p_L^{\rm hist}/p_L^{\rm ML}\) under independent two-round syndrome-measurement noise
at \(p=0.01\) for \(q=0.01\) and \(q=0.05\); values below one indicate a gain
from syndrome history.  At \(p=0.01\) and \(q=0.01\), history reduces the
exact-recovery failure rate from \(0.085\) to \(0.008\) on prism-3 and from
\(0.187\) to \(0.038\) on Heawood (Table~\ref{tab:heawood}); these are gains
of about an order of magnitude and a factor of five, respectively.  The gain
is strongly \(q\)-dependent.  At \(q=0.05\), Table~\ref{tab:heawood} gives,
for example, \(0.384\to0.369\) for Heawood at \(p=0.01\) and
\(0.468\to0.393\) at \(p=0.02\); the corresponding prism-3 rows show the same
trend, so the ML baseline is already competitive.  Although Heawood has
\(d=6\) and can correct up to two errors in the distance-guarantee sense, its
whole-pattern exact-recovery failure rates in Table~\ref{tab:heawood} are
higher than those of prism-3; distance alone does not determine this metric.
The relative history gain is largest when the syndrome-noise pattern is
sparse.

\subsection{Physical error-rate scan under independent syndrome-measurement noise}

This scan uses the same static-error likelihood as in the previous
subsection, with \(p\) varied at fixed \(q=0.01\).

\begin{figure}[!t]
\centering
\includegraphics[width=\columnwidth]{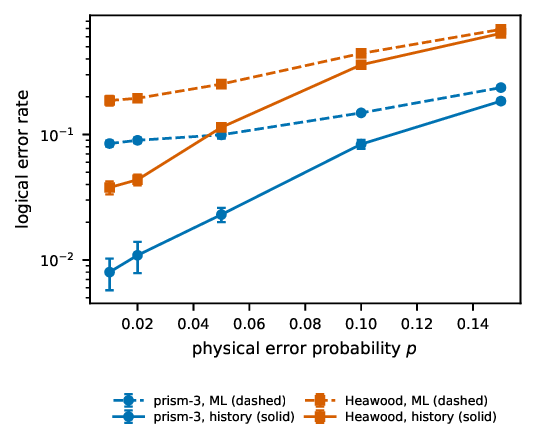}
\caption{Exact-recovery failure rate (labeled ``logical error rate'' in the
figure) versus physical error probability \(p\) at \(q=0.01\),
\(\lambda_N=0\), and two rounds, for \(p=0.01\)--\(0.15\).  Dashed: ML baseline; solid: history-aware.  Error bars are standard
deviations over five seeds.}
\label{fig:threshold}
\end{figure}

Figure~\ref{fig:threshold} shows the exact-recovery failure rate versus the
physical error probability \(p\) at \(q=0.01\), \(\lambda_N=0\), and two
rounds.  The scan uses \(p=0.01,0.02,0.05,0.10,0.15\).  History is lower
across the range.  The relative gain, \(r=p_L^{\rm hist}/p_L^{\rm ML}\), is
largest at small \(p\): \(r=0.094\) at \(p=0.01\) versus \(0.781\) at
\(p=0.15\) for prism-3, and \(0.204\) versus \(0.930\) for Heawood.  At high
\(p\) both failure rates grow and the relative gain shrinks.  This is a
performance scan, not a threshold measurement; no threshold crossing is
resolved in this range.  The quoted ratios are means of per-seed ratios as in
Eq.~\eqref{eq:ratio} and are not plotted separately.  At high \(p\), candidate
truncation and samples that are irrecoverable by either decoder also
contribute to the shrinking relative gain.

\subsection{Persistent errors and multi-round history}

The history-aware decoder maximizes the marginal likelihood
Eq.~\eqref{eq:persistentmarginal} with the transition kernel
Eq.~\eqref{eq:persistentkernel}, while the ML baseline uses Eq.~\eqref{eq:ml}
on \(s_R\); for \(R>2\), the earlier error sequence is marginalized
analogously.

\begin{figure}[!t]
\centering
\includegraphics[width=\columnwidth]{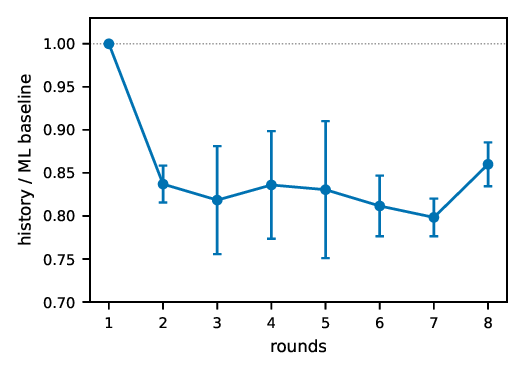}
\caption{History/ML baseline ratio versus the number of rounds on prism-3 for
link-wise persistent errors (\(p=0.05\), \(\lambda_{\rm pers}=0.5\)) and exact
syndrome measurements.  The gain empirically saturates within the tested
candidate truncation and fallback implementation.}
\label{fig:multiround}
\end{figure}

When the error is link-wise persistent but the syndrome measurements are
exact, the history advantage depends on whether the final syndrome is
ambiguous within the candidate set.  Here exact means \(F_t=\mathbf 0\) for every
round, so \(s_t=\sigma(e_t)\); the only uncertainty is the data-error
evolution, not syndrome measurement.  We use a Markov model in which each link
keeps its previous label with probability \(\lambda_{\rm pers}\) and is
otherwise redrawn.  The
ML baseline sees only the final syndrome \(s_R\).  If \(s_R\) uniquely
determines the error within the candidate set, earlier rounds add no
information; this is the case for the weight-two errors of Heawood.  On prism-3, weight-two syndromes can be ambiguous, so the history-aware
decoder can use \(s_1,\dots,s_{R-1}\) and the persistence kernel
\(P(e_t\mid e_{t-1})\) of Eq.~\eqref{eq:persistentkernel} to resolve the
final error.
Figure~\ref{fig:multiround} shows the resulting ratio at \(p=0.05\) and
\(\lambda_{\rm pers}=0.5\): it falls from one at \(R=1\) to \(0.8370\) at
\(R=2\), and subsequently fluctuates between \(0.7983\) and \(0.8600\) for
\(R=2,\ldots,8\).  This is an empirical saturation within the tested candidate
truncation and final-round-ML fallback rule, not a consequence of the factor
\(\lambda_{\rm pers}^{R-1}\) alone.

\subsection{Correlated syndrome noise and the history-redundancy limit}

The history-aware decoder maximizes Eq.~\eqref{eq:likelihood} with the
sticky kernel Eq.~\eqref{eq:sticky}, while the ML baseline uses
Eq.~\eqref{eq:ml} on \(s_R\).

\begin{figure}[!t]
\centering
\includegraphics[width=\columnwidth]{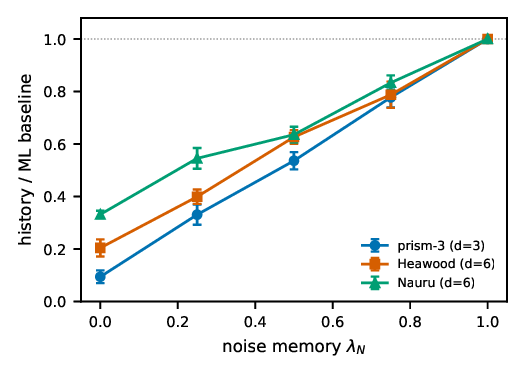}
\caption{History/ML baseline ratio versus syndrome-noise memory \(\lambda_N\) at
\(q=0.01\), \(p=0.01\), and two rounds.  The advantage decreases with memory
and vanishes at full persistence.  Error bars are standard deviations over five
seeds.}
\label{fig:boundary}
\end{figure}

Figure~\ref{fig:boundary} and Table~\ref{tab:sticky} show the central result:
the history gain is largest for independent syndrome-measurement noise
(\(\lambda_N=0\)) and, in the sampled \(q=0.01\) scan, decreases as the
syndrome-noise pattern becomes persistent.  It vanishes at \(\lambda_N=1\),
where the two rounds carry the same syndrome information.  We call this a
history-redundancy limit: a decoder-level condition \(r\to1\), not a
Markovian--non-Markovian transition.  The sticky kernel is a first-order
Markov kernel for every \(\lambda_N\), including the degenerate persistent
limit.  The limit is controlled primarily by the syndrome-noise memory, not by
\(q\) alone: at small \(q\)
the ratio
changes strongly with \(\lambda_N\), whereas at \(q=0.05\) (not shown in
Fig.~\ref{fig:boundary}) the ML baseline is already strong and the
remaining gain is small (ratio \(\approx0.84\)--\(0.96\)) even at
\(\lambda_N=0\).  A minimum-weight lookup baseline would overstate the gain at
high \(q\), so all comparisons use the ML baseline.

\begin{figure}[!t]
\centering
\includegraphics[width=\columnwidth]{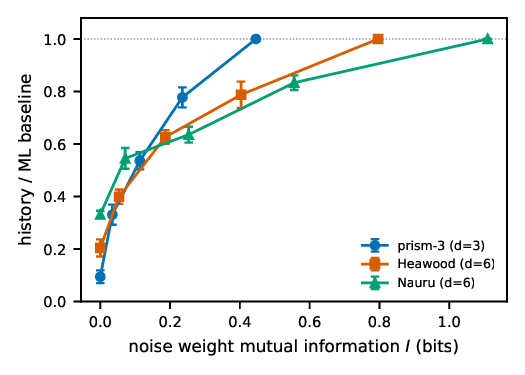}
\caption{History/ML baseline ratio versus the weight-level mutual information
\(I(W_t;W_{t+1})\) in bits at \(q=0.01\).  The ratio increases with \(I\),
i.e.\ the gain decreases with memory.  Error bars are standard deviations over
five seeds.}
\label{fig:memory}
\end{figure}

To quantify memory we use the weight-level mutual information
\(I(W_t;W_{t+1})\) of consecutive syndrome-noise weights, with \(\log\) taken base 2 so
that \(I\) is measured in bits.  Let \(n_\ell=n_{\rm links}\) be the number of
links and \(W_t\) the number of faulty links in round \(t\).  This is a scalar
diagnostic of temporal correlation within the sticky model; the decoder itself
uses the full pattern transition \(P(F_t\mid F_{t-1})\), not only \(W_t\).
The mutual information is not an operational Markovianity criterion: Markov
chains can have nonzero temporal mutual information, and at full persistence
\(I(W_t;W_{t+1})=H(W_t)\) depends on \(n_\ell\) and \(q\).  For
\(0\le\lambda_N<1\) the stationary weight distribution is
\begin{equation}
P(W_t=w)=\binom{n_\ell}{w}q^{w}(1-q)^{n_\ell-w},
\qquad w=0,\dots,n_\ell.
\label{eq:binomial}
\end{equation}
For the sticky model the transition kernel is
\begin{equation}
\begin{aligned}
P(W_t=w'\mid W_{t-1}=w)
={}&\lambda_N\,\delta_{w,w'}\\
&+(1-\lambda_N)\binom{n_\ell}{w'}\\
&\quad\times q^{w'}(1-q)^{n_\ell-w'},
\end{aligned}
\label{eq:stickyweight}
\end{equation}
so the joint distribution is $P(w,w')=P(w)P(w'\mid w)$ and
\begin{equation}
I(W_t;W_{t+1})
=\sum_{w,w'=0}^{n_\ell}P(w,w')\log\frac{P(w,w')}{P(w)P(w')}.
\label{eq:mutualinfo}
\end{equation}
Since the process is stationary, \(I(W_t;W_{t+1})\) is independent of \(t\);
it is a single memory coordinate determined by \(n_\ell\), \(q\), and
\(\lambda_N\).  The correlation time is
\begin{equation}
\tau=-\frac1{\ln\lambda_N}.
\label{eq:corrtime}
\end{equation}
These expressions are used for \(0<\lambda_N<1\); the limits
\(\lambda_N\to0\) and \(\lambda_N\to1\) are understood separately.
Figure~\ref{fig:memory} plots the ratio \(r\) against \(I\).  For each graph
\(r\) increases with \(I\) (the trend is monotonic within the error bars),
i.e.\ the gain \(1-r\) decreases; at
\(I=0\) the ratios are \(r=0.094\), \(0.204\), and \(0.332\) for prism-3,
Heawood, and Nauru.

\subsection{Gaussian additive syndrome noise}

The ML baseline uses the Gaussian likelihood given below with
\(\Sigma=\sigma^2I\) on \(s_R\); the history-aware objective uses the full
covariance.

To check that the boundary is not an artifact of the discrete sticky model,
we also simulate Ornstein--Uhlenbeck (OU) additive syndrome noise.  Here the
noise is modeled directly as an additive syndrome vector \(\eta_t\), not as a
link-label pattern \(F_t\), so \(s_t=\sigma(e_t)+\eta_t\).

\begin{equation}
\eta_1\sim\mathcal N(0,\sigma^2 I),\qquad
\eta_t=\lambda_{\rm OU}\,\eta_{t-1}
+\sqrt{1-\lambda_{\rm OU}^2}\,\xi_t,
\label{eq:ou}
\end{equation}
with \(\xi_t\sim\mathcal N(0,\sigma^2 I)\).  The process is stationary with
\begin{equation}
\mathbb E[\eta_t]=0,\qquad
\mathbb E[\eta_t\eta_{t'}^{\mathsf T}]
=\sigma^2\lambda_{\rm OU}^{|t-t'|}I,
\label{eq:oucov}
\end{equation}
and, for \(0<\lambda_{\rm OU}<1\), correlation time
\(\tau=-1/\ln\lambda_{\rm OU}\).  For \(R\) rounds the stacked noise has
covariance
\begin{equation}
\Sigma=\sigma^2 C\otimes I,\qquad
C_{tt'}=\lambda_{\rm OU}^{|t-t'|}.
\label{eq:ouSigma}
\end{equation}
For \(0\le\lambda_{\rm OU}<1\) and \(\sigma>0\), the covariance is invertible.
For the static-error benchmark \(e_t=e\), stack
\(s=(s_1,\dots,s_R)\) and \(\mu_e=(\sigma(e),\dots,\sigma(e))\).  The residual
\(\eta=s-\mu_e\) is Gaussian with covariance \(\Sigma\), so the history-aware decoder
maximizes the exact Gaussian likelihood
\begin{equation}
\log\mathcal L_{\rm OU}(e)
=-\tfrac12\,(s-\mu_e)^{\mathsf T}\Sigma^{-1}(s-\mu_e)
+\mathrm{const}
\label{eq:ouloglik}
\end{equation}
over the static candidates \(e\in\mathcal E_m\), up to an
\(e\)-independent normalization.  Equivalently, with
\(x_t=s_t-\sigma(e)\),
\begin{equation*}
\begin{aligned}
\log\mathcal L_{\rm OU}(e)
&=-\frac{1}{2\sigma^2}\|x_1\|^2\\
&\quad-\frac{1}{2\sigma^2(1-\lambda_{\rm OU}^2)}\\
&\quad\times\sum_{t=2}^{R}\|x_t-\lambda_{\rm OU}x_{t-1}\|^2
+\mathrm{const},
\end{aligned}
\end{equation*}
which penalizes violations of the OU transition.  At
\(\lambda_{\rm OU}=0\), \(C=I\) and the history-aware decoder averages the rounds
(effective variance \(\sigma^2/R\)); at \(\lambda_{\rm OU}=1\), \(C_{tt'}=1\),
the noise is constant and the two decoders coincide.  This endpoint is
evaluated as the common-noise limit, not by literally inverting the singular
covariance in Eq.~\eqref{eq:ouloglik}.

\begin{figure}[!t]
\centering
\includegraphics[width=\columnwidth]{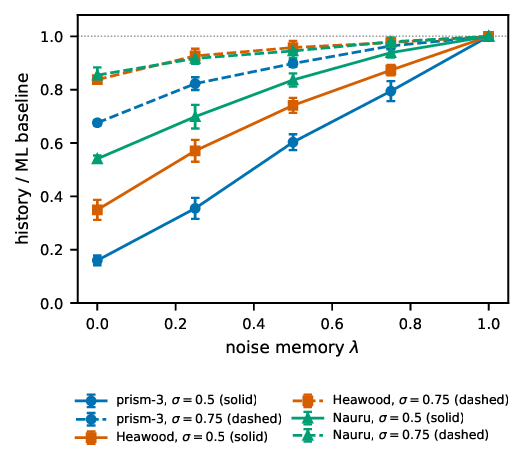}
\caption{History/ML baseline ratio under OU additive syndrome noise at \(p=0.05\) and
two rounds, for prism-3, Heawood and Nauru and two additive-noise amplitudes \(\sigma\).  The
ratio rises from its value at \(\lambda_{\rm OU}=0\) to one as the syndrome-noise memory
increases.  Error bars are standard deviations over five seeds; the
horizontal-axis label \(\lambda\) denotes \(\lambda_{\rm OU}\).}
\label{fig:ou}
\end{figure}

At \(\sigma=0.5\) the ratio rises from \(0.160\pm0.018\) (prism-3),
\(0.350\pm0.038\) (Heawood), and \(0.541\pm0.012\) (Nauru) at
\(\lambda_{\rm OU}=0\) to exactly one at \(\lambda_{\rm OU}=1\).  At
\(\sigma=0.75\) both failure rates are large and the relative gain is smaller.

\subsection{Spin--boson bath}

The history-aware decoder uses the Gaussian likelihood
Eq.~\eqref{eq:ouloglik} with \(\Sigma\) from the Drude correlation, while the
ML baseline uses only \(s_R\).

To connect the colored syndrome-noise models to a microscopic bath, we use the
Drude Ohmic spectral density
$J(\omega)=\alpha\,\omega\gamma^2/(\omega^2+\gamma^2)$ \cite{Leggett1987}.
We use units \(\hbar=k_B=1\).  For the numerical results, adaptive quadrature
evaluates the symmetrized
correlation on the finite interval \(0\le\omega\le50\gamma\):
\begin{equation}
C_{\rm D}(t)=\int_0^{50\gamma}d\omega\,J(\omega)
\coth(\beta\omega/2)\cos(\omega t).
\label{eq:drude}
\end{equation}
At \(T=0\) we set \(\coth(\beta\omega/2)=1\).  The finite upper limit also
regularizes the logarithmic zero-lag integral of this Drude spectrum and
remains part of the numerical bath definition, including after normalization.
We divide the raw covariance by \(C_{\rm D}(0)\), multiply by \(\sigma^2\), and
use
\begin{equation}
\rho=\frac{C_{\rm D}(dt)}{C_{\rm D}(0)},\qquad C_{\rm D}(0)>0,
\label{eq:rho}
\end{equation}
as the correlation coordinate.  At \(p=0.05\), \(\sigma=0.5\), two rounds and
\(dt=1\), Table~\ref{tab:spinboson} reports the resulting ratios.

\begin{table}[!t]
\centering
\small
\caption{Spin--boson (Drude) history/ML baseline ratios at \(p=0.05\),
\(\sigma=0.5\), and two rounds.  The Drude bath uses \(\alpha=0.1\),
\(\gamma=1.0\), and \(dt=1\); temperature \(T\) is in units of \(\gamma\).
Values are means with standard deviations in parentheses over five seeds
(300 samples for prism-3 and Heawood, 200 for Nauru).}
\label{tab:spinboson}
\setlength{\tabcolsep}{3pt}
\begin{tabular}{lcccc}
\toprule
$T$ & $\rho$ & prism-3 & Heawood & Nauru \\
\midrule
0.0  & $-0.014$ & 0.150(22) & 0.335(41) & 0.531(11) \\
1.0  & 0.190    & 0.296(37) & 0.517(47) & 0.655(22) \\
5.0  & 0.345    & 0.448(41) & 0.647(28) & 0.757(35) \\
10.0 & 0.364    & 0.470(40) & 0.657(27) & 0.765(35) \\
\bottomrule
\end{tabular}
\end{table}

Over the sampled temperatures, \(\rho\) and the history ratio both increase.
At \(T=0\) the finite-window correlation is slightly negative and the gain is
largest in this scan.

\subsection{Influence-functional-derived bath covariance}

The same Gaussian likelihood Eq.~\eqref{eq:ouloglik} is used with a covariance
obtained from the bath-correlation routine of the companion
influence-functional code~\cite{PTMPO}; no PT-MPO is constructed in the decoder
calculation.  For a stationary Gaussian bath, distinguish the generally complex
two-point function from its real symmetric part:
\begin{equation}
\begin{aligned}
\mathcal C(\tau)&=\langle\hat x(\tau)\hat x(0)\rangle,\\
C_s(t,t')&=\frac12\left\langle\{\hat x(t),\hat x(t')\}\right\rangle
=\operatorname{Re}\mathcal C(t-t').
\end{aligned}
\label{eq:wick}
\end{equation}
Only \(C_s\), evaluated at \(|t-t'|\), enters the classical syndrome
covariance.  The full complex two-point function determines a Gaussian
influence functional; retaining only \(C_s\) is a classical Gaussian covariance
proxy, not a reconstruction of the full process tensor.

For the Drude case, the routine uses
\begin{equation*}
\begin{aligned}
J_{\rm IF}(\omega)&=\frac{2\alpha\omega\omega_c^2}
{\omega^2+\omega_c^2},\\
\mathcal C_{\rm IF}(\tau)
&=\frac1\pi\int_0^{\Omega_{\rm IF}}d\omega\,J_{\rm IF}(\omega)\\
&\quad\times\bigl[\coth(\beta\omega/2)\cos(\omega\tau)
-i\sin(\omega\tau)\bigr],
\end{aligned}
\end{equation*}
with \(\Omega_{\rm IF}=40\omega_c\) at \(T=0\) and
\(\Omega_{\rm IF}=\max(40\omega_c,200/\beta)\) at finite temperature.  The
normalized covariance uses \(\operatorname{Re}\mathcal C_{\rm IF}\).  Ohmic and
Lorentzian correlations are evaluated by the same companion routine with their
respective spectral densities and finite integration conventions.
Table~\ref{tab:ptmpo} reports the resulting ratios at \(p=0.05\),
\(\sigma=0.5\), \(\alpha=0.1\), \(\omega_c=1.0\), \(dt=1\), and two rounds.

\begin{table}[!t]
\centering
\small
\setlength{\tabcolsep}{2.5pt}
\caption{Influence-functional-derived bath-covariance results on prism-3,
Heawood, and Nauru at \(p=0.05\), \(\sigma=0.5\), \(\alpha=0.1\), \(\omega_c=1.0\),
\(dt=1\), and two rounds.  Values are means with standard deviations in
parentheses over five seeds (300 samples for prism-3 and Heawood, 200 for
Nauru).}
\label{tab:ptmpo}
\begin{tabular}{lccccc}
\toprule
bath & \(T\) & \(\rho\) & prism-3 & Heawood & Nauru \\
\midrule
Ohmic & 0.0 & 0.000 & 0.160(18) & 0.350(38) & 0.541(12) \\
Ohmic & 5.0 & 0.495 & 0.597(26) & 0.741(30) & 0.835(26) \\
Drude & 0.0 & $-0.009$ & 0.155(21) & 0.339(41) & 0.533(13) \\
Drude & 5.0 & 0.292 & 0.401(45) & 0.615(38) & 0.725(37) \\
Lorentzian & 0.0 & 0.048 & 0.199(25) & 0.393(47) & 0.570(10) \\
Lorentzian & 5.0 & 0.299 & 0.408(45) & 0.621(43) & 0.730(38) \\
\bottomrule
\end{tabular}
\end{table}

Table~\ref{tab:ptmpo} shows the same trend in all three bath families.  At
\(T=0\), where \(\rho\approx0\), the ratio is \(0.155\)--\(0.199\) on
prism-3, \(0.339\)--\(0.393\) on Heawood, and \(0.533\)--\(0.570\) on Nauru.
At \(T=5\), where \(\rho\approx0.29\)--\(0.50\), it rises to
\(0.401\)--\(0.597\), \(0.615\)--\(0.741\), and \(0.725\)--\(0.835\),
respectively.  Both the bath family and the finite integration convention
affect the quantitative value of \(\rho\).  In particular, the two Drude
implementations have the same spectral shape up to an overall factor that
cancels upon normalization; their different finite integration windows account
for the different Drude values of \(\rho\) in the two tables.

The statement \(r\to1\) at full persistence is exact for the sticky and OU
models; it is not extrapolated to an unexamined infinite-temperature or
zero-cutoff bath limit.  These results complete the decoder-level analysis of
the Cartan code.  We now turn to topological subgroup codes, which provide
protected codes rather than a classical testbed.

\section{Topological subgroup codes}\label{sec:topological}

The no-go of Sec.~\ref{sec:fullgauss} applies to the full non-Abelian link
representation, not to every code with an SU(3) gauge structure.  A
constructive alternative restricts to a subgroup \(G\subset SU(3)\) and uses
its quantum double.  We treat the center \(Z_3\) (Abelian toric code) and
\(S_3\) (non-Abelian quantum double) on link Hilbert spaces different from
the seven-dimensional model.  The anyon counts and ground-space dimensions
are exact; finite-size ranks are numerical checks.  A ground-space parent
Hamiltonian is defined below, while the excitation-resolved plaquette algebra,
complete distance search, and anyon decoder remain open.

\subsection{The \(Z_3\) toric code}

\begin{figure}[!t]
\centering
\begin{tikzpicture}[scale=0.75,font=\scriptsize]
% (a) vertex
\begin{scope}
  \coordinate (v) at (0,0);
  \draw (v)--(90:1.05) node[above] {\(1\ +\)};
  \draw (v)--(0:1.05) node[right] {\(2\ +\)};
  \draw (v)--(270:1.05) node[below] {\(3\ -\)};
  \draw (v)--(180:1.05) node[left] {\(4\ -\)};
  \fill (v) circle (1.5pt);
  \node at (0,-1.65) {(a) vertex};
\end{scope}
% (b) plaquette, centered on the same horizontal axis
\begin{scope}[shift={(3.6,0)}]
  \coordinate (a) at (-0.6,-0.6);
  \coordinate (b) at (0.6,-0.6);
  \coordinate (c) at (0.6,0.6);
  \coordinate (d) at (-0.6,0.6);
  \draw (a)--(b) node[midway,below] {\(2\ +\)};
  \draw (b)--(c) node[midway,right] {\(1\ +\)};
  \draw (c)--(d) node[midway,above] {\(4\ -\)};
  \draw (d)--(a) node[midway,left] {\(3\ -\)};
  \node at (0,-1.65) {(b) plaquette};
\end{scope}
\end{tikzpicture}
\caption{Local labeling used in Eqs.~\eqref{eq:Av} and \eqref{eq:Bp}.  In
(a) the labels increase clockwise from the top; in (b) they increase
clockwise from the right.  The sign of each exponent is shown next to its
label.  Both panels use the same sign tuple \((+,+,-,-)\); this reading
convention matches Eqs.~\eqref{eq:Av} and \eqref{eq:Bp} and does not indicate
link orientation.}
\label{fig:z3local}
\vspace{0.5\baselineskip}
\end{figure}
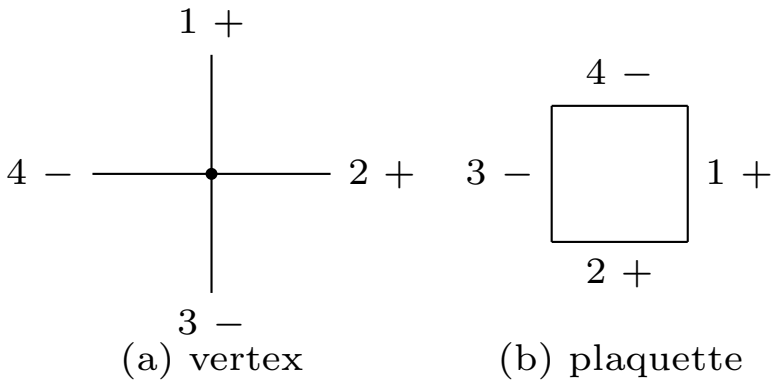

Consider an \(L_x\times L_y\) torus with \(V=L_xL_y\) vertices, \(P=V\)
plaquettes, and \(|E|=2V\) links.  Each link carries a qutrit with Pauli
operators
\begin{equation}
X|j\rangle=|j+1\bmod3\rangle,\qquad
Z|j\rangle=\omega^j|j\rangle,\qquad
\omega=e^{2\pi i/3},
\label{eq:z3pauli}
\end{equation}
satisfying \(ZX=\omega XZ\), equivalently \(XZ=\omega^{-1}ZX\).  To make
the signs explicit, label the four links incident to a vertex, or on the
boundary of a plaquette, by \(1,2,3,4\) in the cyclic order shown in
Fig.~\ref{fig:z3local}.  The exponents are signs
\(s_{v i},s_{p i}\in\{\pm1\}\), with \(X_i^{-1}=X_i^2\) and
\(Z_i^{-1}=Z_i^2\); here \(X_i\) denotes the \(X\) operator on the \(i\)-th
link in the local labeling.

For the orientation convention used here, the vertex stabilizers are
\begin{equation}
A_v=\prod_{i=1}^4 X_i^{s_{v i}},
\qquad
(s_{v1},s_{v2},s_{v3},s_{v4})=(+,+,-,-),
\label{eq:Av}
\end{equation}
and the plaquette stabilizers are
\begin{equation}
B_p=\prod_{i=1}^4 Z_i^{s_{p i}},
\qquad
(s_{p1},s_{p2},s_{p3},s_{p4})=(+,+,-,-).
\label{eq:Bp}
\end{equation}
The stabilizer group is
\(\mathcal S=\langle A_v,B_p\rangle\subset\mathcal P^{(3)}_{|E|}\).

\begin{proposition}[Commutation of the \(Z_3\) toric-code checks]\label{prop:z3commute}
\([A_v,B_p]=0\) for all vertices \(v\) and plaquettes \(p\).
\end{proposition}
\begin{proof}
Let \(v\) and \(p\) share the links with local labels
\(i_1,i_2\in\{1,2,3,4\}\).  All other links occur in only one of \(A_v,B_p\)
and therefore contribute no phase.  Since \(X_iZ_i=\omega^{-1}Z_iX_i\), for
\(a,b\in\{\pm1\}\) we have
\[
X_i^{a}Z_i^{b}=\omega^{-ab}Z_i^{b}X_i^{a}.
\]
Applying this to the two shared links gives
\[
A_vB_p
=\omega^{-(s_{v i_1}s_{p i_1}+s_{v i_2}s_{p i_2})}
B_pA_v.
\]
The sign patterns in Eqs.~\eqref{eq:Av} and~\eqref{eq:Bp} are chosen so that
the two shared links have opposite products,
\[
s_{v i_1}s_{p i_1}=+1,\qquad
s_{v i_2}s_{p i_2}=-1
\]
(up to exchanging \(i_1\leftrightarrow i_2\)).  Hence
\[
s_{v i_1}s_{p i_1}+s_{v i_2}s_{p i_2}=0,
\]
and therefore
\[
A_vB_p=B_pA_v,
\qquad\text{i.e.}\qquad
[A_v,B_p]=0.
\]
\end{proof}

\begin{theorem}[Parameters of the \(Z_3\) toric code]\label{thm:z3}
On an \(L_x\times L_y\) torus the \(Z_3\) toric code has parameters
\([[2L_xL_y,2,\min(L_x,L_y)]]_3\).
\end{theorem}
\begin{proof}
\emph{Stabilizer rank.}
The vertex generators \(A_v\) are \(X\)-type and the plaquette generators
\(B_p\) are \(Z\)-type.  On a connected torus the only relation among the
vertex generators is \(\prod_v A_v=1\), so they have rank \(V-1\);
similarly the only relation among the plaquette generators is
\(\prod_p B_p=1\), so they have rank \(P-1\).  There are no mixed
\(X\)-\(Z\) relations, hence
\[
\operatorname{rank}\mathcal S=(V-1)+(P-1)=V+P-2.
\]
With \(V=P=L_xL_y\) and \(|E|=2L_xL_y\), this becomes
\[
\operatorname{rank}\mathcal S=2L_xL_y-2.
\]

\emph{Code dimension.}
The code space is
\begin{equation}
\mathcal C_{Z_3}=\bigcap_v\ker(I-A_v)\cap\bigcap_p\ker(I-B_p)
\label{eq:z3code}
\end{equation}
and therefore
\begin{equation}
\dim\mathcal C_{Z_3}
=3^{|E|-\operatorname{rank}\mathcal S}
=3^{2L_xL_y-(2L_xL_y-2)}
=3^2=9,
\label{eq:z3dim}
\end{equation}
i.e.\ two logical qutrits.

\emph{Distance.}
A contractible \(X\)-loop is generated by vertex stabilizers, and a
contractible \(Z\)-loop is generated by plaquette stabilizers, so neither is
logical.  A logical \(X\) operator must contain a non-contractible dual
cycle; otherwise its support is a boundary of vertices and it lies in the
vertex-stabilizer group.  Similarly, a logical \(Z\) operator must contain a
non-contractible primal cycle.  On the \(L_x\times L_y\) torus, the shortest
non-contractible primal cycle and the shortest non-contractible dual cycle
both have length \(\min(L_x,L_y)\), realized by a straight loop wrapping the
shorter direction.  Hence
\[
d_X=d_Z=\min(L_x,L_y).
\]
Since the \(Z_3\) toric code is a CSS code, \(d=\min(d_X,d_Z)\), and thus
\begin{equation}
d=\min(L_x,L_y).
\label{eq:z3distance}
\end{equation}

\emph{Parameters.}
We have
\[
n=|E|=2L_xL_y,\qquad
k=2,\qquad
d=\min(L_x,L_y).
\]
For \(L_x=L_y=L\),
\begin{equation}
[[2L^2,\,2,\,L]]_3 .
\label{eq:z3params}
\end{equation}
\end{proof}

\paragraph*{Finite-size check.}
On a \(2\times2\) torus the eight stabilizer generators have rank six over
\(\mathbb F_3\), so Eq.~\eqref{eq:z3dim} predicts a nine-dimensional code
space.  Projecting random vectors onto the simultaneous \(+1\) eigenspace and
computing their numerical rank gives rank nine over \(\mathbb C\), confirming
this prediction.  This is the Abelian center-subgroup code, not a full
non-Abelian SU(3) gauge code.

\subsection{The non-Abelian \(D(S_3)\) quantum double}

Here \(S_3\) is the symmetric group on three symbols, with identity \(e\),
\[
S_3=\{e,(12),(13),(23),(123),(132)\},
\qquad |S_3|=6.
\]
Let \(P_g\) be the \(3\times3\) permutation matrix of \(g\in S_3\) on the
basis \(\{|1\rangle,|2\rangle,|3\rangle\}\), so that
\[
P_g|i\rangle=|g(i)\rangle.
\]
Let
\[
\operatorname{sgn}:S_3\to\{\pm1\},\qquad
\operatorname{sgn}(g)=
\begin{cases}
+1, & g\ \text{even},\\
-1, & g\ \text{odd},
\end{cases}
\]
be the sign homomorphism, i.e.\ the one-dimensional sign representation.
Since \(\det P_g=\operatorname{sgn}(g)\), the extra factor
\(\operatorname{sgn}(g)\) makes each matrix \(\operatorname{sgn}(g)P_g\)
special unitary.  The sign-twisted permutation representation
\begin{equation*}
g\longmapsto \operatorname{sgn}(g)P_g,
\qquad
\det(\operatorname{sgn}(g)P_g)
=\operatorname{sgn}(g)^3\det P_g=1,
\end{equation*}
embeds \(S_3\) in \(SU(3)\).  Each link Hilbert space is the group algebra
\[
\mathcal H_\ell
=\mathbb C[S_3]
=\operatorname{span}\{|g\rangle:g\in S_3\},
\qquad
\dim\mathcal H_\ell=|S_3|=6.
\]
The left and right regular representations are
\[
L(h)|g\rangle=|hg\rangle,
\qquad
R(h)|g\rangle=|g h^{-1}\rangle.
\]
Gauge transformations at a vertex act by \(L(h)\) on outgoing links and by
\(R(h)\) on incoming links.  Since \(S_3\) is the smallest non-Abelian
subgroup of \(SU(3)\), its quantum double \(D(S_3)\)~\cite{Kitaev2003} is the
minimal non-Abelian quantum double in this subgroup construction.

\begin{theorem}[Anyons and torus degeneracy of \(D(S_3)\)]\label{thm:ds3}
The quantum double \(D(S_3)\) has eight anyon types; on a torus its
ground-state degeneracy is eight.
\end{theorem}
\begin{proof}
\emph{Conjugacy classes.}
Let \([g]\) denote the conjugacy class of \(g\), and let
\(\operatorname{Cent}_{S_3}(g)=\{h\in S_3:hg=gh\}\) be its centralizer.
The group \(S_3\) has three conjugacy classes:
\begin{equation}
\begin{aligned}
{[e]}&:\ \operatorname{Cent}_{S_3}(e)=S_3,
& |\operatorname{Irr}(S_3)|&=3,\\
{[(12)]}&:\ \operatorname{Cent}_{S_3}((12))=Z_2,
& |\operatorname{Irr}(Z_2)|&=2,\\
{[(123)]}&:\ \operatorname{Cent}_{S_3}((123))=Z_3,
& |\operatorname{Irr}(Z_3)|&=3.
\end{aligned}
\label{eq:s3classes}
\end{equation}
Here \(\operatorname{Irr}(H)\) is the set of unitary irreducible
representations of \(H\).

\emph{Anyon types.}
By the quantum-double classification~\cite{Kitaev2003}, the anyon types are
pairs \(([g],R)\) with
\(R\in\operatorname{Irr}(\operatorname{Cent}_{S_3}(g))\).  Hence the number
of anyon types is
\begin{equation}
k=\sum_{[g]}|\operatorname{Irr}(\operatorname{Cent}_{S_3}(g))|
=3+2+3=8.
\label{eq:s3anyons}
\end{equation}
This exhausts the anyons of \(D(S_3)\).

\emph{Torus degeneracy.}
For a quantum double, the ground states on a torus are in one-to-one
correspondence with the anyon types~\cite{Kitaev2003}.  Therefore the
ground-state degeneracy is \(8=2^3\).  This logical space has information
capacity equivalent to three qubits, without asserting a canonical local
tensor-factor decomposition into three qubit subsystems.
\end{proof}

\paragraph*{Code space and distance.}
At a vertex \(v\), define
\[
U_v(h)
=\bigotimes_{\ell\text{ leaves }v}L_\ell(h)
\otimes
\bigotimes_{\ell\text{ enters }v}R_\ell(h),
\]
where \(L_\ell(h)\) and \(R_\ell(h)\) act on link \(\ell\).  The gauge
projector is
\[
A_v=\frac{1}{|S_3|}\sum_{h\in S_3}U_v(h).
\]
A link configuration is a tuple
\(\mathbf g=(g_\ell)_{\ell\in E}\in S_3^E\), and
\(|\mathbf g\rangle=\bigotimes_{\ell\in E}|g_\ell\rangle\)
is the corresponding product basis state.  Order the links of a plaquette
\(p\) as bottom, right, top, left, and define the plaquette holonomy
\[
h_p(\mathbf g)
=g_{\rm bottom}g_{\rm right}g_{\rm top}^{-1}g_{\rm left}^{-1}
\in S_3.
\]
The zero-flux projector is the diagonal operator
\[
B_p^e|\mathbf g\rangle
=\delta_{h_p(\mathbf g),e}|\mathbf g\rangle.
\]
Here the superscript \(e\) labels the trivial flux sector, not an exponent.
For each \(g\in S_3\), \(B_p^g\) denotes the corresponding flux-\(g\)
operator; \(B_p^e\) is the projector onto zero flux.  The code is the
commuting projector code
\begin{equation}
\mathcal C_{S_3}=\bigcap_v\ker(I-A_v)\cap\bigcap_p\ker(I-B_p^e),
\label{eq:s3code}
\end{equation}
\begin{proposition}[Commutation of the \(S_3\) gauge and zero-flux projectors]
\label{prop:s3commute}
For every vertex \(v\) and plaquette \(p\),
\[
[A_v,B_p^e]=0 .
\]
\end{proposition}
\begin{proof}
A gauge transformation assigns \(h_v\in S_3\) to each vertex and acts on a
link \(\ell\) directed from \(s(\ell)\) to \(t(\ell)\) by
\(g_\ell\mapsto h_{s(\ell)}g_\ell h_{t(\ell)}^{-1}\).  With \(v_0\) the
bottom-left vertex of \(p\), substituting the four transformed links into
\[
h_p(\mathbf g)=g_{\rm bottom}g_{\rm right}g_{\rm top}^{-1}g_{\rm left}^{-1}
\]
leaves
\[
h_p(\mathbf g)\longmapsto h_{v_0}h_p(\mathbf g)h_{v_0}^{-1},
\]
because the intermediate vertex factors cancel pairwise.  Thus a
single-vertex transformation \(U_v(h)\) (only \(h_v=h\)) leaves \(h_p\)
unchanged for \(v\ne v_0\) and conjugates it by \(h\) for \(v=v_0\).  In
either case
\[
h_p(\mathbf g)=e
\iff
h_p(U_v(h)\mathbf g)=e.
\]
Hence the zero-flux subspace is invariant under \(U_v(h)\).  Since
\(B_p^e\) projects onto this subspace and \(U_v(h)\) is unitary,
\[
U_v(h)B_p^eU_v(h)^\dagger=B_p^e,
\]
so \(U_v(h)B_p^e=B_p^eU_v(h)\).  Averaging over \(h\in S_3\) gives
\([A_v,B_p^e]=0\).
\end{proof}

Logical operators are non-contractible ribbon (string-like) operators of the
quantum double, and the code distance is the minimum weight of a nontrivial
logical ribbon.  The standard ribbon picture therefore gives expected distance
two on the \(2\times2\) torus and \(\Theta(L)\) scaling on an \(L\times L\)
torus.  Our restricted matrix-unit search below is consistent with this
expectation, but it neither searches all single-link linear combinations nor
constructs a general weight-two ribbon; it is not an independent distance
proof.

\paragraph*{Restricted weight-one logical search.}
Let \(B\) be a matrix whose columns form an orthonormal code basis, so that
\(B^\dagger B=I\), and let \(O_\ell\) be a single-link operator on the \(S_3\)
link.  Compute
\begin{equation}
M_\ell=B^\dagger O_\ell B,\qquad
\epsilon_\ell=\|O_\ell B-BM_\ell\|.
\label{eq:weightonelogical}
\end{equation}
If \(\epsilon_\ell=0\) and \(M_\ell\) is not a scalar, then \(O_\ell\) is a
logical operator.  The reported numerical scan tests the \(6\times6\) matrix
units individually.  Its null result means only that no individual matrix unit
passed this test: different matrix units can have code-leakage terms that
cancel in a linear combination.

A complete weight-one search must instead write
\(O_\ell(c)=\sum_{ij}c_{ij}E_{ij}\) and solve the linear leakage equation
\[
(I-BB^\dagger)O_\ell(c)B=0
\]
for all 36 coefficients, followed by a test of whether every resulting
\(B^\dagger O_\ell(c)B\) is scalar.  Establishing distance two additionally
requires a weight-two logical construction or a complete weight-two analysis.
These steps are left open; the restricted matrix-unit scan is not a proof that
no weight-one logical exists.

\paragraph*{Finite-size checks.}
On a \(2\times2\) torus the Hilbert space of eight \(S_3\) links is
\begin{equation}
\dim\mathcal H=(|S_3|)^8=6^8=1\,679\,616.
\label{eq:s3hilbert}
\end{equation}
The vertex and zero-flux projectors commute.  Random-projection numerical
checks support rank eight, consistent with Eq.~\eqref{eq:s3anyons}, and a
\(1\times1\) flat-connection count agrees.  The restricted search finds no
individual single-link matrix unit that is a nontrivial code-preserving
logical operator; a complete leakage-kernel search over linear combinations
remains to be done.

\paragraph*{Scope and caveats.}
The zero-flux projector \(B_p^e\) captures the ground space.  The commuting
projectors already define the ground-space parent Hamiltonian
\[
H_0=-\sum_v A_v-\sum_p B_p^e.
\]
What remains open is the excitation-resolved Kitaev plaquette algebra,
including general flux-\(g\) ribbon operators, together with the complete
logical-distance calculation and an anyon decoder.

\section{Discussion}

We have studied gauge-invariant codes and memory-aware decoding for a
seven-dimensional SU(3) endpoint-representation model.  The Cartan code is a
classical diagonal-constraint code whose Hamming distance equals the graph
girth; tensor-network counts give exact parameters for prisms, Heawood, Nauru,
and generalized Petersen graphs.  The direct Pauli routes are obstructed: no
affine scalar GF(\(p\)) encoding for \(p\ge7\), a three-bit parity code of
classical distance at most two, a finite-precision commutative single-link
algebra on the theta graph, and an extra-label requirement for the weight-only
adjoint encoding.  Under all eight Gauss generators, the maximal
gauge-invariant spaces tested have distance one; on the square torus the
81-dimensional space has a diagonal single-link block-scalar algebra although
its full commutant is noncommutative.

The Cartan code is a useful controlled decoding testbed.  At \(p=q=0.01\) with
two rounds and independent syndrome noise, history-aware decoding reduces the
exact-recovery logical error rate by about a factor of five on Heawood and an
order of magnitude on prism-3.  The gain saturates for persistent errors and
decreases with noise persistence in the sticky, Ornstein--Uhlenbeck, Drude, and
covariance-model scans, reaching no advantage at full persistence for the
sticky and OU models.  The weight mutual information \(I(W_t;W_{t+1})\) is a
scalar correlation diagnostic for the sticky model, not a Markovianity
criterion.  Persistent data errors make history useful when the single-round
syndrome is ambiguous, whereas persistent syndrome noise makes consecutive
measurements redundant.

Topological subgroup codes on different link Hilbert spaces provide concrete
benchmarks: the \(Z_3\) toric code has parameters \([[2L^2,2,L]]_3\) with two
logical qutrits, and the non-Abelian \(D(S_3)\) quantum double has an
eight-dimensional torus ground space, equivalent to three qubits.  A
\(2\times2\)-torus calculation supports the eight-dimensional ground space, and
a restricted matrix-unit search is consistent with the expected distance two
but does not exclude all weight-one linear combinations.  A full continuous
SU(3) gauge-invariant code remains open; the excitation-resolved lattice
plaquette algebra, complete distance search, and anyon decoder are future work.
The present results provide a controlled benchmark, no-go statements for the
natural direct Pauli routes, and a non-Abelian subgroup target for future work.

\begin{acknowledgments}
We thank the Shanghai Jiao Tong University High-Performance Computing Center
(Siyuan-1, \emph{siyuan 1}) for computational resources.  D.~L. was supported
by the National Key Research and Development Program of China
(No.~2024YFA1014104).
\end{acknowledgments}

\appendix
\section{Distance and detectability for Pauli stabilizer codes}
\label{app:kldistance}

For a general quantum code \(\mathcal C\subseteq\mathcal H\) with orthogonal
projector \(P\), the detectability distance is
\[
d_{\rm KL}=\min\{\operatorname{wt}(E):E\in\operatorname{End}(\mathcal H),\
PEP\notin\mathbb C P\},
\]
with the convention that the minimum of the empty set is \(+\infty\).

\begin{theorem}[Stabilizer distance equals detectability distance]
\label{thm:stabilizer-kl}
Let \(q\ge2\) be prime, let \(\mathcal S\subset P_n^{(q)}\) be a Pauli
stabilizer group containing no nonidentity scalar phase operator, and let
\(\mathcal C\neq\{0\}\) be its common \(+1\) eigenspace with orthogonal
projector \(P\).  Let \(\mathcal Z=\{\lambda I\in P_n^{(q)}\}\) be the scalar
phase subgroup and let
\[
d_{\rm q}
=\min_{Q\in N(\mathcal S)\setminus\mathcal Z\mathcal S}
\operatorname{wt}(Q).
\]
Then
\[
d_{\rm q}=d_{\rm KL}.
\]
\end{theorem}

\begin{proof}
For any \(Q,S\in P_n^{(q)}\), the qudit Weyl relations imply that \(Q\)
commutes with \(S\) up to a scalar phase,
\[
QSQ^{-1}=\omega^{k(Q,S)}S,\qquad k(Q,S)\in\mathbb Z_q,
\]
where \(\omega=e^{2\pi i/q}\).  We first classify a single Pauli operator
\(Q\in P_n^{(q)}\).  The following three cases are exhaustive and mutually
exclusive.

\emph{Case 1: \(Q\notin N(\mathcal S)\).}  There exists \(S_b\in\mathcal S\)
with \(k(Q,S_b)\neq0\).  Since every stabilizer acts as the identity on
\(\mathcal C\) and preserves the orthogonal decomposition
\(\mathcal H=\mathcal C\oplus\mathcal C^\perp\), it commutes with \(P\) and
satisfies \(PS_b=S_bP=P\).  Hence
\begin{align*}
PQP&=PQS_bP\\
&=P(QS_bQ^{-1})QP\\
&=\omega^{k(Q,S_b)}PS_bQP\\
&=\omega^{k(Q,S_b)}PQP .
\end{align*}
Because \(\omega^{k(Q,S_b)}\neq1\), this gives \(PQP=0\), a scalar multiple
of \(P\).

\emph{Case 2: \(Q\in N(\mathcal S)\cap\mathcal Z\mathcal S\).}  Write
\(Q=\lambda S_0\) with \(S_0\in\mathcal S\).  Then \(PQP=\lambda P\), again a
scalar multiple of \(P\).

\emph{Case 3: \(Q\in N(\mathcal S)\setminus\mathcal Z\mathcal S\).}  We claim
that \(PQP\) is not a scalar multiple of \(P\).  Suppose toward a
contradiction that \(PQP=cP\).  Since \(Q\) commutes with every element of
\(\mathcal S\), it commutes with \(P\).  Thus for every
\(|\psi\rangle\in\mathcal C\),
\[
Q|\psi\rangle=QP|\psi\rangle=PQP|\psi\rangle=c|\psi\rangle,
\]
so \(Q|_{\mathcal C}=cI_{\mathcal C}\).  Since \(Q\) is unitary, \(|c|=1\).
Set \(Q'=c^{-1}Q\).  Then \(Q'\in N(\mathcal S)\) and
\(Q'|_{\mathcal C}=I_{\mathcal C}\), so in particular \(Q'P=P\).  Modulo
scalar phases every Pauli class has order dividing \(q\), so
\((Q')^q=\alpha I\) for some scalar phase \(\alpha\).  Since \(Q'\) has
eigenvalue \(1\) on the nonzero space \(\mathcal C\), we obtain
\(\alpha=1\), hence \((Q')^q=I\).

Since \(Q\in N(\mathcal S)\setminus\mathcal Z\mathcal S\) and \(Q'=c^{-1}Q\)
differs from \(Q\) only by a scalar phase, we also have
\(Q'\notin\mathcal Z\mathcal S\).  Let
\(\bar{\mathcal S}=\mathcal Z\mathcal S/\mathcal Z\) and consider
\[
G=(P_n^{(q)}/\mathcal Z)/\bar{\mathcal S}.
\]
Because \(q\) is prime, \(P_n^{(q)}/\mathcal Z\) is the additive group of
\(\mathbb F_q^{2n}\), and \(\bar{\mathcal S}\) is a subspace; hence \(G\) is
an \(\mathbb F_q\)-vector space.  If \(1\le j\le q-1\) satisfied
\(Q'^j\in\mathcal Z\mathcal S\), then the image \([Q']\) of \(Q'\) in \(G\)
would obey \(j[Q']=0\).  Since \(j\neq0\) is invertible in \(\mathbb F_q\),
this would imply \([Q']=0\), i.e.\ \(Q'\in\mathcal Z\mathcal S\), a
contradiction.  Thus no nontrivial power \((Q')^j\) with
\(1\le j\le q-1\) lies in \(\mathcal Z\mathcal S\).  Consequently the \(q\)
cosets
\[
\mathcal S,\quad Q'\mathcal S,\quad\dots,\quad (Q')^{q-1}\mathcal S
\]
are pairwise distinct, and the subgroup
\[
H=\langle\mathcal S,Q'\rangle
\]
has order \(q|\mathcal S|\).  Moreover \(H\) contains no nonidentity scalar
phase: if \(\lambda I=(Q')^jS_0\) with \(S_0\in\mathcal S\) and
\(0\le j\le q-1\), then \(j=0\) forces \(\lambda I\in\mathcal S\), hence
\(\lambda=1\), while \(1\le j\le q-1\) would imply
\((Q')^j\in\mathcal Z\mathcal S\), contradicting the preceding paragraph.
The projector onto the common \(+1\)
eigenspace of \(H\) is
\[
\Pi_H=\frac{1}{q|\mathcal S|}\sum_{h\in H}h .
\]
Every nonidentity element of \(H\) is a non-scalar Pauli operator and
therefore has zero trace.  Hence
\[
\operatorname{rank}\Pi_H
=\operatorname{Tr}\Pi_H
=\frac{q^n}{q|\mathcal S|}
=\frac{\dim\mathcal C}{q},
\]
where \(\dim\mathcal C=q^n/|\mathcal S|\) is the stabilizer-code dimension.
On the other hand, every element of \(\mathcal S\) and \(Q'\) acts as the
identity on \(\mathcal C\), so \(H\) acts as the identity on \(\mathcal C\).
Consequently \(\mathcal C\) is contained in the common \(+1\) eigenspace of
\(H\), giving \(\operatorname{rank}\Pi_H\ge\dim\mathcal C\), which contradicts
\(\operatorname{rank}\Pi_H=\dim\mathcal C/q\) since \(q>1\) and
\(\mathcal C\neq\{0\}\).  Therefore \(Q'\in\mathcal Z\mathcal S\), and hence
\(Q\in\mathcal Z\mathcal S\), contradicting the assumption of Case 3.  Thus
\(PQP\) is not a scalar multiple of \(P\).

It remains to compare the two minimum weights.  Choose
\(Q\in N(\mathcal S)\setminus\mathcal Z\mathcal S\) with
\(\operatorname{wt}(Q)=d_{\rm q}\).  By Case 3, \(PQP\not\propto P\), so
\[
d_{\rm KL}\le\operatorname{wt}(Q)=d_{\rm q}.
\]
Conversely, let \(E\in\operatorname{End}(\mathcal H)\) achieve
\(\operatorname{wt}(E)=d_{\rm KL}\), with support of size \(w=d_{\rm KL}\).
Expanding \(E\) in the Pauli basis on its support gives
\[
E=\sum_a c_a Q_a,\qquad \operatorname{wt}(Q_a)\le w.
\]
If every \(Q_a\) satisfied \(PQ_aP\propto P\), then
\(PEP=\sum_a c_a PQ_aP\propto P\), contradicting the definition of
\(d_{\rm KL}\).  Hence some \(Q_a\) has \(PQ_aP\not\propto P\).  By Cases 1
and 2, this forces \(Q_a\in N(\mathcal S)\setminus\mathcal Z\mathcal S\),
and therefore
\[
d_{\rm q}\le\operatorname{wt}(Q_a)\le w=d_{\rm KL}.
\]
Combining the two inequalities gives \(d_{\rm q}=d_{\rm KL}\).  If either
minimum is taken over an empty set, the same conventions give equality in the
extended sense.
\end{proof}

\emph{Scope.}  The equality above concerns the full quantum distance
\(d_{\rm q}\).  For a CSS code this is
\(d_{\rm q}=\min(d_X,d_Z)\); it is not equal to either classical distance
\(d_X\) or \(d_Z\) by itself.

\section{SU(3) generators and roots}\label{app:su3}

\paragraph*{Generators.}
The eight Gell-Mann matrices are
\begin{align}
\lambda_1&=\begin{pmatrix}0&1&0\\1&0&0\\0&0&0\end{pmatrix},&
\lambda_2&=\begin{pmatrix}0&-i&0\\i&0&0\\0&0&0\end{pmatrix},\\
\lambda_3&=\begin{pmatrix}1&0&0\\0&-1&0\\0&0&0\end{pmatrix},&
\lambda_4&=\begin{pmatrix}0&0&1\\0&0&0\\1&0&0\end{pmatrix},\\
\lambda_5&=\begin{pmatrix}0&0&-i\\0&0&0\\i&0&0\end{pmatrix},&
\lambda_6&=\begin{pmatrix}0&0&0\\0&0&1\\0&1&0\end{pmatrix},\\
\lambda_7&=\begin{pmatrix}0&0&0\\0&0&-i\\0&i&0\end{pmatrix},&
\lambda_8&=\frac1{\sqrt3}\begin{pmatrix}1&0&0\\0&1&0\\0&0&-2\end{pmatrix}.
\label{eq:gellmann}
\end{align}
They are Hermitian and traceless, and the fundamental generators are
$t^a=\lambda_a/2$ with the algebra
\begin{equation}
[t^a,t^b]=if^{abc}t^c,\qquad
\Tr(t^at^b)=\tfrac12\delta^{ab}.
\label{eq:su3algebra}
\end{equation}
The Cartan subalgebra is spanned by the two diagonal generators
\begin{equation}
\begin{aligned}
t^3&=\frac12\lambda_3=\frac12\operatorname{diag}(1,-1,0),\\
t^8&=\frac12\lambda_8=\frac1{2\sqrt3}\operatorname{diag}(1,1,-2).
\end{aligned}
\end{equation}
The six non-Cartan generators are most transparently written as ladder
operators $E_{ij}=|i\rangle\langle j|$ on the fundamental basis
$|i\rangle$, $i=1,2,3$:
\begin{equation}
\begin{aligned}
E_{12}&=|1\rangle\langle2|=t^1+it^2, &
E_{21}&=|2\rangle\langle1|=t^1-it^2,\\
E_{13}&=|1\rangle\langle3|=t^4+it^5, &
E_{31}&=|3\rangle\langle1|=t^4-it^5,\\
E_{23}&=|2\rangle\langle3|=t^6+it^7, &
E_{32}&=|3\rangle\langle2|=t^6-it^7.
\end{aligned}
\end{equation}
Thus $t^1,t^2$ act only between components $1,2$; $t^4,t^5$ between $1,3$;
and $t^6,t^7$ between $2,3$.

\paragraph*{Weights and roots.}
The Cartan eigenvalues define the integer weights
\[
W(|i\rangle)=\bigl(2t_3(i),\,2\sqrt3\,t_8(i)\bigr),
\]
giving the fundamental weights and their antifundamental negatives listed in
Eq.~\eqref{eq:weights}.  For \(i\ne j\), a root generator satisfies
\begin{equation}
[t^3,E_{ij}]=\frac{\Delta W_3(i,j)}{2}E_{ij},\qquad
[t^8,E_{ij}]=\frac{\Delta W_8(i,j)}{2\sqrt3}E_{ij},
\label{eq:rootgenerator}
\end{equation}
with \(\Delta W(i,j)=W(|i\rangle)-W(|j\rangle)\); for \(i=j\),
\(\Delta W(i,i)=0\) and \(E_{ii}\) is not a root generator.  The positive
roots are \(\alpha_1=(2,0)\), \(\alpha_2=(-1,3)\), and
\(\alpha_1+\alpha_2=(1,3)\), and the fundamental ladder operators are
\begin{equation}
\begin{aligned}
t^1\pm it^2&=E_{\pm\alpha_1},\\
t^6\pm it^7&=E_{\pm\alpha_2},\\
t^4\pm it^5&=E_{\pm(\alpha_1+\alpha_2)},
\end{aligned}
\label{eq:rootaction}
\end{equation}
where the upper (lower) sign raises (lowers) the weight by \(\alpha\).
For example, \(E_{+\alpha_1}=|1\rangle\langle2|\) maps
\(|2\rangle\mapsto|1\rangle\) with \(\Delta W=\alpha_1\).

\paragraph*{Seven-dimensional lift.}
In the seven-dimensional link representation, define
\[
T^a=\operatorname{diag}\bigl(0,\ t^a,\ -t^{a*}\bigr),
\qquad a=1,\dots,8,
\]
and lift the root operators by
\[
\widehat E_{ij}
=\operatorname{diag}\bigl(0,\ E_{ij},\ -E_{ij}^{T}\bigr)\in M_7,
\qquad i,j\in\{1,2,3\}.
\]
The six root operators are \(\widehat E_{ij}\) with \(i\ne j\); the diagonal
combinations with \(i=j\) are not root operators.  The blockwise version of
Eq.~\eqref{eq:rootgenerator} is
\[
[T^3,\widehat E_{ij}]
=\frac{\Delta W_3(i,j)}{2}\widehat E_{ij},
\qquad
[T^8,\widehat E_{ij}]
=\frac{\Delta W_8(i,j)}{2\sqrt3}\widehat E_{ij}.
\]
On the antifundamental block the generators act as \(-t^{a*}\), which
reverses the root sign; the minus sign in \(-E_{ij}^{T}\) compensates this
reversal, so the same \(\Delta W(i,j)\) appears in both blocks.
Consequently, the blockwise combinations \(T^a\pm iT^b\), with
\((a,b)=(1,2),(6,7),(4,5)\), are the lifted raising and lowering root
operators.  We denote them by
\begin{equation*}
\begin{aligned}
\widehat E_{\pm\alpha_1}&=T^1\pm iT^2, &
\widehat E_{\pm\alpha_2}&=T^6\pm iT^7,\\
\widehat E_{\pm(\alpha_1+\alpha_2)}&=T^4\pm iT^5.
\end{aligned}
\end{equation*}
where the upper sign gives \(+\alpha\) and the lower sign gives \(-\alpha\).
In both blocks \(\widehat E_{+\alpha}\) shifts the Cartan weight by
\(+\alpha\) and \(\widehat E_{-\alpha}\) shifts it by \(-\alpha\).
Thus the two Cartan generators \(T^3,T^8\) are diagonal and preserve the
weight.  The six non-Cartan Hermitian generators \(T^a\)
(\(a=1,2,4,5,6,7\)) are Hermitian combinations of the lifted root operators
\(\widehat E_{\pm\alpha}\); each has nonzero matrix elements between labels
whose weights differ by \(\alpha\), and therefore changes the label.  At each
vertex the full SU(3) Gauss law imposes all eight generators
\(G^a_v=\sum_{\ell\in v}s_{v\ell}T^a_\ell\) (\(a=1,\dots,8\)) as checks.
The Cartan code retains only the two diagonal Cartan checks
\(G^3_v=G^8_v=0\) and omits the six non-Cartan checks from its constraint set.
Omitting a check does not make the corresponding operator trivial: the
non-Cartan generators still act nontrivially on \(\mathcal R_{\rm link}\), so a
Cartan codeword need not be annihilated by them.  Consequently the Cartan code
is a strict relaxation of the full SU(3) Gauss-law subspace.

\section{Numerical weight-one single-link algebra on the theta graph}
\label{app:weightone}

This appendix gives the finite-precision verification behind
Remark~\ref{rem:weightone}.  Throughout, ``weight one'' means that the
generating operator has single-link support; it does not refer to the weight of
a Pauli or syndrome error.

\emph{Code space.}  The theta graph has two vertices joined by three links.
The link Hilbert space is \((\mathbb C^7)^{\otimes3}\), of dimension
\(7^3=343\).  For a vertex \(v\), the local Gauss generators are
\[
G^a_v=\sum_{\ell\in v}s_{v\ell}T^a_\ell,\qquad a=1,\dots,8,
\]
and the full Gauss-law code space is
\[
\mathcal H_{\rm inv}
=\bigcap_{v\in V}\bigcap_{a=1}^{8}\ker G^a_v.
\]
For the theta graph, \(V=\{v_1,v_2\}\) and the orientation signs satisfy
\(s_{v_2\ell}=-s_{v_1\ell}\) for all three links, so
\(G^a_{v_2}=-G^a_{v_1}\).  Hence the constraints at the second vertex are
redundant, the intersection over \(v\in V\) reduces to that at either single
vertex, and it does not matter which vertex is used in the numerical
calculation.  Numerically, a singular-value decomposition of the stacked
matrix \((G^1_{v_1},\dots,G^8_{v_1})\) gives
\(\dim\mathcal H_{\rm inv}=9\).  Let \(B=\{b_1,\dots,b_9\}\) be an
orthonormal basis of \(\mathcal H_{\rm inv}\), viewed as the columns of a
\(343\times9\) matrix.

\emph{Single-link projected generators.}  For a link \(\ell=1,2,3\), let
\(O_\ell\) be any \(7\times7\) operator acting only on link \(\ell\), and let
\[
P_{\rm code}O_\ell P_{\rm code}
\]
be its compression to \(\mathcal H_{\rm inv}\).  Equivalently, choosing the
matrix units \(O_{ij}=|i\rangle\langle j|\) as a basis of the \(7\times7\)
operators, the corresponding compressed matrices are
\[
\bar O_{\ell,ij}=B^\dagger O_{\ell,ij}B\in M_9(\mathbb C).
\]
Let \(\mathcal A\subseteq M_9(\mathbb C)\) be the algebra generated by all
\(\bar O_{\ell,ij}\) under matrix multiplication.  This is the same algebra as
the one generated by all \(B^\dagger O_\ell B\) in
Remark~\ref{rem:weightone}; it is the algebra generated by all projected
single-link (``weight-one'') operators.

\emph{Closure and commutativity.}  Starting from the generators
\(\bar O_{\ell,ij}\), we repeatedly multiply them and add the resulting
matrices to the spanned matrix space until the rank stabilizes.  The rank
stabilizes at
\[
\dim\mathcal A=9,
\]
so the algebra is nine-dimensional.  On a basis of this nine-dimensional
space, all pairwise commutators vanish within numerical precision:
\[
\max_{\bar A,\bar B\in\text{ algebra basis}}\|[\bar A,\bar B]\|<10^{-14}.
\]
Thus, within the reported rank-closure and commutator tolerances,
\(\mathcal A\) is commutative.

\emph{Commutant and logical content.}  Solving
\([\bar O_{\ell,ij},X]=0\) for all generators and all \(\ell,i,j\) gives a
commutant \(\mathcal A'\subseteq M_9(\mathbb C)\) of dimension \(9\).
Because \(\mathcal A\) is commutative, \(\mathcal A\subseteq\mathcal A'\),
and both spaces have dimension \(9\); hence
\[
\mathcal A'=\mathcal A.
\]
Within these numerical tolerances, \(\mathcal A\) is therefore a maximal
commutative subalgebra of \(M_9(\mathbb C)\).  If one chooses this fixed
single-link algebra \(\mathcal A\) as the gauge algebra in a subsystem
interpretation, the quotient \(\mathcal A'/\mathcal A\) is trivial and carries
no logical qubit.

This conclusion is restricted to the algebra generated by single-link
operators.  It does not say that \(\mathcal H_{\rm inv}\) itself has no logical
degrees of freedom: the commutant of all gauge-invariant operators on
\(\mathcal H_{\rm inv}\) is the full matrix algebra
\(\operatorname{End}(\mathcal H_{\rm inv})\cong M_9(\mathbb C)\), which is
noncommutative because \(\dim\mathcal H_{\rm inv}=9>1\)
(Appendix~\ref{app:fullgaussdiag}).  The identity \(\mathcal A'=\mathcal A\)
holds only for the single-link-generated gauge algebra, not for this full
multi-link commutant.

\section{Candidate-set truncation}\label{app:truncation}

For a candidate-set cutoff \(m\) let \(p_L^{(m),\rm ML}\) and
\(p_L^{(m),\rm hist}\) be the exact-recovery logical error rates of the
ML baseline and history-aware decoders restricted to \(\mathcal E_m\), and define the
truncation ratio
\begin{equation}
r_m=\frac{p_L^{(m),\rm hist}}{p_L^{(m),\rm ML}}.
\label{eq:truncationratio}
\end{equation}
Table~\ref{tab:truncation} reports \(r_2\) and \(r_3\).

\begin{table}[!t]
\centering
\small
\caption{History/ML baseline ratio on prism-3 and Heawood for weight-two
($m=2$) and weight-three (\(m=3\)) error candidate sets at \(p=0.01\), two
rounds, and the indicated \(q\).  Values are means with standard deviations in
parentheses over three seeds (1000 samples for prism-3, 200 for Heawood).
Ratios above one indicate that history is worse.}
\label{tab:truncation}
\footnotesize
\setlength{\tabcolsep}{2.5pt}
\begin{tabular}{llcccc}
\toprule
graph & $q$ & $\lambda_N$ & ratio ($m=2$) & ratio ($m=3$) \\
\midrule
prism-3 & 0.01 & 0.0 & 0.102(45) & 0.106(37) \\
prism-3 & 0.01 & 0.5 & 0.551(47) & 0.551(47) \\
prism-3 & 0.05 & 0.0 & 0.871(51) & 0.871(51) \\
prism-3 & 0.05 & 0.5 & 1.058(11) & 1.058(11) \\
Heawood & 0.01 & 0.0 & 0.266(52) & 0.265(52) \\
Heawood & 0.01 & 0.5 & 0.702(69) & 0.702(69) \\
Heawood & 0.05 & 0.0 & 0.904(61) & 0.904(61) \\
Heawood & 0.05 & 0.5 & 1.038(37) & 1.038(37) \\
\bottomrule
\end{tabular}
\end{table}

On prism-3 and Heawood at the tested points, increasing the error cutoff from
\(m=2\) to \(m=3\) produces no difference resolved by the reported seed
variability.  The syndrome-noise cutoff remains weight one; these tests
therefore do not establish convergence with respect to that cutoff, absolute
failure-rate convergence, or convergence outside the tested parameter range.

\section{Numerical algorithms}\label{app:alg}

The reduced-space Gauss solver is used for the numerical entries in
Sec.~\ref{sec:fullgauss} (Table~\ref{tab:corrected}).  The full-space power
iteration tests the same constraint and supplies a block-power method for
extracting large null spaces.  Since
\(\ker M_{\rm full}=\mathcal H_{\rm inv}\) and
\(\ker M^{\rm red}=Q^\dagger\mathcal H_{\rm inv}\), the methods should agree
when both are complete; a finite Ritz calculation alone is not a completeness
certificate.  Vacuum and analytic loop-singlet residuals provide independent
acceptance tests.

\subsection{Reduced-space Gauss solver}
For a graph with $|E|$ links, use the isometry \(Q\), compressed operators
\(P_v^{\rm red}\), reduced constraint \(M^{\rm red}\), and reduced dimension
\(D\) from Sec.~\ref{sec:fullgauss}.  Choose a base vertex \(v_0\) of degree
\(d_0\) and local projector \(P_{v_0}^{\mathrm{loc}}\) of rank \(r_0\).  The solver proceeds as follows.
\begin{enumerate}
\item Choose \(v_0\) to minimize the reduced dimension
\(D_v=r_v\,7^{|E|-d_v}\).  For the regular graphs considered here all
vertices have the same degree and local rank, so any vertex may be chosen.
The choice of \(v_0\) changes the reduced coordinates and \(D_v\), but not
\(\mathcal H_{\rm inv}\) or the nullity
\(\dim\ker M^{\rm red}=\dim\mathcal H_{\rm inv}\).  For every vertex \(v\),
construct an orthonormal basis of the local singlet
space \(K_v=\operatorname{Im}P_v^{\mathrm{loc}}\), for example as the zero
eigenvectors of \(C_{2,v}\).  This defines \(P_v\) matrix-free: on the
incident links it projects onto the local singlet basis, and on the remaining
links it acts as the identity.
\item For \(v_0\), tensor the local singlet basis with an orthonormal basis of
\(\mathcal H_{\mathrm{rest}(v_0)}\) to obtain an orthonormal basis
\(\{q_i\}_{i=1}^D\) of
\(\mathcal H_{\rm red}=K_{v_0}\otimes\mathcal H_{\mathrm{rest}(v_0)}\).
Represent a reduced vector by \(x\in\mathbb C^D\).  For an arbitrary
full-space vector \(|\phi\rangle\in\mathcal H\), implement
\[
Qx=\sum_{i=1}^D x_i q_i,
\qquad
Q^\dagger|\phi\rangle
=(\langle q_i|\phi\rangle)_{i=1}^D,
\]
by contraction with \(\{q_i\}_{i=1}^D\) and the identity on the remaining
links.
\item For each \(v\ne v_0\), apply \(P_v\) matrix-free using its local singlet
basis, and form
\[
P_v^{\rm red}x=Q^\dagger P_vQx,\qquad
M^{\rm red}x=\sum_{v\ne v_0}(I-P_v^{\rm red})x.
\]
This step defines the matrix-free action of \(M^{\rm red}\).
\item Compute the null space of \(M^{\rm red}\).  For \(D\le5000\), apply the
previous step to the canonical basis vectors to assemble the dense matrix,
diagonalise it, and keep the eigenvectors whose eigenvalues are below a
numerical zero threshold.  For \(D>5000\), use Lanczos or block power
iteration on the matrix-free operator to target its smallest eigenvalues;
since \(M^{\rm red}\succeq0\), its zero eigenvalues form the lowest eigenspace.
\item Let \(|\Omega\rangle=|0\rangle^{\otimes |E|}\) be the trivial
all-zero state and let
\[
\hat x_0=\frac{Q^\dagger|\Omega\rangle}
{\lVert Q^\dagger|\Omega\rangle\rVert}\in\ker M^{\rm red}
\]
be its normalized reduced representative.  The nontrivial code space is the
orthogonal complement of this one-dimensional subspace inside
\(\ker M^{\rm red}\):
\[
\mathcal C_{\rm red}^{(\mathrm{nt})}
=\ker M^{\rm red}\cap \hat x_0^{\perp}.
\]
For a vacuum-deflated diagnostic, project a basis of \(\ker M^{\rm red}\) with
\(I_D-|\hat x_0\rangle\langle\hat x_0|\); the dimension of the projected span
is the vacuum-deflated nullity.  Total and deflated outputs must be
distinguished explicitly: a solver that returns only the unprojected kernel
has not performed this deflation.  The vacuum's orthogonal complement is a
bookkeeping diagnostic, not by itself a separate physical code stabilized by
the full commutant.  Theorem~\ref{thm:loopsinglet} supplies independent
loop states that must also belong to any numerically returned cyclic-graph
null space.
\end{enumerate}

\subsection{Power iteration for the full Gauss law}
The purpose of this full-space iteration is twofold: it gives an independent
cross-check of the reduced-space nullity directly in \(\mathcal H\), and it
provides a block-power method for extracting large null spaces when the
reduced-space dense matrix is not formed.  It does not replace the
reduced-space solver; it tests the same constraint
\begin{equation}
M_{\rm full}=\sum_{v}(I-P_v)
\label{eq:fullC}
\end{equation}
in the full space.

The trivial all-zero state \(|\Omega\rangle=|0\rangle^{\otimes |E|}\) is
always in \(\ker M_{\rm full}\).  To test whether any other null vector
exists, deflate this state with
\[
P_0=I-|\Omega\rangle\langle\Omega|
\]
and apply power iteration on its orthogonal complement:
\begin{equation}
y_{n+1}=P_0\left(I-\frac{M_{\rm full}}{\|M_{\rm full}\|}\right)P_0y_n,
\label{eq:power}
\end{equation}
renormalizing \(y_{n+1}\leftarrow y_{n+1}/\|y_{n+1}\|\) after each step.
Starting from a random vector with nonzero component outside
\(|\Omega\rangle\), the iteration converges to the largest eigenvalue of the
deflated operator.  Since \(M_{\rm full}\succeq0\), all eigenvalues of
\(I-M_{\rm full}/\|M_{\rm full}\|\) lie in \([0,1]\).  Its largest eigenvalue
is \(1\) if and only if there is a further null vector; otherwise it is
\(1-\lambda_{\min}^+/\|M_{\rm full}\|<1\), where \(\lambda_{\min}^+\) is the
smallest positive eigenvalue of \(M_{\rm full}\).  The Rayleigh quotient
\[
R(y_n)=\frac{\langle y_n|M_{\rm full}|y_n\rangle}{\langle y_n|y_n\rangle}
\]
therefore converges to \(0\) if additional null vectors exist, and to
\(\lambda_{\min}^+>0\) otherwise.  A block version applies the same map to a
matrix of random vectors and re-orthonormalizes by QR after each step; the
number of Ritz values at zero estimates the nullity found in the orthogonal
complement of \(|\Omega\rangle\).  A converged positive Rayleigh quotient is
numerical evidence, not a rigorous certificate that no further null vectors
exist: a finite Ritz calculation does not bound the entire remaining spectrum.
Independent vacuum and loop-singlet residual checks are therefore required.

\subsection{Full Gauss-law solver and block-scalar diagnostics}
This subsection gives the end-to-end algorithm used for the finite-size
results of Sec.~\ref{sec:fullgauss} and Table~\ref{tab:corrected}.  Its output
is the tuple \((d,d_{\rm nt},\dim V_{\rm bs},\{d_\alpha\},k_{\rm bs})\) and a
distance-one witness flag, where \(d=\dim\mathcal H_{\rm inv}\) and
\(d_{\rm nt}=d-1\) is the vacuum-deflated nullity.
\begin{enumerate}
\item Build the seven-dimensional link generators
\(T^a=\operatorname{diag}(0,t^a,-t^{a*})\) and, at every vertex \(v\), the
Gauss generators
\[
G^a_v=\sum_{\ell\in v}\tilde T^a_\ell,\qquad
\tilde T^a_\ell=
\begin{cases}
T^a_\ell, & s_{v\ell}=+1,\\
-T^{a*}_\ell, & s_{v\ell}=-1.
\end{cases}
\]
For each vertex form \(C_{2,v}=\sum_{a=1}^8(G^a_v)^2\succeq0\), diagonalize
it, and store an orthonormal basis of
\(K_v=\ker C_{2,v}=\operatorname{Im}P_v^{\rm loc}\); let
\(r_v=\dim K_v\) (expected \(r_v=9\) for \(d_v=3\) and \(r_v=33\) for
\(d_v=4\)).
\item Choose the base vertex \(v_0\) minimizing
\(D_v=r_v\,7^{|E|-d_v}\), set \(D=D_{v_0}\), and construct the basis
\(\{q_i\}_{i=1}^D\) of
\(\mathcal H_{\rm red}=K_{v_0}\otimes\mathcal H_{\mathrm{rest}(v_0)}\)
and the isometry \(Q\) as in the reduced-space solver above.
\item For each \(v\ne v_0\), apply
\(P_v^{\rm red}x=Q^\dagger P_vQx\) matrix-free and form
\[
M^{\rm red}x=\sum_{v\ne v_0}(I-P_v^{\rm red})x.
\]
Verify \(M^{\rm red}\succeq0\).
\item Solve \(M^{\rm red}x=0\).  For \(D\le5000\), assemble the dense matrix
and diagonalize it, retaining eigenvectors with eigenvalues below a numerical
zero threshold.  For \(D>5000\), run matrix-free Lanczos or block power
iteration on \(I-M^{\rm red}/\|M^{\rm red}\|\), targeting the eigenvalue
\(1\), and verify the residuals \(\|M^{\rm red}x\|<\varepsilon_{\rm res}\).
Let \(B_{\rm red}\) collect an orthonormal basis of the numerical null space,
set \(d=\dim\ker M^{\rm red}\), and lift \(B=QB_{\rm red}\) to an orthonormal
basis of \(\mathcal H_{\rm inv}\).
\item Deflate the all-zero vacuum: with
\(|\Omega\rangle=|0\rangle^{\otimes|E|}\), set
\[
\hat x_0=\frac{Q^\dagger|\Omega\rangle}
{\lVert Q^\dagger|\Omega\rangle\rVert},
\]
verify \(M^{\rm red}\hat x_0\approx0\), and record \(d_{\rm nt}=d-1\).
Optionally project \(B_{\rm red}\) with \(I_D-|\hat x_0\rangle\langle\hat x_0|\)
to output a nontrivial basis.  For graphs containing cycles, also verify that
the analytic loop singlet of Theorem~\ref{thm:loopsinglet} belongs to
\(\ker M^{\rm red}\) and is orthogonal to \(|\Omega\rangle\); on cyclic graphs
this gives the lower bound \(d\ge2\).
\item Construct the single-link block projectors
\[
P^{(1)}=|0\rangle\langle0|,\qquad
P^{(3)}=\sum_{i=1}^{3}|i\rangle\langle i|,\qquad
P^{(\bar3)}=\sum_{i=1}^{3}|\bar i\rangle\langle\bar i|,
\]
extend them to \(P_\ell^{(a)}\) acting on link \(\ell\) and as the identity
elsewhere, and compute the restricted matrices
\[
S_\ell^{(a)}=B^\dagger P_\ell^{(a)}B\in M_d(\mathbb C).
\]
Set \(V_{\rm bs}=\operatorname{span}\{S_\ell^{(a)}\}\) and obtain
\(\dim V_{\rm bs}\) as the rank of the stacked matrix of generators.  Verify
\(\max\|[S_\ell^{(a)},S_{\ell'}^{(b)}]\|<\varepsilon_{\rm comm}\).
\item Simultaneously diagonalize the commuting \(S_\ell^{(a)}\) to obtain
common eigenspaces \(V_\alpha\) with dimensions \(d_\alpha=\dim V_\alpha\).
Compute the degeneracy diagnostic
\[
k_{\rm bs}=\sum_{\alpha:\,d_\alpha>1}\operatorname{round}(\log_3 d_\alpha),
\]
with \(k_{\rm bs}=0\) when every \(d_\alpha=1\).
\item Distance witness: if some \(S_\ell^{(a)}\) is not a scalar multiple of
\(I_d\) (equivalently, its spread of eigenvalues exceeds the numerical
tolerance), declare it a gauge-invariant weight-one logical observable and
set the flag \(d_{\rm KL}=1\).  For cyclic graphs, the analytic loop block
projector \(P_\ell^{(3)}\) supplies the same witness.
\item Genuine-code check: if \(d>1\), the full gauge-invariant commutant
restricts to \(\operatorname{End}(\mathcal H_{\rm inv})\), so condition (ii)
of Definition~\ref{def:genuine} is satisfied; if the distance-one flag is set,
condition (iii) fails and the maximal invariant space is unprotected.
\end{enumerate}

\section{Mathematical basis for the finite-size Gauss-law diagnostics}
\label{app:fullgaussdiag}

This appendix records the criteria behind Table~\ref{tab:corrected}; the
definitions of the block scalars and diagnostics are given in
Sec.~\ref{sec:finitegauss}.  Exact integer dimensions and eigenspace
diagnostics are finite-size numerical statements, whereas
Theorem~\ref{thm:loopsinglet} is analytic.

\paragraph*{Nullities.}
By Sec.~\ref{sec:fullgauss} and Appendix~\ref{app:alg},
\[
\dim\mathcal H_{\rm inv}
=\dim\mathcal C_{\rm red}
=\dim\ker M^{\rm red}.
\]
The all-zero state \(|\Omega\rangle=|0\rangle^{\otimes |E|}\) is always in
\(\mathcal H_{\rm inv}\).  The vacuum-deflated dimension reported in
Table~\ref{tab:corrected} is
\[
\dim\mathcal H_{\rm inv}^{(\mathrm{nt})}
=\dim\bigl(\mathcal H_{\rm inv}\cap|\Omega\rangle^\perp\bigr)
=\dim\mathcal H_{\rm inv}-1,
\]
a bookkeeping diagnostic rather than a separate code.

\paragraph*{Block scalars.}
On each link the three block projectors
\[
P^{(1)}=|0\rangle\langle0|,\qquad
P^{(3)}=\sum_{i=1}^{3}|i\rangle\langle i|,\qquad
P^{(\bar3)}=\sum_{i=1}^{3}|\bar i\rangle\langle\bar i|
\]
satisfy \(P^{(1)}+P^{(3)}+P^{(\bar3)}=I_7\), orthogonality, and Hermiticity.
Let \(P_\ell^{(a)}\) act as \(P^{(a)}\) on link \(\ell\) and as the identity
elsewhere.  Since the link generators are block-diagonal,
\([P_\ell^{(a)},G_v^b]=0\), so these are gauge-invariant single-link block
scalars preserving \(\mathcal H_{\rm inv}\).  In an orthonormal basis \(B\) of
\(\mathcal H_{\rm inv}\), their restrictions are
\[
S_\ell^{(a)}=B^\dagger P_\ell^{(a)}B,\qquad
V_{\rm bs}=\operatorname{span}\{S_\ell^{(a)}\}.
\]
Thus ``block span'' in Table~\ref{tab:corrected} is \(\dim V_{\rm bs}\), a
linear-span dimension rather than the dimension of the generated algebra.

The \(S_\ell^{(a)}\) commute.  If
\(\mathcal H_{\rm inv}=\bigoplus_\alpha V_\alpha\) is their simultaneous
eigenspace decomposition with \(d_\alpha=\dim V_\alpha\), the degeneracy
diagnostic \(k_{\rm bs}\) vanishes when every \(d_\alpha=1\) (all sectors are
one-dimensional).  In that case the generated algebra is the full diagonal
algebra on the sectors, of dimension \(9\) for chain-2 and prism-2 and \(81\)
for square-2x2, while the linear span is smaller
(\(\dim V_{\rm bs}=5\) and \(9\), respectively).  A vanishing \(k_{\rm bs}\)
only says that this restricted algebra has no degenerate sector; it does not
control the full commutant.

\paragraph*{Full gauge-invariant commutant.}
Let \(K\) be the compact group generated by the exponentials
\(\exp(i\theta^a G_v^a)\).  Here
\[
\mathcal H^K
=\{|\psi\rangle\in\mathcal H:U_k|\psi\rangle=|\psi\rangle
\ \ \forall k\in K\}
\]
is the fixed-point subspace of \(K\), equivalently the common kernel of the
Hermitian generators \(G_v^a\); thus
\(\mathcal H_{\rm inv}=\mathcal H^K=\bigcap_{v,a}\ker G_v^a\).
Decomposing the finite-dimensional representation of \(K\) into irreducibles,
\[
\mathcal H=\bigoplus_\lambda V_\lambda\otimes M_\lambda,
\]
Here \(V_\lambda\) carries the irreducible representation \(\rho_\lambda\) of
\(K\), while \(M_\lambda\) is the corresponding multiplicity space, on which
\(K\) acts as \(\rho_\lambda(k)\otimes I_{M_\lambda}\).  The space
\(M_\lambda\) is a representation-theoretic multiplicity space; it need not be
a local tensor factor of the physical link Hilbert space.  The commutant of
\(K\) is
\begin{equation}
\begin{split}
\operatorname{Comm}(K)
&=\{O\in\operatorname{End}(\mathcal H):\\
&\qquad [O,\rho(k)]=0\ \forall k\in K\}\\
&\cong\bigoplus_\lambda\left(I_{V_\lambda}\otimes
\operatorname{End}(M_\lambda)\right).
\end{split}
\label{eq:fullcommutant}
\end{equation}
For the trivial representation, \(V_{\rm triv}=\mathbb C\) with trivial
\(K\)-action; its multiplicity space is \(M_{\rm triv}\), and
\[
\mathcal H_{\rm inv}=\mathcal H^K
=V_{\rm triv}\otimes M_{\rm triv}\cong M_{\rm triv},
\qquad
\dim M_{\rm triv}=\dim\mathcal H_{\rm inv}.
\]
Let \(P_{\rm inv}\) be the orthogonal projector onto \(\mathcal H_{\rm inv}\).
For any \(X\in\operatorname{End}(\mathcal H_{\rm inv})\), define
\[
O_X=X P_{\rm inv}+(I-P_{\rm inv}).
\]
Since \(P_{\rm inv}\) commutes with \(K\), \(X\) acts on the component on
which \(K\) acts trivially, and the identity acts trivially everywhere else,
we have \(O_X\in\operatorname{Comm}(K)\), and \(O_X\) restricts to \(X\) on
\(\mathcal H_{\rm inv}\).  Conversely, any element of \(\operatorname{Comm}(K)\)
preserves each isotypic component by Eq.~\eqref{eq:fullcommutant}, so its
restriction to \(\mathcal H_{\rm inv}\) belongs to
\(\operatorname{End}(\mathcal H_{\rm inv})\).  Thus the image of the
restriction map
\[
\operatorname{Comm}(K)\longrightarrow\operatorname{End}(\mathcal H_{\rm inv})
\]
is all of \(\operatorname{End}(\mathcal H_{\rm inv})\).  (This does not assert
that \(\operatorname{Comm}(K)\) itself equals
\(\operatorname{End}(\mathcal H_{\rm inv})\); the other isotypic components
contribute additional blocks.)  In particular,
\(\operatorname{End}(\mathcal H_{\rm inv})\) is noncommutative whenever
\(\dim\mathcal H_{\rm inv}>1\), so \(\operatorname{Comm}(K)\) is noncommutative
as well.  The single-link block-scalar algebra is only a commuting subalgebra
of it; a vanishing block-scalar degeneracy \(k_{\rm bs}\) therefore does not
control the full commutant.

\paragraph*{Weight-one logical observables.}
An operator has weight one if it acts nontrivially on a single link.  If a
restricted block scalar \(S_\ell^{(a)}\) is not a scalar multiple of the
identity on \(\mathcal H_{\rm inv}\), it is a nontrivial gauge-invariant
weight-one logical observable and gives \(d=1\).  This proves the distance-one
statement for the numerical chain-2, prism-2, and square-2x2 spaces; for
prism-3 and \(K_{3,3}\), Theorem~\ref{thm:loopsinglet} gives the same
conclusion analytically using the vacuum and a loop singlet.  Thus in every
listed case the full commutant is noncommutative but the maximal invariant
space fails protection because \(d=1\).

\bibliographystyle{apsrev4-2}
\bibliography{refs}

\end{document}